\documentclass[11pt, a4paper]{article}
\usepackage[margin=2.5cm]{geometry}
\usepackage[english]{babel}

\usepackage{amsmath,amssymb,amsthm,booktabs,array}
\usepackage{mathrsfs}
\usepackage{mathtools}
\usepackage{slashed}

\usepackage{xcolor}
\usepackage[
bookmarksnumbered,
linktocpage=true,
colorlinks=true,
citecolor={green!50!black}
]{hyperref}

\numberwithin{equation}{section}
\usepackage[bottom]{footmisc}

\usepackage[normalem]{ulem}

\usepackage{cite}
\hypersetup{hypertexnames=false}

\usepackage{tikz-cd}
\usetikzlibrary{arrows.meta,calc}
\tikzset{
	dot/.style={circle, minimum size=3pt, inner sep=0, fill=black},
	every label/.append style={font=\footnotesize, label distance=-5pt}
}
\usetikzlibrary{decorations.pathreplacing}
\definecolor{gaugecol}{RGB}{28,56,140}
\definecolor{flavourcol}{RGB}{165,70,30}
\tikzset{
	gauge/.style={circle, draw=gaugecol, line width=0.7pt, fill=blue!11, inner sep=0pt, minimum size=#1},
	gauge/.default=8.4mm,
	flavour/.style={rectangle, draw=flavourcol, line width=0.7pt, fill=orange!16, inner sep=0pt, minimum size=#1},
	flavour/.default=6.8mm,
	chiral/.style={-{Computer Modern Rightarrow[length=1.15mm,width=1.75mm]}, line width=0.5pt, black!90},
	limit/.style={-{Latex[length=2.4mm,width=2.2mm]}, line width=1pt, black!50, shorten <=1.6mm, shorten >=1.6mm},
	cover/.style={-{Latex[length=2.4mm,width=2.2mm]}, line width=1pt, black!50, densely dashed, shorten <=1.6mm, shorten >=1.6mm},
	dual/.style={{Latex[length=2mm,width=1.8mm]}-{Latex[length=2mm,width=1.8mm]}, line width=0.9pt, black!50, shorten <=.6mm, shorten >=.6mm},
}

\usepackage{array}

\newcommand{\eg}{e.g. }

\newcommand{\cf}{cf. }

\newcommand{\AdS}{\mathrm{AdS}}
\newcommand{\re}{\mathrm{Re}\,}
\newcommand{\im}{\mathrm{Im}\,}
\newcommand{\vol}{\mathrm{vol}}
\newcommand{\cE}{\mathcal E}
\newcommand{\ket}[1]{|#1\rangle}
\newcommand{\bra}[1]{\langle#1|}
\newcommand{\kpm}[3]{|{#1}{#2}{#3}\rangle}
\newcommand{\bpm}[3]{\langle{#1}{#2}{#3}|}
\newcommand{\ii}{\mathrm{i}}
\newcommand{\ee}{\mathrm{e}}
\newcommand{\dd}{\mathrm{d}}
\newcommand{\N}{\mathcal{N}}

\newcommand{\SO}{\mathrm{SO}}
\newcommand{\so}{\mathfrak{so}}
\newcommand{\U}{\mathrm{U}}
\newcommand{\SU}{\mathrm{SU}}
\newcommand{\su}{\mathfrak{su}}
\newcommand{\ua}{\mathfrak{u}}
\newcommand{\osp}{\mathfrak{osp}}
\newcommand{\Spin}{\mathrm{Spin}}
\newcommand{\GL}{\mathrm{GL}}
\DeclareMathOperator{\tr}{tr}

\DeclareMathOperator{\Rep}{Re}
\DeclareMathOperator{\Imp}{Im}
\newcommand{\R}{\mathbb{R}}
\newcommand{\C}{\mathbb{C}}
\newcommand{\Z}{\mathbb{Z}}
\newcommand{\CP}{\mathbb{CP}}
\newcommand{\RP}{\mathbb{RP}}
\newcommand{\Cliff}{\mathrm{Cliff}}

\newcommand{\PP}{\mathsf{P}}
\newcommand{\QQ}{\mathsf{Q}}
\newcommand{\DD}{\mathcal{D}}

\newcommand{\SigmaP}{\hat{\Sigma}}
\newcommand{\Btconn}{\mathcal{B}}

\newcommand{\ddH}{\dd_H}
\newcommand{\eps}{\epsilon}
\newcommand{\zetap}{\zeta_+}
\newcommand{\zetam}{\zeta_-}
\newcommand{\zetapm}{\zeta_\pm}
\newcommand{\zetamp}{\zeta_\mp}

\newcommand{\etaconj}{\tilde{\eta}}

\newcommand{\ql}{\mathbf{q}}

\newcommand{\Ranglea}{\theta_1}
\newcommand{\Rangleb}{\phi_1}
\newcommand{\wanglea}{\theta_2}
\newcommand{\wangleb}{\phi_2}
\newcommand{\Tangle}{\gamma}

\newcommand{\Dsa}{\mathsf{a}}

\newcommand{\Dsd}{\mathsf{d}}
\newcommand{\Dss}{\mathsf{s}}
\newcommand{\h}{\mathcal{H}}
\newcommand{\y}{\eta}
\newcommand{\Zz}{Z_{(0)}}
\newcommand{\Zt}{Z_{(2)}}
\newcommand{\axcombo}{\mathcal{K}}
\newcommand{\slope}{\varsigma}
\newcommand{\slopeq}{\tilde{\varsigma}}
\newcommand{\uax}{v}

\newcommand{\cA}{\mathcal{A}}
\newcommand{\cG}{\mathcal{G}}
\newcommand{\sfe}{\mathsf{e}}
\newcommand{\te}{\tilde{\mathsf{e}}}

\begin{document}
	
	\begin{titlepage}
		\vskip 2cm
		
		\begin{center}
			
			\vspace*{2cm}
			
			{\Large \bf A Toda for massive IIA}
			
			\vskip 1.5cm
			
			{Matteo Kevin Crisafio}\footnote{matteokevin.crisafio@unito.it}
			
			\vskip 0.7cm
			
			\textit{Dipartimento di Matematica ``Giuseppe Peano'', Universit\`a di Torino,\\
				Via Carlo Alberto 10, 10123 Torino, Italy}
			
			\vskip 0.2cm
			
			\textit{INFN, Sezione di Torino,\\Via Pietro Giuria 1, 10125 Torino, Italy}
			
		\end{center}

		\vskip 3.2cm

		\begin{abstract}
			\noindent
			We classify all solutions of massive IIA supergravity on $\mathrm{AdS}_4\times M_6$ that preserve at least $\mathcal{N}=3$ supersymmetry. In particular, we show that the metric and the fluxes can be written in terms of a single function that obeys a deformation of the $\mathrm{SU}(\infty)$-Toda equation. Among the separable solutions of this PDE we find a family where $M_6$ has the topology of $\mathbb{CP}^3$ and that interpolates between ABJM and an $\mathcal{N}=3$ massive IIA solution on $\mathrm{AdS}_4\times S^6/\mathbb{Z}_2$. Its free energy, at large $N$, matches that of $\mathcal{N}=3$ Chern--Simons--matter theories $\mathrm{U}(N)_{k_1}\times \mathrm{U}(N)_{k_2}$ whose levels sum to the Romans mass, and we conjecture this family to be their gravity dual; we argue that adding D6-branes wrapping $\mathrm{AdS}_4\times \mathbb{RP}^3$ at one end of the $\mathbb{CP}^3$ corresponds to adding flavours in the dual field theory. 
			Among non-separable solutions of the PDE, we find that the axisymmetric ones are governed by a deformation of the Joyce equation. Interestingly, we discover that the Page charges only depend on data along the symmetry axis, and that the free energy of these families agrees with that of $\mathcal{N}=3$ Chern--Simons--matter necklaces $\mathrm{U}(N)_{k_1}\times\cdots\times \mathrm{U}(N)_{k_n}$ whose Chern--Simons levels sum to the Romans mass; when the Romans mass is non-zero and $n \geq 3$, we provide numerical evidence that these solutions exist.
			
		\end{abstract}
		
	\end{titlepage}

	\tableofcontents
	
	\section{Introduction}\label{sec:introduction}
	
	Massive IIA is arguably the most mysterious of the perturbative formulations of string theory. Whereas type IIA supergravity can be obtained from a dimensional reduction of M-theory on a circle, with the addition of the Romans mass $F_0$~\cite{Romans:1985tz}, which is sourced by D8-branes, the theory loses such interpretation, and there are arguments against a deformation of eleven-dimensional supergravity that could provide it~\cite{Bautier:1997yp, Deser:1997gm}. 
	In particular, a non-perturbative formulation remains a challenging open question. For these reasons, one may be sceptical about massive IIA being a consistent corner of string theory. A reason to be more confident is provided by dualities: T-duality relates $F_0$ to the other Ramond--Ramond (RR) fluxes and D8-branes to the other D$p$-branes, while sequences of dualities relate massive IIA to M-theory~\cite{Horava:1995qa,Polchinski:1995df,Hull:1998vy}. 
	Sharper evidence comes from holography~\cite{Maldacena:1997re}.  
	Gaiotto and Tomasiello identified the field theory dual of the Romans mass in~\cite{Gaiotto:2009mv}; 
	starting from the $\mathcal{N}=6$ theory of ABJM~\cite{Aharony:2008ug}, and lifting the condition that the Chern--Simons (CS) levels sum to zero, they studied Chern--Simons--matter (CS--matter) theories $\U(N)_{k_1}\times \U(N)_{k_2}$ with $\mathcal{N}=0$ up to $\mathcal{N}=3$ 
	and argued a simple prescription: their gravity duals have Romans mass $n_0=2\pi F_0=k_1+k_2$. 
	In support of their proposal, they found the $\N=2$ and $\N=3$ gravity duals at first order in $F_0$ around $\AdS_4\times \CP^3$ in~\cite{Gaiotto:2009yz}. 
	At finite $F_0$, an explicit $\mathcal{N}=1$ solution on $\AdS_4\times \CP^3$  was already known~\cite{Tomasiello:2007eq}, and the $\mathcal{N}=2$ solution with $\SO(4)$ flavour symmetry was found numerically in~\cite{Aharony:2010af}, generalising the construction of~\cite{Petrini:2009ur}, and in closed form in the class K of~\cite{Passias:2018zlm}. 
	
	Among these CS--matter theories, the $\mathcal{N}=3$ ones play a special role. 
	Their superpotential is uniquely determined by the gauge groups, the CS levels and the hypermultiplets~\cite{Gaiotto:2007qi}, while 
	with less supersymmetry it can depend on additional data~\cite{Gaiotto:2009mv}. This makes the holographic dictionary quite rigid: there are no superpotential couplings to match and no marginal deformations that preserve $\N=3$~\cite{Cordova:2016xhm}, so their gravity dual should be completely fixed by its quantised Page fluxes. 
	The same holds beyond two gauge nodes, for the $\mathcal{N}=3$ \emph{necklace} quivers $\U(N)_{k_1}\times\cdots\times \U(N)_{k_n}$. When $\sum_a k_a=0$, their gravity duals are $\AdS_4\times M_7$ solutions in M-theory, where $M_7$ is a toric tri-Sasakian manifold\cite{Jafferis:2008qz}; their free energy is determined by the volume of $M_7$~\cite{Herzog:2010hf, Gulotta:2011si}. When $\sum_a k_a=n_0\neq 0$, the free energy scales as $N^{5/3}$~\cite{Jafferis:2011zi}, and even their first subleading corrections in $1/N$ have been studied in~\cite{Hong:2021bsb}, but their gravity dual is not known. 
	
	In general, however, results for $\mathcal{N}=3$ vacua in massive IIA are scarce. In fact only one exact solution is known when $F_0\neq 0$, on $\AdS_4\times S^6$; it is the uplift of the $\mathcal{N}=3$ vacuum of dyonic $\mathrm{ISO}(7)$ supergravity~\cite{Pang:2015vna}, whose dual is an $\N=3$ $\SU(N)_k$ theory with adjoint chirals~\cite{Guarino:2015jca, Pang:2015rwd}, 
	and whose geometry and amount of preserved supersymmetry were subsequently studied in~\cite{DeLuca:2018buk}.

	In this paper, we turn more systematically to the $\mathcal{N}=3$ case. In particular we study the $\AdS_4\times M_6$ solutions of massive IIA 
	that preserve at least $\mathcal{N}=3$ supersymmetry. We show that all the solutions are controlled by the following deformation of the $\SU(\infty)$-Toda equation
	\begin{equation} \label{eq:massive-Toda}
		u_{xx}+u_{yy}+h(\ee^u)_{zz}=0,\quad h(z)\equiv\frac{z^4}{c_0^2 z^4+F_0^2},\quad \text{with } z u_z>2. 
	\end{equation}
	We will refer to the equation above as the \emph{massive Toda equation}.  More precisely, we find that the most general\footnote{This excludes solutions that enhance locally to $\AdS_5$, as we will discuss in the text around~\eqref{eq:xi-IJ-0} and Footnote~\ref{foo:AdS5-enhancement}.} solution of massive type IIA on $\AdS_4\times M_6$ preserving at least $\mathcal{N}=3$ supersymmetry with the warped metric Ansatz
	\begin{equation} \label{eq:AdS4-N3-general-metric-ten-dimensional}
		\dd s^2_{10}=\ee^{2A}\dd s^2(\AdS_4)+\dd s^2(M_6),
	\end{equation}
	has an internal space which locally is  $\SO(3) \times B_3$, where $B_3$ is a three-dimensional base covered by coordinates $(x,y,z)$, and admits 
	the metric
	\begin{equation} \label{eq:AdS4-N3-general-metric-M6}
		\begin{aligned}
			\dd s^2(M_6) &=\ee^{2A}\bigg[\frac{(\sigma^3+A^3)^2}{1+P}+q^2\bigg((\sigma^1+m\,\dd x)^2+(\sigma^2+m\,\dd y)^2\bigg)\bigg] \\
			&\hphantom{=}+\ee^{-2A}\frac{1+P}{z^4}\bigg[\dd z^2+h\,\ee^{u}(\dd x^2+\dd y^2)\bigg],
		\end{aligned}
	\end{equation}
	where $\dd \sigma^a=-\frac{1}{2}\varepsilon^{abc}\sigma^b\wedge\sigma^c$ are the left-invariant forms on $\SO(3)$ 
	and 
	\begin{equation}\label{eq:AdS4-N3-metric-functions}
		A^3=\tfrac{1}{2}(u_y \dd x- u_x \dd y),\quad m= \frac{c_0 \,h\, \ee^{u/2}}{z}, \quad\ee^{4A}=\frac{1+P}{z^2 P}, \quad q^2=\frac{P}{1+P-c_0^2 h}
	\end{equation}
	with 
	\begin{equation}\label{eq:regularity-condition-massive-Toda}
		P\equiv \tfrac{1}{2}z u_z-1>0,
	\end{equation}
	and the function $u(x,y,z)$ satisfies~\eqref{eq:massive-Toda}. The dilaton reads
	\begin{equation}\label{eq:AdS4-N3-dilaton}
		\ee^{2\phi}=\frac{\ee^{6A}}{c_0^2+F_0^2 \ee^{4A}/z^2},
	\end{equation}
	where the constant $c_0$ fixes the Freund--Rubin parameter $f=3c_0 \ee^{-4A}$. When $c_0\neq0$, the fluxes are given by
	\begin{equation}\label{eq:introduction-fluxes}
		\begin{aligned}
			H &=\dd B, \quad F_2=F_0 B+\dd C_1-\frac{1}{2c_0}\Omega, \quad F_4=B\wedge F_2-\frac{F_0}{2}B\wedge B+\dd C_3, \\
			F_6 &=-3c_0 \ee^{-4A}\vol_6=-\frac{3c_0 P h q^2 \ee^u}{z^4}\dd x\wedge \dd y\wedge \dd z\wedge \sigma^1\wedge\sigma^2\wedge\sigma^3
		\end{aligned}
	\end{equation}
	and their potentials read
	\begin{equation}\label{eq:introduction-potentials}
		\begin{aligned}
			B&=\frac{F_0}{c_0}\bigg[\frac{\dd z\wedge A^3}{z^4}+\frac{h q^2}{z^3 P}\bigg(c_0\sigma^1+\partial_z(\ee^{u/2})\dd x\bigg)\wedge \bigg(c_0\sigma^2+\partial_z(\ee^{u/2})\dd y\bigg)\bigg], \\
			C_1&=c_0 z\bigg[\frac{\sigma^3+A^3}{1+P}-\sigma^3\bigg], \\
			C_3 &=\frac{F_0}{z^2}\bigg[\frac{\sigma^3+A^3}{1+P}\wedge\bigg(\sigma^1\wedge\sigma^2-\frac{\dd z\wedge A^3}{z}\bigg)-\frac{1}{2}\sigma^1\wedge\sigma^2\wedge\sigma^3\bigg], \\
			\Omega &=\frac{2}{h}\dd z\wedge A^3+(\ee^u)_z \dd x\wedge \dd y .
		\end{aligned}
	\end{equation}
	We comment on the $c_0=0$ case, where the potentials take a different form, in Section~\ref{sec:RR-fluxes-and-sufficiency}. When $c_0\neq 0$, we will show in Section~\ref{sec:Page-fluxes} that we can set it to $c_0=1$ by a rescaling; we call this choice the Toda gauge.
	
	In the $F_0\to 0$ limit, in the Toda gauge $c_0=1$, the massive Toda equation~\eqref{eq:massive-Toda} becomes
	\begin{equation}\label{eq:Toda}
		u_{xx}+u_{yy}+(\ee^u)_{zz}=0,
	\end{equation}
	namely the usual $\SU(\infty)$-Toda equation. It owes its name to the fact that it appears as the continuum limit of the Toda lattice of integrable systems in~\cite{Toda:1967iri}, and plays a central role in many supergravity solutions~\cite{Lin:2004nb, Gaiotto:2009gz}. 
	In geometry, it controls self-dual Einstein four-dimensional metrics with a Killing vector~\cite{Przanowski:1991ru,Tod:1995vm}. 
	Interesting deformations of the $\SU(\infty)$-Toda equation have already appeared in the (super)gravity literature, see for example~\cite{Macpherson:2025sff, Araneda:2026uag}.
	
	At $F_0=0$ our solutions lift to $\AdS_4\times M_7$ backgrounds of eleven-dimensional supergravity, where $M_7$ is an $\SO(3)$ bundle over a four-dimensional manifold $M_4$, whose metric admits one Killing vector and is given in terms of a function that satisfies the Toda equation~\eqref{eq:Toda}. Then, $M_4$ is a self-dual Einstein space of positive scalar curvature, 
	and the fibre bundle $M_7$ is a tri-Sasakian manifold by the construction in~\cite{Boyer:2008era}. 
	This agrees with~\cite{Conti:2026cyd}, where it is shown that all $\AdS_4\times M_7$ solutions of eleven-dimensional supergravity that preserve at least $\mathcal{N}=3$ have a tri-Sasakian $M_7$.

	Among the separable solutions of~\eqref{eq:massive-Toda}, we find a family of solutions on $\mathbb{CP}^3$ that interpolates between two known solutions. One is the massless IIA background on $\AdS_4\times\mathbb{CP}^3$ dual to $\N=6$ ABJM; 
	the other is an $\mathcal{N}=3$ solution of massive IIA on $S^6/\mathbb{Z}_2$, the $\Z_2$ orbifold of the $S^6$ solution in~\cite{Pang:2015vna, DeLuca:2018buk}. 
	After flux quantisation, we compute the free energy of this family, showing that it agrees with the large-$N$ matrix model of the dual CS--matter theories $\U(N)_{k_1}\times \U(N)_{k_2}$ with $\N=3$ at every value of $\xi=n_0^2N/K^3$, with $K=\frac{1}{2}(k_1-k_2)$, from the ABJM limit $\xi\to 0$ to the $N^{5/3}$ limit $\xi\to\infty$. Therefore, this $\CP^3$ family corresponds to the gravity dual at finite $F_0$ of the $\N=3$ CS--matter theories of~\cite{Gaiotto:2009mv}, whose gravity duals were found only at first order in $F_0$ in~\cite{Gaiotto:2009yz}. Within the same separable Ansatz, we find a second family, which corresponds to adding D6-branes wrapping the $\RP^3$ end at $z\to\infty$ of the $\CP^3$ family. 
	We argue that it is dual to the Romans-mass generalisation of the flavoured ABJM theory of~\cite{Gaiotto:2009tk}, and its free energy matches that of the matrix model of the CS--matter dual now with hypermultiplets transforming in the fundamental of the two gauge nodes.
	
	Non-separable solutions to~\eqref{eq:massive-Toda} seem much harder to obtain. However, we find that imposing an axisymmetric Ansatz, in which $u$ depends on $z$ and $|w|^2=x^2+y^2$, with $w=x+\ii y$, so that $M_6$ has an extra $\U(1)$ rotating the $w$-surface, reduces the problem to two variables. After a suitable change of variables to $(r,\y)$, with $z=Z(r,\y)$, and setting $c_0=1$, the massive Toda equation becomes
	\begin{equation}\label{eq:massive-Joyce}
		Z_{rr}-\frac{Z_r}{r}+\frac{1}{4}\partial^2_{\y} \h(Z)=0, \quad \h(z)=z-\frac{F_0^2}{3z^3},
	\end{equation}
	which we dub the \emph{massive Joyce equation}. In fact when $F_0=0$ 
	it becomes
	\begin{equation}\label{eq:Joyce}
		Z_{rr}-\frac{Z_r}{r}+\frac{1}{4}Z_{\y\y}=0,
	\end{equation}
	which stems from Joyce's construction of self-dual metrics with torus symmetry~\cite{Joyce:1995}. 
	In terms of $Z/\sqrt{r}$,~\eqref{eq:Joyce} becomes the Calderbank--Pedersen equation~\cite{Calderbank:2001uz, Calderbank_2006}, which governs all self-dual Einstein metrics of non-zero scalar curvature with two commuting Killing vectors (see also Appendix~\ref{app:11d-sugra-limit}). Those of positive scalar curvature on compact orbifolds lift to the toric tri-Sasakian manifolds of~\cite{BoyerGalickiMannRes:1998}. For $F_0\neq 0$, the massive Joyce equation is non-linear and has no superposition principle, but we can still label its solutions by $n \geq 2$ points on the axis $r=0$, with $n=2$ corresponding to the $\CP^3$ family. The Page charges and the free energy are integrals of total derivatives that depend only on these points, and we are able to compute them without solving the equation~\eqref{eq:massive-Joyce}. Imposing a suitable dictionary between charges and levels, we match them with the necklace quivers with $\sum_a k_a=n_0$; we extremise their large-$N$ matrix model in closed form, showing exact agreement of the free energy with the gravity result for every $n$ and every $\xi$. We conclude by giving numerical evidence that the solutions with $F_0\neq 0$ and $n\geq 3$ exist. 
	
	The outline of the paper is as follows. In Section~\ref{sec:susy-system}, we write the supersymmetry system for $\mathcal{N}=3$ solutions of massive IIA on $\AdS_4\times M_6$ in terms of bispinors, implementing the system of~\cite{Tomasiello:2011eb} for the $\N=3$ case, following closely the approach for the $\mathcal{N}=2$ case in~\cite{Passias:2018zlm}. However, in our case we show that supersymmetry forces an identity-structure for the internal spinors. In Section~\ref{sec:massive-Toda}, we prove the main result of this paper. Namely, we show that the supersymmetry equations imply that a generic solution can be written in terms of~\eqref{eq:AdS4-N3-general-metric-ten-dimensional}--\eqref{eq:introduction-potentials}, where everything depends on a single function $u$ that solves the massive Toda equation~\eqref{eq:massive-Toda}. In Section~\ref{sec:separable-class}, we study a cohomogeneity-one Ansatz of the PDE, showing that it leads to the duals of the two-node CS--matter theories (possibly with flavours) described above. Then, in Section~\ref{sec:axisymmetric-class}, we introduce an axisymmetric Ansatz that we conjecture to describe the duals of necklace CS--matter theories: we support our claim via the match of the holographic free energy, and provide some numerical arguments for their existence. We conclude in Section~\ref{sec:conclusions} by providing some outlook. The Appendices~\ref{app:conventions} and~\ref{app:bilinears-details}, where we give some additional details about our conventions and the bispinor system, and the Appendix~\ref{app:11d-sugra-limit}, where we study the uplift to the tri-Sasaki class in the $F_0\to 0$ limit, complement the main body of the paper.
	
	\section{Supersymmetry equations} \label{sec:susy-system}
	
	In this section we reformulate the Killing spinor equations of massive IIA supergravity in terms of differential conditions on bispinors, an approach that was introduced for $\N=1$ vacua in~\cite{Grana:2005sn}. In particular, here we start from the ten-dimensional system of~\cite{Tomasiello:2011eb} and specialise it to the case of $\N=3$ solutions on $\AdS_4\times M_6$, taking inspiration from the approach of~\cite{Passias:2018zlm} for the $\N=2$ case. The main difference with respect to the $\N=2$ case is that here the supersymmetry equations impose that the internal spinors define an identity-structure at a generic point of $M_6$, hence completely determining the frame in terms of the spinor bilinears. 
	
	\subsection{Supersymmetry from bispinors}
	
	We take the metric to be in the warped product form, namely
	\begin{equation}
		\dd s^2_{10}=\ee^{2A}\dd s^2 (\AdS_4)+\dd s^2(M_6),
	\end{equation}
	where $\dd s^2 (\AdS_4)$ has unit radius. 
	We use the democratic formulation of~\cite{Bergshoeff:2001pv} for the RR fields, in the conventions of~\cite[Section~10.1]{Tomasiello:2022dwe}; 
	in particular, the total field strength polyform $F^{(10d)}$ satisfies $F^{(10d)}=\star_{10} \lambda F^{(10d)}$, where we have introduced the sign reversal operator $\lambda F_k=(-1)^{\frac{k(k-1)}{2}}F_k$. The full set of conventions can be found in Appendix~\ref{app:conventions}. In order to preserve the isometry group $\SO(2,3)$ of $\AdS_4$, we assume
	\begin{equation} \label{eq:F10d-democratic-Ansatz}
		F^{(10d)}=F+\vol_4\wedge \star \lambda F, \quad F=F_0+F_2+F_4+F_6,
	\end{equation}
	where $F$ and $H$ have legs on $M_6$ only, $\vol_4$ is the volume form of $\ee^{2A}\dd s^2(\AdS_4)$, and $\star$ denotes the Hodge star on $M_6$. For ease of notation, we also introduce the Freund--Rubin parameter $f$ through
	\begin{equation}
		F_6=- f \vol_6,
	\end{equation}
	so that $f=\star\lambda F_6$, and the 4-form part of~\eqref{eq:F10d-democratic-Ansatz} reads $F_4+f\vol_4$. After introducing the twisted differential
	\begin{equation}
		\ddH\coloneqq\dd-H\wedge,
	\end{equation}
	the Bianchi identities, away from sources, read $\dd H=0$ and $\ddH F^{(10d)}=0$. For the internal part, this is
	\begin{equation}\label{eq:RR-fluxes-Bianchi-identities}
		\dd F_0=0\,,\quad \dd F_2=F_0 H,\quad \dd F_4=H\wedge F_2,
	\end{equation}
	while for the part along $\vol_4$ we have
	\begin{equation}\label{eq:RR-fluxes-EOM}
		\ddH (\ee^{4A}\star\lambda F)=0.
	\end{equation}
	
	We are interested in $\mathcal{N}=3$, which means that the twelve supercharges transform in the $(\mathbf{4},\mathbf{3})$ of $\so(3,2)\oplus \so(3)_R$. The Ansatz for the two Majorana--Weyl supersymmetry parameters is
	\begin{equation}\label{eq:N3-AdS4-spinor-Ansatz}
		\eps_1=\sum_{I=1}^3\zeta_+^I\otimes\eta_1^I+\zeta_-^I\otimes(\eta^I_1)^c,\quad \eps_2=\sum_{I=1}^3\zeta_+^I\otimes\eta_2^I+\zeta_-^I\otimes(\eta^I_2)^c,
	\end{equation}
	where $\gamma_* \eta_1^I=\eta_1^I$, $\gamma_* \eta_2^I=-\eta_2^I$ are chiral spinors on $M_6$ and $\zetap^I$ are Killing spinors on $\AdS_4$, with their conjugates $\zetam^I=(\zetap^I)^c$, namely they satisfy $\hat\nabla_\mu\zetapm^I=\frac{1}{2}\hat\gamma_\mu\zetamp^I$, where the hatted quantities refer to the unit-radius $\AdS_4$.
	
	We introduce the ten-dimensional bispinor 
	\begin{align}
		\Phi^{(10d)} =\eps_1\otimes\bar{\eps}_2, 
	\end{align}
	the vector and one-form
	\begin{equation} \label{eq:10d-Killing-vector-form}
		K =\tfrac{1}{64}(\bar\eps_1\Gamma^M\eps_1+\bar\eps_2\Gamma^M\eps_2)\partial_M, \quad \tilde K =\tfrac{1}{64}(\bar\eps_1\Gamma_M\eps_1-\bar\eps_2\Gamma_M\eps_2)\dd x^M,
	\end{equation}
	and impose the ten-dimensional system of~\cite{Tomasiello:2011eb}, which reads
	\begin{equation}\label{eq:10d-susy-system}
		\ddH(\ee^{-\phi}\Phi^{(10d)})=-(\tilde{K}\wedge+\iota_K)F^{(10d)},\quad \dd\tilde{K}=\iota_K H,\quad \nabla_{(M}K_{N)}=0.
	\end{equation}
	With the pairing ``equations''~\cite[(3.1c)–(3.1d)]{Tomasiello:2011eb}, this system is completely equivalent to the Killing spinor equations of massive IIA recalled in~\eqref{eq:app-IIAm-KSE}. (Note that for $\AdS_4$ solutions the pairing equations are redundant, as already found for $\N=2$ in~\cite{Passias:2018zlm}: in fact, the diagonal components of~\eqref{eq:6d-bispinor-system-1}--\eqref{eq:6d-bispinor-system-3}, together with~\eqref{eq:bilinear-system-after-simplification}, are equivalent to $\N=1$ supersymmetry for each pair $(\eta_1^I, \eta_2^I)$ by~\cite{Grana:2005sn, Grana:2006kf}.)

	The generators of $\Cliff(1,9)$ decompose as
	\begin{equation}
		\Gamma_\mu=\ee^A \hat\gamma_\mu\otimes\mathbf{1}_8\,,\quad \Gamma_{m+3}=\hat\gamma_{(5)}\otimes\gamma_m\,,\quad \Gamma_*=\Gamma^0\ldots\Gamma^9=\hat\gamma_{(5)}\otimes\gamma_*.
	\end{equation}
	
	We define 
	\begin{equation}\label{eq:bispinor-scalar-matrix-1-form-definition}
		G^{IJ}_i=(\eta_i^{I})^\dagger\eta_i^{J}\,, \quad c_i^{IJ}=(\eta_i^{I})^\dagger\gamma_m(\eta_i^{J})^c \dd x^m\,, \quad i=1,2\,;
	\end{equation}
	note that the matrices $G_i$ are Hermitian, while the one-forms $c_i^{IJ}$ are antisymmetric in $IJ$. Moreover, we introduce
	\begin{equation}\label{eq:xiIJ-definition}
		\xi^{IJ}=c_1^{IJ}+c_2^{IJ}\,,\quad \tilde{\xi}^{IJ}=c_1^{IJ}-c_2^{IJ}\,,\quad S^{IJ}=\Imp(G_1^{IJ}+G_2^{IJ})\,,
	\end{equation}
	which, by the comment above, are antisymmetric in $IJ$. We will also write $c^{IJ}\equiv c_2^{IJ}$ and $f^{IJ}\equiv \Imp G_1^{IJ}$.
	
	Then,~\eqref{eq:10d-Killing-vector-form} become\footnote{The vector $K$ is now meant to be a one-form.}
	\begin{subequations} \label{eq:10d-Killing-vector-as-biilinear}
		\begin{align}
			K &=\tfrac{1}{32}\sum_{I,J}\big[\ee^A(G_1+G_2)^{IJ}u^{IJ}+\Rep(s^{IJ}\xi^{IJ})\big], \\
			\tilde{K} &=\tfrac{1}{32}\sum_{I,J}\big[\ee^A(G_1-G_2)^{IJ}u^{IJ}+\Rep(s^{IJ}\tilde\xi^{IJ})\big],
		\end{align}
	\end{subequations}
	where we have introduced the $\AdS_4$ bilinears
	\begin{equation}
		u^{IJ}=(\zeta_+^I)^\dagger\hat\gamma^0\hat\gamma_\mu\zeta_+^J\dd x^\mu, \quad s^{IJ}=(\zeta_+^I)^\dagger\hat\gamma^0\hat\gamma_{(5)}\zeta_-^J\equiv p^{IJ}+\ii q^{IJ}.
	\end{equation}
	Note that $u$ is Hermitian and $s^{IJ}$ antisymmetric in $IJ$, so that, defining $R^{IJ}=\Rep(G_1^{IJ}+G_2^{IJ})$, $\tilde R^{IJ}=\Rep(G_1^{IJ}-G_2^{IJ})$ and $\tilde{S}=\Imp(G_1-G_2)$, they become
	\begin{subequations}  \label{eq:10d-Killing-vector-as-bilinear-after-simplification}
		\begin{align}
			K &= \tfrac{1}{32}\sum_{I,J}\big[\ee^A(R^{IJ}\Rep u^{IJ}-S^{IJ}\Imp u^{IJ})+p^{IJ}\Rep\xi^{IJ}-q^{IJ}\Imp\xi^{IJ}\big], \label{eq:10d-Killing-vector-as-bilinear-after-simplification-1}\\
			\tilde{K} &= \tfrac{1}{32}\sum_{I,J}\big[\ee^A(\tilde{R}^{IJ}\Rep u^{IJ}-\tilde{S}^{IJ}\Imp u^{IJ})+p^{IJ}\Rep\tilde{\xi}^{IJ}-q^{IJ}\Imp\tilde{\xi}^{IJ}\big]. \label{eq:10d-Killing-vector-as-bilinear-after-simplification-2}
		\end{align}	
	\end{subequations}
	
	The Killing spinor equation on $\AdS_4$ $\hat\nabla_\mu\zetapm^I=\frac{1}{2}\hat\gamma_\mu\zetamp^I$ yields 
	\begin{equation}
		\hat\nabla_{(\mu}\Rep u_{\nu)}^{IJ}=0,\quad \dd p^{IJ}=0,\quad \dd q^{IJ}=-\Imp u^{IJ},\quad \hat\nabla_\mu\Imp u_{\nu}^{IJ}=-\hat g_{\mu\nu}q^{IJ},
	\end{equation}
	while the rest of~\eqref{eq:10d-susy-system} gives
	\begin{equation}\label{eq:bilinear-system-before-simplification}
		\begin{aligned}
			\Rep G_1^{IJ} &=\Rep G_2^{IJ}, \,\,\, \dd(\ee^{-A}\Rep G_1^{IJ})=0,
			\,\,\, \nabla_{(m}\xi_{n)}^{IJ}=0, \,\,\, \Rep \xi^{IJ}_m\partial^m A=0, \\
			\Imp \xi^{IJ} &=\ee^{2A}\dd(\ee^{-A}S^{IJ}),\,\,\, \ee^{-A}S^{IJ}=\Imp\xi^{IJ}_m\partial^m A, \,\,\, \dd(\ee^{A}\tilde{S}^{IJ})=-\Imp \tilde{\xi}^{IJ},\,\,\, \dd\tilde{\xi}^{IJ}=\iota_{\xi^{IJ}}H.
		\end{aligned}
	\end{equation}

	We now assume
	\begin{equation}\label{eq:xi-IJ-0}
		\Imp \xi^{IJ}=0 \implies \quad S^{IJ}=0,
	\end{equation}
	where we have used $\ee^{-A}S^{IJ}=\Imp\xi^{IJ}_m\partial^m A$ in~\eqref{eq:bilinear-system-before-simplification}. The reason for this assumption is that when $\Imp\xi^{IJ}\neq 0$ the solution locally enhances to $\AdS_5$.\footnote{Explicitly, fix $I, J$ and define $V=\Imp\xi^{IJ}\neq0$ and $g=\ee^{-A}S^{IJ}$. Then~\eqref{eq:bilinear-system-before-simplification} gives $V=\ee^{2A}\dd g$, and $\mathcal{L}_V A=g$. Since $V$ is a Killing vector, it follows that $\ee^{-2A}|V|^2+g^2\equiv k^2$ is constant; writing $g=k\tanh r$, we find $V=k\partial_r$ and $\ee^A=\ee^{A_{5}}\cosh r$, where $A_5$ does not depend on $r$. The metric becomes 
		\begin{equation}
			\dd s^2_{10}=\ee^{2A_5}(\dd r^2+\cosh^2 r \, \dd s^2(\AdS_4))+\dd s^2(M_5).
		\end{equation}
		The Killing vector~\eqref{eq:10d-Killing-vector-as-biilinear} preserves all the fields, and enlarges $\so(3,2)$ to $\so(4,2)$. Note that all these enhanced solutions have $f=0$, since $f\vol_4$ is not invariant under $\so(4,2)$. For the $\N=2$ case, such a possibility seems not to have been contemplated in~\cite{Passias:2018zlm}.\label{foo:AdS5-enhancement}} 

We now choose\footnote{By~\eqref{eq:bilinear-system-before-simplification}, $\Rep G_1^{IJ}=\Rep G_2^{IJ}=\mathrm{e}^A n^{IJ}$, where $n$ is a symmetric and positive-definite constant matrix. Since the Ansatz~\eqref{eq:N3-AdS4-spinor-Ansatz} is invariant under $M\in\GL(3,\R)$ acting on the $\eta_{1,2}^I$ that is compensated by $(M^T)^{-1}$ on the $\zeta^I_+$, we can use this freedom to set $n^{IJ}=\delta^{IJ}$.} 
$\Rep G_1^{IJ}=\ee^A\delta^{IJ}$, which implies with~\eqref{eq:xi-IJ-0} that $\Imp\tilde{\xi}^{IJ}=-2\Imp c^{IJ}$. Thus,~\eqref{eq:bilinear-system-before-simplification} becomes
\begin{equation} \label{eq:bilinear-system-after-simplification}
\begin{aligned}
	(\eta_1^I)^\dagger\eta_1^J&=\ee^A\delta^{IJ}+\ii f^{IJ},\quad	(\eta_2^I)^\dagger\eta_2^J=\ee^{A}\delta^{IJ}-\ii f^{IJ}, \quad \dd(\ee^{A}f^{IJ})=\Imp c^{IJ}, \\
	\dd\tilde{\xi}^{IJ} &=\iota_{\xi^{IJ}}H,\quad \Imp\xi^{IJ}=0,\quad \nabla_{(m}\xi_{n)}^{IJ}=0,\quad\xi^{IJ}_m\partial^m A=0.
\end{aligned}
\end{equation}
We define
\begin{equation}\label{eq:R-symmetry-vectors-definition}
K^a\equiv \tfrac{1}{2}\varepsilon^{aIJ}\xi^{IJ},\quad y^a\equiv \tfrac{1}{2}\varepsilon^{aIJ}\ee^A f^{IJ},
\end{equation}
where $\varepsilon^{aIJ}$ stands for the Levi--Civita symbol, from which we find
\begin{equation}
\dd y^a=\tfrac{1}{2}\varepsilon^{aIJ}\Imp c^{IJ}.
\end{equation}
Note that for $\mathcal{N}=2$, the analogues of $K^a$ and $y^a$ are the Killing vector that generates $\U(1)_R$ and the coordinate $y=\ee^A f$ of~\cite{Passias:2018zlm}.

As a form, $\Phi^{(10d)}$ reads
\begin{equation}
\begin{aligned}		\Phi^{(10d)} &=\sum_{I,J}(-\zeta_+^I\bar{\zeta}_+^J\wedge\Phi_-^{IJ}+\zeta_+^I\bar{\zeta}_-^J\wedge\Phi_+^{IJ}+\zeta_-^I\bar{\zeta}_+^J\wedge(\eta_1^I)^c(\eta_2^J)^\dagger+\zeta_-^I\bar{\zeta}_-^J\wedge(\eta_1^I)^c(\eta_2^J)^{c\dagger}, \\
	&= 2\Rep\sum_{I,J}\big(\zeta_+^I\bar{\zeta}_-^J\wedge\Phi_+^{IJ}-\zeta_+^I\bar{\zeta}_+^J\wedge\Phi_-^{IJ}\big),
\end{aligned}
\end{equation}
where we have defined 
\begin{equation}
\Phi_+^{IJ}=\eta_1^I\otimes(\eta_2^J)^{c\dagger}, \quad \Phi_-^{IJ}=\eta_1^I\otimes(\eta_2^J)^{\dagger}.
\end{equation}
Using~\eqref{eq:bilinear-system-after-simplification}, this gives the system
\begin{subequations} \label{eq:6d-bispinor-system}
\begin{align}
	\ddH(\ee^{2A-\phi}\Phi_+^{(IJ)}) &=2\ee^{A-\phi}\Rep\Phi_-^{(IJ)}, \label{eq:6d-bispinor-system-1}\\
	\ddH(\ee^{A-\phi}\Rep\Phi_-^{(IJ)}) &=0, \label{eq:6d-bispinor-system-2} \\
	\ddH(\ee^{3A-\phi}\Imp\Phi_-^{(IJ)}) &=3\ee^{2A-\phi}\Imp\Phi_+^{(IJ)}+\tfrac{1}{8}\ee^{4A}\delta^{IJ}\star\lambda F, \label{eq:6d-bispinor-system-3} \\
	\ddH(\ee^{3A-\phi}\Rep\Phi_-^{[IJ]}) &=0, \label{eq:6d-bispinor-system-4} \\
	\ddH(\ee^{A-\phi}\Imp\Phi_-^{[IJ]}) &=\ee^{-\phi}\Imp\Phi_+^{[IJ]}+\tfrac{1}{8}\ee^{A}f^{IJ} F, \label{eq:6d-bispinor-system-5}
\end{align}
\end{subequations} 
where $(IJ)$ and $[IJ]$ denote the symmetric and antisymmetric parts, respectively. The system~\eqref{eq:6d-bispinor-system} is highly redundant: the diagonal components already imply $\N=3$ supersymmetry, and the other equations follow from them; however we keep the whole system, since it is particularly amenable to computation. 

More importantly, the system also implies the equations of motion of the RR fields. In fact, when $\dd H=0$, the operator $\ddH$ is nilpotent $\ddH^2=0$, and the imaginary part of~\eqref{eq:6d-bispinor-system-1} yields $\ddH(\ee^{2A-\phi}\Imp\Phi_+^{(IJ)})=0$; acting with $\ddH$ on the diagonal part of~\eqref{eq:6d-bispinor-system-3} gives exactly~\eqref{eq:RR-fluxes-EOM}. Therefore, away from sources, we only have to impose the system~\eqref{eq:6d-bispinor-system} and the Bianchi identities $\dd H=0$ and~\eqref{eq:RR-fluxes-Bianchi-identities}.
Then the equation of motion for $H$ follows from~\cite{Koerber:2007jb}, and those for the metric and dilaton from~\cite{Lust:2004ig}.

We conclude with some comments on how the Killing vectors $K^a$ act on the supercharges. By~\cite{Figueroa-OFarrill:2007omz} and~\cite[Section 3.2]{Tomasiello:2011eb}, the vector $K$ in~\eqref{eq:10d-Killing-vector-form} is a symmetry of the full solution, not just an isometry, and in particular it preserves the supercharges $\epsilon_{1,2}$. From~\eqref{eq:10d-Killing-vector-as-bilinear-after-simplification-1} and using~\eqref{eq:bilinear-system-after-simplification}, $K$ is the sum of an $\AdS_4$ isometry and of $\frac{1}{32}\sum_{I,J}p^{IJ}\xi^{IJ}$. Given that the $\AdS_4$ Killing spinors $\zeta^I$ are arbitrary, $\mathcal{L}_K\eps_{1,2}=0$ results in
\begin{equation}\label{eq:R-symmetry-superalgebra}
\mathcal{L}_{K^a}\eta_{1,2}^I=2\varepsilon^{aIJ}\eta_{1,2}^J.
\end{equation}
Therefore, the $K^a$ generate the R-symmetry $\SO(3)_R$ of the superalgebra $\osp(3|4)$, and the supercharges transform in its vector representation.

\subsection{Parametrisation of the spinors} \label{sec:parametrisation-of-the-spinors}
An important consequence of the bispinor system~\eqref{eq:6d-bispinor-system}, or equivalently of $\N=3$ supersymmetry, is that the algebraic conditions contained in it imply that, up to $\SO(3)_R$
rotations, there is an orthonormal frame $e^1,\ldots, e^6$ on $M_6$ in which the two triplets of spinors can be parametrised as
\begin{subequations} \label{eq:spinor-parametrisation}
	\begin{align}
		\eta_1^1 &=\ee^{A/2}\big(\cos\chi \,\kpm +++ - \sin\chi\,\kpm -+-\big), \notag \\
		\eta_1^2 &=-\ii\ee^{A/2}\big(\cos\chi \,\kpm +++ + \sin\chi\,\kpm -+-\big),  \\
		\eta_1^3 &=-\ee^{A/2}\ee^{\ii b}\big(\cos\chi\,\ee^{-\ii a} \kpm +-- + \sin\chi\,\ee^{\ii a}\kpm --+\big),  \notag
		\intertext{and}
		\eta^1_2 &=\ee^{A/2}\big(\sin\chi\, \ee^{\ii a}\kpm +-+ - \cos\chi\,\ee^{-\ii a}\kpm ---\big), \notag\\
		\eta^2_2 &=-\ii\ee^{A/2}\big(\sin\chi\, \ee^{\ii a}\kpm +-+ + \cos\chi\,\ee^{-\ii a}\kpm ---\big), \\
		\eta^3_2 &=-\ee^{A/2}\ee^{\ii b}\big(\sin\chi\,\kpm ++- + \cos\chi\,\kpm -++\big). \notag
	\end{align}
\end{subequations}
Here the $\ket{s_1 s_2 s_3}$, with $s_k=\pm$, are the basis of chiral spinors defined in Appendix~\ref{app:conventions}, with the chirality matrix $\gamma_*$ acting as $\gamma_*=s_1 s_2 s_3$, while $0<\chi\leqslant \frac{\pi}{4}$ and 
\begin{equation}\label{eq:spinor-parametrisation-phase}
	\ee^{\ii b}=\frac{\cos a+\ii \cos 2\chi\, \sin a}{q},\quad q^2=\cos^2 a+\cos^2 {2\chi}\, \sin^2 a.
\end{equation}
Moreover, the angle $a$ and the dilaton are related to the fluxes $f$ and $F_0$ by
\begin{equation}\label{eq:spinor-parametrisation-angle-dilaton}
	\ee^{A+\phi}f=3\cos a,\quad \ee^{A+\phi}F_0\cos{2\chi}=-\sin a.
\end{equation}
A proof of this statement can be found in Appendix~\ref{app:spinor-parametrisation-proof}. The points where $\sin\chi= 0$ 
constitute a zero-measure set, as we will show in Section~\ref{sec:SO3R-orbits}; therefore, the parametrisation can be extended to $\chi=0$ by continuity. 

Note that when $\chi\neq 0$, the spinors are always linearly independent; the common stabiliser of the six spinors in $\Spin(6)$ is trivial, and together they define an identity-structure. The structure reduces to an $\SU(2)$ one only on the special locus where $\sin\chi= 0$, in agreement with~\cite{Villa:2020}, where an $\SU(2)$-structure Ansatz was assumed \emph{a priori}, and was subsequently shown to be empty. This is perhaps the biggest difference with respect to the $\N=2$ case, where one could have genuine $\SU(2)$ structures; these were studied in~\cite{Passias:2018zlm}, while the general case of an identity structure was left open for future work. 

We now introduce $\eta^{(\pm)}=\eta^1\pm\ii\eta^2$ and $\eta^{(0)}=\eta^3$ on which the action of the $\U(1)\subset \SO(3)_R$ is diagonal; the equivalent parametrisation~\eqref{eq:spinor-parametrisation} for the $\U(1)$-diagonal spinors $\eta^{(A)}=\{\eta^{(+)}, \eta^{(-)},\eta^{(0)}\}$ is displayed in~\eqref{eq:spinor-parametrisation-U1-weight}. 
Every bilinear then comes from the bispinors\footnote{Note that here $(AB)$ is used as a label and does \emph{not} denote symmetrisation.}
\begin{equation}
	\Phi_+^{(AB)}=\eta_1^{(A)}\otimes (\eta_2^{(B)})^{c\dagger}, \quad \Phi_-^{(AB)}=\eta_1^{(A)}\otimes (\eta_2^{(B)})^{\dagger},
\end{equation}
 which are linear combinations of the $\ket{r_1 r_2 r_3} \bra{s_1 s_2 s_3}$. Using~\eqref{eq:bispinor-ladder-rule}, each of these is proportional to a wedge product of factors $(1\pm\ii\omega_k)$, $E^k$ or $\bar{E}^k$, where 
\begin{equation}\label{eq:fundamental-holomorphic-vielbein}
	\omega_k\equiv e^{2k-1}\wedge e^{2k}, \quad E^k\equiv e^{2k-1}+\ii e^{2k}.
\end{equation}
More details can be found in Appendix~\ref{app:conventions}, and all the $\Phi_\pm^{(AB)}$ are listed in Table~\ref{tab:all-bilinears}. 

The weight of $\Phi_-^{(AB)}$ under this $\U(1)$ is $w_A-w_B$, while the one of $\Phi_+^{(AB)}$ is $w_A+w_B$, where $w_\pm=\pm 1$ and $w_0=0$. The pair $(\eta^{(+)}_1,\eta_2^{(-)})$ defines an $\SU(3)$-structure, in particular $\Phi_+^{(+-)}\propto \ee^{-\ii J}$, with $J=\omega_1+\omega_2+\omega_3$, and $\Phi_-^{(+-)}\propto E^1\wedge E^2\wedge E^3$. The pair $(-,+)$ defines a second $\SU(3)$ structure and $(++)$, $(--)$ are static $\SU(2)$ structures. 

The frame can be read from the bilinears, \eg $\bar{E}^1\wedge E^2\wedge \bar{E}^3=\frac{2}{\sin^2{\chi}}\ee^{-A}\ee^{\ii a}
\Phi_-^{(-+)}$. To convert the bilinears in Table~\ref{tab:all-bilinears} to those entering~\eqref{eq:6d-bispinor-system}, we write $\eta^I=\sum_A v_A^I \eta^{(A)}$, which gives
\begin{equation}
	\begin{aligned}
		\Phi^{IJ}_+ &=\sum_{AB} v_A^I v_B^J \Phi_+^{(AB)}, \quad 	\Phi^{IJ}_-=\sum_{AB} v_A^I \bar{v}_B^J \Phi_-^{(AB)}, \\
		v^1 &=\left(\tfrac{1}{2},\tfrac{1}{2},0\right),\quad v^2=\left(-\tfrac{\ii}{2},\tfrac{\ii}{2},0\right),\quad v^3=(0,0,1),
	\end{aligned}
\end{equation}
where the order of the components is $(+,-,0)$.

\subsection{The orbits of $\SO(3)_R$} \label{sec:SO3R-orbits} 

On the spinors~\eqref{eq:spinor-parametrisation}, the vectors~\eqref{eq:R-symmetry-vectors-definition} read
\begin{equation}\label{eq:SO3R-frame-Killing}
	K^1=2\ee^A q \,e^1, \quad K^2=2\ee^A q \,e^2, \quad K^3=2\ee^A \sin{2\chi}\, e^3.
\end{equation}
By~\eqref{eq:spinor-parametrisation-angle-dilaton}, $q\neq0$; in fact, if $q=0$, then $\cos a =\cos 2\chi=0$, and~\eqref{eq:spinor-parametrisation-angle-dilaton} would give $\sin a=0$.
Thus, the $K^a$ are linearly independent, and the orbits of $\SO(3)_R$ are three-dimensional, wherever $\sin{2\chi}\neq 0$. Where $\sin\chi=0$, instead, the Killing vector $\frac{y_a}{|y|}K^a$ vanishes and the orbit has dimension at most two. We now argue that this cannot happen on an open set. By~\eqref{eq:R-symmetry-superalgebra}, the $K^a$ cannot all vanish at this locus, so the orbits would be two-spheres. But since there are no invariant one-forms on $S^2$, the metric would be locally a warped product of $S^2$ and a four-dimensional base $B_4$. Now, consider the generator $\hat{K}$ of the $\U(1)\subset\SO(3)_R$ that fixes a point of $S^2$: it rotates only the two directions tangent to the sphere, so at that point $\mathcal{L}_{\hat{K}}\eta\propto\gamma_{12}\eta$. Thus, all the spinors would have charge $\pm\frac{1}{2}$ under this $\U(1)$, while by~\eqref{eq:R-symmetry-superalgebra} the supercharges are a triplet of $\SO(3)_R$, with charges $0,\pm1$. Thus, $\sin{2\chi} \neq 0$ on an open set, and a solution extends to the locus where $\sin{2\chi}=0$  by continuity. We will see an example in Section~\ref{sec:separable-class}, where $\sin{2\chi}=0$ will signal a bolt.

Therefore, near a generic point, $M_6$ is locally $\SO(3)\times B_3$, with $\SO(3)_R$ acting by left multiplication on the first factor. 
Thus, the metric on $M_6$ must be of the form
\begin{equation}\label{eq:M6-metric-on-orbits}
\dd s^2(M_6)=h_{ab}(x)\Sigma^a\Sigma^b+\dd s^2(B_3), \quad \Sigma^a=\sigma^a+A^a,
\end{equation}
where $\sigma^a$ are the left-invariant forms, that satisfy $\dd \sigma^a=-\frac{1}{2}\varepsilon^{abc}\sigma^b\wedge\sigma^c$, and $A^a$ are one-forms on $B_3$ that satisfy
\begin{equation}\label{eq:orbit-frame-differential}
	\dd\Sigma^a=-\tfrac{1}{2}\varepsilon^{abc}\Sigma^b\wedge\Sigma^c+\varepsilon^{abc}A^b\wedge\Sigma^c+G^a,\quad G^a=\dd A^a-\tfrac{1}{2}\varepsilon^{abc}A^b\wedge A^c.
\end{equation}

The Killing vectors $K^a$ are proportional to the generators $R_a$ of the $\SO(3)_R$ left multiplication. The latter obey $[R_a,R_b]=-\varepsilon_{abc}R_c$, while~\eqref{eq:R-symmetry-superalgebra} implies $[K^a,K^b]=2\varepsilon_{abc}K^c$; therefore, $K^a=-2R_a$.
Unlike the fluxes, the spinors are not invariant along the orbits, as can be seen from~\eqref{eq:R-symmetry-superalgebra}. 
In a left-invariant frame, namely one that is built from the $\Sigma^a$ and from one-forms on $B_3$,~\eqref{eq:R-symmetry-superalgebra} is solved by 
\begin{equation}\label{eq:spinor-factorisation}
	\eta^I_{1,2}(g,x)=O(g)^{IJ}\hat{\eta}^J_{1,2}(x), \quad x\in B_3,
\end{equation}
where $g\in\SO(3)$ is a point of the orbit, $O(g)$ is the vector representation of $g$ and $\hat{\eta}^I_{1,2}(x)$ only depend on the point of the base $B_3$. The bilinears transform as $\Phi^{IJ}(g,x)=O^{I}{}_K(g)O^{J}{}_L(g)\hat{\Phi}^{KL}(x)$, where $\hat{\Phi}$ is the corresponding bilinear of $\hat{\eta}$. We call $(T_a)_{IJ}=-\varepsilon_{aIJ}$ the generators in the vector representation, so that $O^{-1}(g)\dd O(g)=\sigma^aT_a$ and 
\begin{equation}\label{eq:covariant-derivative-along-the-orbit}
	\dd \Phi(g,x)=O(g)\,\mathcal{D}\hat{\Phi}(x)\,O(g)^T, \quad \mathcal{D}X\equiv \dd X+\sigma^a\wedge(T_a X+X T_a^T).
\end{equation}
Therefore,~\eqref{eq:6d-bispinor-system} is equivalent to the same system for $\hat{\Phi}$ after replacing $\dd$ with $\mathcal{D}$ and $f^{IJ}$ with $\hat{f}^{IJ}$. Note that $\sigma^a=\Sigma^a-A^a$, so $\mathcal{D}\hat\Phi$ has legs both on the orbit and on $B_3$. A rotation of the $\hat{\eta}^I$ by an element $h(x)$ of $\SO(3)_R$ can be absorbed by the change $g\mapsto g h(x)$, which acts on the $A^a$ by a gauge transformation. We use this freedom, and the choice of the left-invariant frame, to put the $\hat{\eta}^I$ in the form~\eqref{eq:spinor-parametrisation}.

Henceforth, we take all the bilinears to be the ones of $\hat{\eta}$, and we drop the hat.

The $\sigma^a$ are invariant under left multiplication, so the forms $\Sigma^a$ and any frame $(e^4,e^5,e^6)$ on $B_3$ are invariant under $\SO(3)_R$. Therefore, it is sufficient to find the frame at $g=\mathbf{1}\in\SO(3)$, where $K^a=-2R_a$ gives $\Sigma^b(K^a)=-2\delta^{ab}$. Comparing with~\eqref{eq:SO3R-frame-Killing}, we find that the orthonormal frame in which the spinors take the form~\eqref{eq:spinor-parametrisation} is
\begin{equation}\label{eq:SO3R-frame}
	e^1=\QQ\Sigma^1,\quad e^2=\QQ \Sigma^2, \quad  e^3=\PP\Sigma^3, \quad \PP=-\ee^A \sin{2\chi}, \quad \QQ=-\ee^A q,
\end{equation}
together with $(e^4,e^5,e^6)$ pulled back from $B_3$. This fixes $h_{ab}$ in~\eqref{eq:M6-metric-on-orbits} to $h_{ab}=\mathrm{diag}(\QQ^2, \QQ^2, \PP^2)$.
From~\eqref{eq:SO3R-frame} and~\eqref{eq:orbit-frame-differential}, we find
\begin{subequations}
\begin{align}
	\dd e^1 &=\dd(\log \QQ)\wedge e^1+\QQ\left(-\frac{e^{23}}{\QQ\PP}+A^2\wedge \frac{e^3}{\PP}-A^3\wedge\frac{e^2}{\QQ}+G^1\right), \\
	\dd e^2 &=\dd(\log \QQ)\wedge e^2+\QQ\left(-\frac{e^{31}}{\QQ\PP}+A^3\wedge \frac{e^1}{\QQ}-A^1\wedge\frac{e^3}{\PP}+G^2\right), \\
	\dd e^3 &=\dd(\log \PP)\wedge e^3+\PP\left(-\frac{e^{12}}{\QQ^2}+A^1\wedge \frac{e^2}{\QQ}-A^2\wedge\frac{e^1}{\QQ}+G^3\right), \\
	\dd e^i &=\sum_{j<k}C^{i}{}_{jk}e^{jk}, \quad i,j,k=4,5,6, 
\end{align}
\end{subequations}
where the $C^i{}_{jk}$ are functions on $B_3$.

We also define the complex combinations
\begin{equation}
	\sigma^\pm=\sigma^1\pm \ii\sigma^2, \quad A^\pm=A^1\pm \ii A^2. 
\end{equation}
The condition that $\hat{\eta}^I$ have the form~\eqref{eq:spinor-parametrisation} still leaves the freedom of $\U(1)$ rotations $h=\ee^{\theta(x)T_3}$ around $\hat y$, whose action is 
\begin{equation}\label{eq:U1-gauge-A-connection}
	A^3\mapsto A^3-\dd\theta, \quad E^1\mapsto \ee^{-\ii\theta}E^1, \quad E^2\mapsto E^2, \quad E^3 \mapsto \ee^{-\ii\theta}E^3.
\end{equation}
We will fix this freedom in Section~\ref{sec:complex-coordinate}. All in all,~\eqref{eq:6d-bispinor-system} becomes a system of differential and algebraic equations on the three-dimensional base $B_3$, for the functions $A$, $\phi$, $\chi$, $a$, the connection $A^a$ and the frame $(e^4,e^5,e^6)$.

\section{The massive Toda equation} \label{sec:massive-Toda}

In the spinor parametrisation~\eqref{eq:spinor-parametrisation}, we have
\begin{equation}
	f^{IJ}=-\ee^A \cos{2\chi} \varepsilon^{IJ3},\quad \hat y=(0,0,-\ee^{2A}\cos{2\chi}),
\end{equation}
and using~\eqref{eq:spinor-parametrisation} in~\eqref{eq:bispinor-scalar-matrix-1-form-definition}
\begin{equation}
\Imp c^{12}=\ee^A \sin{2\chi}\, e^4, \quad \Imp c^{23}+\ii \Imp c^{31}=-\frac{\ii \ee^A}{q}(\cos{2\chi}\,E^1+\sin{2\chi}\cos a \,\ee^{\ii a}E^3).
\end{equation}

Recalling from~\eqref{eq:spinor-factorisation} that $(\mathcal{D}\hat{y})^a=\dd \hat{y}^a+(\sigma^b T_b \hat{y})^a=\frac{1}{2}\varepsilon^{a}{}_{IJ}\Imp c^{IJ}$, and using $\sigma^a T_a \hat{y}=-\ee^{2A}\cos{2\chi}(\sigma^2, -\sigma^1,0)$, we find 
\begin{subequations}  \label{eq:equivariant-equation}
\begin{align}
	\dd(\ee^{2A}\cos{2\chi}) &=-\ee^A \sin{2\chi}\, e^4, \label{eq:equivariant-equation-1}\\
	\cos{2\chi}\, E^1+\sin{2\chi}\cos a\, \ee^{\ii a}E^3 &=-\ee^A q \cos{2\chi}\, \sigma^+. \label{eq:equivariant-equation-2}
\end{align}
\end{subequations}

These equations have a series of consequences. First, substituting $E^1=\QQ(\sigma^+ + A^+)$ in~\eqref{eq:equivariant-equation-2}, we find 
\begin{equation}\label{eq:equivariant-equation-2-after-frame-substitution}
\cos{2\chi}(\QQ+\ee^A q ) \sigma^++\sin{2\chi}\cos a\, \ee^{\ii a} E^3+\cos{2\chi}\, \QQ A^+=0.
\end{equation}
The part along $\sigma^+$ gives $\QQ=-\ee^A q$, in agreement with~\eqref{eq:SO3R-frame}, while the one along $B_3$ is $\cos{2\chi}\, \QQ A^+=-\sin{2\chi}\cos a\, \ee^{\ii a} E^3$, which implies
\begin{equation}\label{eq:A1-A2}
A^1+\ii A^2=\frac{\ee^{-A} \tan {2\chi} }{q}\cos a\,\ee^{\ii a} E^3.
\end{equation}
We now turn our attention to~\eqref{eq:equivariant-equation-1}, which says that $|y|=|y^a|=\ee^{2A}\cos{2\chi}$ only varies along $e^4$. 
In particular, we use it to define the coordinate $z\equiv 1/|y|$, so that
\begin{equation}\label{eq:coordinate-definition-from-spinor}
\ee^{2A}=\frac{1}{z \cos{2\chi}},\quad e^4=\frac{\ee^{-A}}{z^2 \sin{2\chi}}\dd z.
\end{equation}
Then,~\eqref{eq:equivariant-equation-1} gives
\begin{equation}\label{eq:frame-differential}
\dd \chi=\tfrac{1}{2} \ee^{-A}e^4+\cot{2\chi}\,\dd A, \quad \dd e^4= \frac{1+\cos^2{2\chi}}{\sin^2{2\chi}}e^4\wedge \dd A.
\end{equation}

Note that we are assuming $\sin{2\chi}\neq 0$ and $\cos{2\chi}\neq 0$. We have already argued in Section~\ref{sec:SO3R-orbits} that $\sin{2\chi}\neq 0$ always holds on an open set, but actually $\cos{2\chi}$ cannot vanish on an open set either; in fact, if $\cos{2\chi}=0$ on an open set, then the left-hand side of~\eqref{eq:equivariant-equation-1} would imply $\sin{2\chi}=0$ on the same locus, which is clearly impossible. Where $\cos{2\chi}=0$, by~\eqref{eq:coordinate-definition-from-spinor} either $z\to\infty$ or $\ee^A\to\infty$. We will see some examples in Section~\ref{sec:separable-class} (\cf Table~\ref{tab:acceptable-ends}).

\subsection{The charge sectors}
In order to simplify the computation of~\eqref{eq:6d-bispinor-system}, 
we find it useful to project the components of the system onto their $\so(3)_R\simeq \su(2)_R$ weights. 
The equations~\eqref{eq:6d-bispinor-system-1}–\eqref{eq:6d-bispinor-system-3} are symmetric in $IJ$, so under $ \su(2)_R$ they contain a spin $0$ and a spin $2$ part. 
We can label the spin-2 components by the remaining $\U(1)$ charge, namely the rotations around $\hat{y}$. 
Thus, for a symmetric $L^{IJ}$ we introduce the spin-0 component 
\begin{equation}
\tr L=L^{11}+L^{22}+L^{33},
\end{equation}
and the spin-2 components
\begin{equation}
L^{[0]}=L^{11}+L^{22}-2L^{33}, \quad L^{[\pm 1]}=L^{13}\pm\ii L^{23}, \quad L^{[\pm 2]}=L^{11}-L^{22}\pm 2\ii L^{12},
\end{equation}
split by their $\U(1)$-charge; namely, under the rotation $\ee^{\theta T_3}$ we have $L^{[r]}\mapsto\ee^{\ii r\theta}L^{[r]}$.

The connection term $\sigma\cdot S=\sigma^a\wedge(T_a S+S T_a^T)$ of the covariant derivative in~\eqref{eq:covariant-derivative-along-the-orbit} is the action $\sigma^a T_a$ on each of the two indices; on one index, $\sigma\cdot v=\sigma^aT_a v$. With $v_\pm=v^1\pm \ii v^2$, $v_0=v^3$ and $\sigma^\pm=\sigma^1\pm\ii\sigma^2$, the action reads
\begin{equation}
(\sigma\cdot v)_\pm=\pm\ii\sigma^3v_\pm\mp\ii\sigma^\pm v_0, \quad (\sigma\cdot v)_0=\tfrac{\ii}{2}(\sigma^+v_--\sigma^-v_+),
\end{equation}
and on a symmetric $S$
\begin{subequations} \label{eq:connection-piece-symmetric}
\begin{align}
	\tr(\sigma\cdot S) &=0, \label{eq:connection-piece-symmetric-trace}\\
	(\sigma\cdot S)^{[0]} &=3\ii(\sigma^-\wedge S^{[+1]}-\sigma^+\wedge S^{[-1]}), \label{eq:connection-piece-symmetric-0}\\
	(\sigma\cdot S)^{[\pm 1]} &=\pm\ii \sigma^3\wedge S^{[\pm 1]} \pm \tfrac{\ii}{2}\sigma^\pm\wedge S^{[0]} \mp \tfrac{\ii}{2}\sigma^\mp\wedge S^{[\pm 2]}, \label{eq:connection-piece-symmetric-trace-1}\\
	(\sigma\cdot S)^{[\pm 2]} &= \pm 2\ii \sigma^3\wedge S^{[\pm 2]} \mp 2\ii \sigma^\pm\wedge S^{[\pm1]}. \label{eq:connection-piece-symmetric-trace-2}
\end{align}
\end{subequations}
Note that $\tr \DD S=\dd(\tr S)$, namely there are no connection terms in the trace.

In the rest of this section we will only need the bilinears collected in Table~\ref{tab:section-bilinears}; they follow from Table~\ref{tab:all-bilinears}.

\begin{table}[ht]\centering
\renewcommand{\arraystretch}{1.5}
\setlength{\tabcolsep}{4.5pt}
\small
\begin{tabular*}{\textwidth}{@{\extracolsep{\fill}}lcccc@{}}
\toprule
& spin 0 & \multicolumn{3}{c}{spin 2, by $\U(1)$ charge} \\
\cmidrule(lr){2-2}\cmidrule(l){3-5}
&  $\tr$  &  $[0]$ &  $[+1]$ &  $[+2]$ \\
\midrule
$\Phi_{+,0}$
&  $-\frac{\ee^A}8\bigl(\cos2\chi\sin a+3\ii\cos a\bigr)$ &  $-\frac{\ee^A}2\cos2\chi\sin a$ &  $0$ &  $0$ \\
\addlinespace[3pt]
$\re\Phi_{-,1}$ & $\frac{\ee^A}8\sin2\chi\sin a\,e^4$ & $\frac{\ee^A}2\sin2\chi\sin a\,e^4$ & $\frac{\ii\ee^A\sin a}{8q}\bigl(\cos2\chi\,E^1+\sin2\chi\cos a\,\ee^{\ii a}E^3\bigr)$ & $0$ \\
\bottomrule
\end{tabular*}

\vspace{10pt}

\begin{tabular*}{\textwidth}{@{\extracolsep{\fill}}l
	ccc@{}}
\toprule
& \multicolumn{3}{c}{spin 2, by $\U(1)$ charge} \\
\cmidrule(l){2-4}
& $[0]$ & $[+1]$ & $[+2]$ \\
\midrule
$\Phi_{+,2}$ 
& --- & ---
& 
$\frac{\ii\ee^{2A}}4\sin2\chi\,q\,\ee^{\ii a}\,\sigma^+\wedge E^3$ \\
$\Phi_{+,2}\big|_{\Lambda^2B_3}$ 
& --- & $\frac{\ee^A q\, \ee^{\ii a}}{8\cos {2\chi}} e^4\wedge E^3 +\frac{\ii\ee^{2A}}{8}\sin{2\chi}\,q\,\ee^{\ii a}\,A^3\wedge E^3$ & $0$  \\
\addlinespace[3pt]
$\re\Phi_{-,3}$ 
& --- & --- & $-\frac{\ee^A}4\,\ee^{\ii a}\bigl(e^3+\ii\cos2\chi\,e^4\bigr)\wedge E^1\wedge E^3$ \\
\bottomrule
\end{tabular*}
\caption{The table shows the bilinears used in this section, by form degree (rows) and by $\SO(3)_R$ sector (columns). 
The dash signals components that are not used in the derivation. 
With $\Lambda^2B_3$ we denote the part with no legs on
the fibre. 
}\label{tab:section-bilinears}
\end{table}

\subsection{The scalars}

From the one-form part of~\eqref{eq:6d-bispinor-system-1}, we have
\begin{equation}
\DD (\ee^{2A-\phi}\Phi_{+,0})=\dd(\ee^{2A-\phi}\Phi_{+,0})+\sigma\cdot(\ee^{2A-\phi}\Phi_{+,0})=2\ee^{A-\phi}\Rep\Phi_{-,1}.
\end{equation}
Since $\Phi_{+,0}$ has charge $0$, from~\eqref{eq:connection-piece-symmetric-trace-1} we see that the only connection piece is 
\begin{equation}
(\ee^{2A-\phi}\sigma\cdot \Phi_{+,0})^{[+1]}
=\frac{\ii}{2}\ee^{2A-\phi}\Phi_{+,0}^{[0]} \,\sigma^+=-\frac{\ii}{4}\ee^{3A-\phi}\cos{2\chi}\sin a\,\sigma^+. 
\end{equation}
Explicitly, using Table~\ref{tab:section-bilinears}, the one-form part of~\eqref{eq:6d-bispinor-system-1} gives
\begin{subequations} \label{eq:scalar-sector}
\begin{align}
\tr &:\quad -\tfrac{1}{8}\dd\bigg[\ee^{3A-\phi}(\cos{2\chi}\sin a+3\ii \cos a)\bigg]=\tfrac{1}{4}\ee^{2A-\phi}\sin{2\chi}\sin a\, e^4,\label{eq:scalar-sector-tr} \\
[0] &:\quad  -\tfrac{1}{2}\dd(\ee^{3A-\phi}\cos{2\chi}\sin a)=\ee^{2A-\phi}\sin{2\chi}\sin a\, e^4, \label{eq:scalar-sector-0}\\
[+1] &:\quad  -\tfrac{\ii}{4}\ee^{3A-\phi}\cos{2\chi}\sin a\,\sigma^+=\tfrac{\ii}{4}\ee^{2A-\phi}\frac{\sin a}{q}(\cos{2\chi} E^1+\sin{2\chi}\cos a\,\ee^{\ii a}\, E^3), \label{eq:scalar-sector-1}\\
[+2] &:\quad  0=0. \label{eq:scalar-sector-2}
\end{align}
\end{subequations}
The sector $[+1]$ is proportional to~\eqref{eq:equivariant-equation-2}, so it is already satisfied, while~\eqref{eq:scalar-sector-0} is proportional to $\Rep\eqref{eq:scalar-sector-tr}$. Therefore, the only non-trivial equation to impose is~\eqref{eq:scalar-sector-tr}, which gives 
\begin{equation}
\dd(\ee^{3A-\phi}\cos a)=0, \quad \dd(\ee^{3A-\phi}\cos{2\chi}\sin a)=-2\ee^{2A-\phi}\sin{2\chi}\sin a\, e^4.
\end{equation}
Using~\eqref{eq:equivariant-equation-1} and~\eqref{eq:coordinate-definition-from-spinor}, the second equation becomes
\begin{equation}
\dd\bigg(\frac{\ee^{A-\phi}\sin a}{z}\bigg)+2\ee^{A-\phi}\sin a\frac{\dd z}{z^2}=0\implies\frac{1}{z^2}\dd(z\ee^{A-\phi}\sin a)=0.
\end{equation} 
From~\eqref{eq:spinor-parametrisation-angle-dilaton} and~\eqref{eq:coordinate-definition-from-spinor}, the two constants are
\begin{equation}\label{eq:constants-from-susy}
\ee^{3A-\phi}\cos a=\tfrac{1}{3}\ee^{4A}f \equiv c_0,\quad \frac{\ee^{-A-\phi}\sin a}{\cos{2\chi}}=-F_0.
\end{equation}
(Note that they cannot both vanish at the same time.) We use these equations to write $a$ and $\phi$ in terms of $z$ and $\chi$
\begin{equation}\label{eq:scalars}
\begin{aligned}
\ee^{-\phi+\ii a}&
=\sqrt{\frac{\cos{2\chi}}{z}}(c_0 z^2 \cos{2\chi}-\ii F_0), \quad &
\cos^2 a &=\frac{c_0^2 z^4\cos^2{2\chi}}{c_0^2 z^4\cos^2{2\chi}+F_0^2}, \\ q^2 &=\frac{\cos^2{2\chi}(c_0^2 z^4+F_0^2)}{c_0^2 z^4\cos^2{2\chi}+F_0^2}, \quad & \ee^{-2\phi}q^2 &=\frac{\cos^3{2\chi}}{z}(c_0^2 z^4+F_0^2).
\end{aligned}
\end{equation}
In particular, for $F_0=0$ we have $q=1$ and $\sin a=0$, while for $c_0=0$ we have $q=\cos{2\chi}$ and $\cos a =0$.
\subsection{The complex coordinate on $B_3$} \label{sec:complex-coordinate} 
Next, we consider the $[+2]$ sector of~\eqref{eq:6d-bispinor-system-1} restricting to forms of degree 3. In particular, we focus on its $\sigma^+\wedge\Lambda^2 B_3$ part, where with $\Lambda^2 B_3$ we denote the space of two-forms on $B_3$. We find
\begin{equation}
\eqref{eq:6d-bispinor-system-1}
^{[+2]}\Big|_{\sigma^+\wedge\Lambda^2 B_3}=-\frac{\ii}{4}\sigma^+\wedge\bigg[\dd(\Btconn E^3)-(2\cot{4\chi}\, \ee^{-A} e^4+\ii A^3)\wedge \Btconn E^3\bigg]=0,
\end{equation}
where we have defined
\begin{equation}\label{eq:B3-connection-definition}
\Btconn\equiv \ee^{4A-\phi}\sin{2\chi}\, q\,\ee^{\ii a}.
\end{equation}
Employing~\eqref{eq:coordinate-definition-from-spinor}, this gives
\begin{equation}\label{eq:B3-connection}
\begin{aligned}
\dd(\Btconn E^3)-\ii A^3\wedge \Btconn E^3 &=2\cot{4\chi} \ee^{-A} e^4\wedge \Btconn E^3=\left(\frac{1}{z \sin^2{2\chi}}-\frac{2}{z}\right)\dd z\wedge \Btconn E^3.
\end{aligned}
\end{equation}
The three resulting complex equations fix $\dd e^5$ and $\dd e^6$, let us see how. From~\eqref{eq:B3-connection}, $\dd(\Btconn E^3)$ is the wedge product of a complex one-form with $\Btconn E^3$. Now, since $\Btconn E^3$ and its complex conjugate are linearly independent, the complex Frobenius theorem~\cite{Nirenberg:1957} implies that there exist local coordinates $x$ and $y$ such that $\Btconn E^3$ is proportional to $\dd w$, with $w=x+\ii y$; 
we use the residual $\U(1)\subset \SO(3)_R$, which by~\eqref{eq:U1-gauge-A-connection} shifts $A^3\mapsto A^3-\dd\theta$ and rotates $E^3\mapsto \ee^{-\ii\theta}E^3$ leaving $\Btconn$ invariant, to make this proportionality factor real and positive. 
We take $(z,w,\bar w)$ as coordinates on $B_3$, with $w=x+\ii y$, and we define the function $u$ by
\begin{equation}\label{eq:function-u-definition}
\Btconn E^3=\frac{\ee^{u/2}}{z^2}\dd w,
\end{equation}
which by~\eqref{eq:B3-connection-definition}, ~\eqref{eq:coordinate-definition-from-spinor} and~\eqref{eq:scalars} gives
\begin{equation}\label{eq:w-differential-as-function-of-u}
E^3=\ee^{C-\ii a}\dd w, \quad \ee^{2C}=\frac{z \cos{2\chi}\, \ee^u}{\sin^2{2\chi}(c_0^2 z^4+F_0^2)}.
\end{equation}
In terms of this function $u$,~\eqref{eq:B3-connection} reads
\begin{equation}
\left(\frac{\dd u}{2}-\ii A^3-\frac{\dd z}{z \sin^2{2\chi}}\right)\wedge \dd w=0.
\end{equation}
The $\dd z\wedge \dd w$ component gives
\begin{equation}\label{eq:z-uz-condition}
\sin^2{2\chi}=\frac{2}{z u_z}, \quad A^3_z=0,
\end{equation}
and its $\dd \bar{w}\wedge\dd w$ component is $A^3_{\bar{w}}=-\frac{\ii}{2}\partial_{\bar{w}}u$, which by the reality of $A^3$ gives
\begin{equation}\label{eq:A3-as-functions-of-u}
A^3=\tfrac{\ii}{2}(u_w \dd w-u_{\bar w}\dd\bar{w})=\tfrac{1}{2}(u_y \dd x-u_x \dd y).
\end{equation}
Note that the first equation in~\eqref{eq:z-uz-condition} gives the condition $z u_z>2$ in~\eqref{eq:massive-Toda}.

The other components of the connection $A$ can be written in terms of $u$ and $w$ using \eqref{eq:A1-A2}, \eqref{eq:coordinate-definition-from-spinor}, \eqref{eq:function-u-definition} and~\eqref{eq:scalars}, yielding
\begin{equation}\label{eq:A1-A2-as-function-of-u}
A^1+\ii A^2=m\,\dd w,\quad m\equiv \frac{c_0 z^3 \ee^{u/2}}{c_0^2 z^4+F_0^2}.
\end{equation}
The frame is now completely explicit in terms of the coordinates $z,w$ and the function $u$
\begin{equation}\label{eq:frame-derivation}
\begin{aligned}
e^1+\ii e^2 &=-\ee^A q(\sigma^1+\ii\sigma^2+m\, \dd w), & e^3 &= -\ee^A \sin{2\chi}(\sigma^3+A^3), \\
e^4 &=\frac{\ee^{-A}\dd z}{z^2 \sin{2\chi}}, &e^5+\ii e^6 &=\ee^{C-\ii a}\dd w,
\end{aligned}
\end{equation}
with $A^3$ given by~\eqref{eq:A3-as-functions-of-u}, $m$ given by~\eqref{eq:A1-A2-as-function-of-u} and the rest by~\eqref{eq:scalars}.  

\subsection{Derivation of the massive Toda equation}

We now consider the three-form part of the trace of~\eqref{eq:6d-bispinor-system-1}, which reads
\begin{equation}\label{eq:trace-6d-bispinor-system-1-three-form}
\dd(\ee^{2A-\phi}\tr \Phi_{+,2})-\ee^{2A-\phi}\tr \Phi_{+,0}H=2\ee^{A-\phi}\tr\Rep \Phi_{-,3}.
\end{equation}
By Table~\ref{tab:section-bilinears}, we have
\begin{equation}\label{eq:3-form-part-trace}
\ee^{2A-\phi}\tr\Phi_{+,0}=-\tfrac{1}{8}\ee^{3A-\phi}(\cos{2\chi}\sin a+3\ii \cos a).
\end{equation}
The imaginary part gives, employing~\eqref{eq:constants-from-susy}, $\dd(\ee^{2A-\phi}\tr\Imp\Phi_{+,2})=-\tfrac{3}{8}c_0 H$, leading to
\begin{equation}\label{eq:H-flux-from-6d-bispinors}
H=\dd B_0, \quad B_0=-\frac{8}{3c_0}\ee^{2A-\phi}\tr\Imp\Phi_{+,2}.
\end{equation}
This implies that $H$ is exact\footnote{For $c_0=0$, $\tr\Phi_{+,0}$ is real and the imaginary part of~\eqref{eq:trace-6d-bispinor-system-1-three-form} does not contain $H$, therefore~\eqref{eq:H-flux-from-6d-bispinors} does not apply. In this case, by~\eqref{eq:scalars} $\cos a=0$ and $q=\cos{2\chi}$, and $m=0$ by~\eqref{eq:A1-A2-as-function-of-u}. The imaginary part of~\eqref{eq:trace-6d-bispinor-system-1-three-form} now gives~\eqref{eq:A3-curvature-equation}, so the massive Toda equation~\eqref{eq:massive-Toda-derivation} follows in the $c_0=0$ case as well. It is now the real part of~\eqref{eq:trace-6d-bispinor-system-1-three-form} that determines $H$, which reads 
\begin{equation}
H=\dd B_0, \quad B_0=\frac{F_2}{F_0}=\tan{2\chi}(e^{15}+e^{26})=\frac{\ee^{u/2}}{F_0}(\sigma^1\wedge \dd y-\sigma^2\wedge\dd x).
\end{equation}	
This is the $B_0$ we use in Section~\ref{sec:RR-fluxes-and-sufficiency} and~\ref{sec:Page-fluxes} for the case $c_0=0$.
}, and the Bianchi identity $\dd H=0$ is automatically satisfied. The real part of~\eqref{eq:trace-6d-bispinor-system-1-three-form} has only one non-trivial component along $e^{456}$, and it fixes the $56$ component of the curvature $G^3=\dd A^3-A^1\wedge A^2$ of the connection along the orbits
\begin{equation}\label{eq:A3-curvature-equation}
(G^3)_{56}=\frac{\ee^{-2A}}{q^2}-\frac{4 z^2\cos{2\chi}}{\sin^2{2\chi}}\partial_z A. 
\end{equation}
In this equation everything can be rewritten in terms of the function $u$, therefore it becomes a differential equation for the function $u$. In particular, computing $G^3$ from~\eqref{eq:A3-as-functions-of-u} and using~\eqref{eq:A1-A2-as-function-of-u},~\eqref{eq:A3-curvature-equation} becomes
\begin{equation}\label{eq:Toda-derivation-partial-result}
-\tfrac{1}{2}(u_{xx}+u_{yy})-m^2=\ee^{2C}\bigg[\frac{\ee^{-2A}}{q^2}-\frac{4 z^2\cos{2\chi}}{\sin^2{2\chi}}\partial_z A\bigg]. 
\end{equation}

By~\eqref{eq:coordinate-definition-from-spinor} and~\eqref{eq:z-uz-condition}, we find
\begin{equation}\label{eq:t4-for-Toda}
\partial_z A =-\frac{1}{2z\cos^2{2\chi}}\bigg[\frac{(\ee^u)_{zz}}{u_z^2\ee^u}-\frac{1}{2}\sin^2{2\chi}\bigg], 
\end{equation}
while~\eqref{eq:A1-A2-as-function-of-u},~\eqref{eq:w-differential-as-function-of-u} and~\eqref{eq:scalars} give
\begin{equation}\label{eq:m2-for-Toda}
\frac{\ee^{2C-2A}}{q^2}+m^2=\ee^{2C}\frac{z}{\cos{2\chi}}.
\end{equation}
Finally, substituting~\eqref{eq:t4-for-Toda} and~\eqref{eq:m2-for-Toda} in~\eqref{eq:Toda-derivation-partial-result}, and using~\eqref{eq:w-differential-as-function-of-u} and~\eqref{eq:z-uz-condition},  we find
\begin{equation}\label{eq:massive-Toda-derivation}
u_{xx}+u_{yy}+\frac{z^4}{c_0^2 z^4+F_0^2}(\ee^u)_{zz}=0,
\end{equation}
which is the \emph{massive Toda equation} anticipated in~\eqref{eq:massive-Toda}.

\subsection{The RR fluxes} \label{sec:RR-fluxes-and-sufficiency}
The trace of~\eqref{eq:6d-bispinor-system-3} contains the term $\frac{3}{8}\ee^{4A}\star\lambda F$, and it gives
\begin{equation}\label{eq:bispinor-system-RR-fluxes}
\star\lambda F=\frac{8}{3}\ee^{-4A}\bigg[\dd_H(\ee^{3A-\phi}\tr\Imp\Phi_-)-3\ee^{2A-\phi}\tr\Imp\Phi_+\bigg],
\end{equation}
which gives all the RR fluxes in terms of $H$ and the geometry. 

We write $p^2=\sin^2a+\cos^2{2\chi}\cos^2 a$ and define
\begin{equation}
\Xi=\sin a(e^{15}+e^{26})+\cos a (e^{16}-e^{25}), \quad	\Xi'=\cos a(e^{15}+e^{26})-\sin a(e^{16}-e^{25}),
\end{equation}
and
\begin{equation}
\begin{aligned}
\Theta =\star_3\dd A-\cos{2\chi}\,e^3\wedge\dd A,
\end{aligned}
\end{equation}
and finally
\begin{equation}
\Pi=\omega_1-\omega_3+\tan{2\chi}\cos{a}\,\Xi, \quad \Pi'=\Xi-\tan{2\chi}\cos{a}\,(\omega_1-\omega_3),
\end{equation}
where $\star_3$ is the Hodge star on $B_3$, with $\star_3 e^4=e^{56}$. From~\eqref{eq:bispinor-system-RR-fluxes} we find
\begin{equation} \label{eq:derivation-fluxes-explicit}
\begin{aligned}
F_0&=-\ee^{-A-\phi}\,\frac{\sin{a}}{\cos{2\chi}},\\
F_6 &=-3\,\ee^{-A-\phi}\cos{a}\,\vol_6,\\
F_2&=\ee^{-A-\phi}\cos{a}\,\Big[\omega_2+\frac{p^2}{\cos{2\chi}\,q^2}\,\Pi\Big]-\ee^{-A-\phi}\,\frac{\sin{2\chi}\sin^2{a}}{\cos^2{2\chi}}\,\Xi
-\ee^{-\phi}\frac{4\cos{a}}{\sin{2\chi}}\,\Theta,\\
F_4&=\ee^{-A-\phi}\sin{a}\,\Big[\frac{1-3\cos^2{2\chi}}{q^2}\,\omega_2\wedge\Pi-\omega_2\wedge(\omega_1+3\omega_3)
-\frac{\omega_1\wedge\omega_3}{\cos{2\chi}}\Big] \\
&\hphantom{=}+\ee^{-\phi}\frac{4\sin{a}}{\sin{2\chi}}\,\omega_1\wedge\Theta,\\
H&=\ee^{-A}\sin{a}\,\Big[\frac{1-3\sin^2{2\chi}\cos^2{a}}{q^2}\,e^4\wedge\Pi'-\tan{2\chi}\cos{a}\,e^4\wedge(\omega_1-3\omega_3)
-\frac{e^3\wedge\Xi'}{\cos{2\chi}}\Big]\\
&\hphantom{=}-2\sin{2a}\,\omega_1\wedge\dd A.
\end{aligned}
\end{equation}

When $c_0\neq 0$, these fluxes can be written as in~\eqref{eq:introduction-fluxes}, which we recall here
\begin{equation}\label{eq:derivation-fluxes}
\begin{aligned}
H &=\dd B, \quad F_2=F_0 B+\dd C_1-\frac{1}{2c_0}\Omega, \quad F_4=B\wedge F_2-\frac{F_0}{2}B\wedge B+\dd C_3, \\
F_6 &=-3c_0 \ee^{-4A}\vol_6=-\frac{3c_0 P h q^2 \ee^u}{z^4}\dd x\wedge \dd y\wedge \dd z\wedge \sigma^1\wedge\sigma^2\wedge\sigma^3,
\end{aligned}
\end{equation}
with the potentials
\begin{equation}\label{eq:derivation-potentials}
\begin{aligned}
B&=\frac{F_0}{c_0}\bigg[\frac{\dd z\wedge A^3}{z^4}+\frac{h q^2}{z^3 P}\bigg(c_0\sigma^1+\partial_z(\ee^{u/2})\dd x\bigg)\wedge \bigg(c_0\sigma^2+\partial_z(\ee^{u/2})\dd y\bigg)\bigg], \\
C_1&=c_0 z\bigg[\frac{\sigma^3+A^3}{1+P}-\sigma^3\bigg], \\
C_3 &=\frac{F_0}{z^2}\bigg[\frac{\sigma^3+A^3}{1+P}\wedge\bigg(\sigma^1\wedge\sigma^2-\frac{\dd z\wedge A^3}{z}\bigg)-\frac{1}{2}\sigma^1\wedge\sigma^2\wedge\sigma^3\bigg], \\
\Omega &=\frac{2}{h}\dd z\wedge A^3+(\ee^u)_z \dd x\wedge \dd y ,
\end{aligned}
\end{equation}
where $h$ was introduced in~\eqref{eq:massive-Toda} and $P\equiv \cot^2 {2\chi}$. By~\eqref{eq:z-uz-condition}, $P=\frac{1}{2}z u_z-1$, and the frame~\eqref{eq:frame-derivation} with \eqref{eq:coordinate-definition-from-spinor}, \eqref{eq:w-differential-as-function-of-u} gives the metric and the dilaton \eqref{eq:massive-Toda}--\eqref{eq:AdS4-N3-dilaton}. 
Note that the potential $B_0$ in~\eqref{eq:H-flux-from-6d-bispinors} differs from that of~\eqref{eq:derivation-potentials} by a closed form. More precisely,
\begin{equation}\label{eq:B0-exact}
B_0=B-\dd\lambda, \quad \lambda=\frac{F_0 \sigma^3}{3 c_0 z^3};
\end{equation}
in particular, $B_0$ is globally defined since it is a spinor bilinear. (On the contrary $\lambda$ is not, since $\sigma^3$ is singular where its circle shrinks.)

The Bianchi identities read
\begin{equation}
\dd H=0, \quad \dd F_2-F_0H=-\frac{1}{2c_0}\dd\Omega, \quad \dd F_4-H\wedge F_2=-\frac{1}{2c_0}B\wedge\dd\Omega,
\end{equation}
where from~\eqref{eq:derivation-potentials}
\begin{equation}
\dd\Omega=\frac{1}{h}[u_{xx}+u_{yy}+h(\ee^u)_{zz}]\dd x\wedge \dd y\wedge \dd z.
\end{equation}
Therefore, when the massive Toda is satisfied, the Bianchi identities are satisfied as well. 

For $c_0=0$ the fluxes are \eqref{eq:derivation-fluxes-explicit} with $\cos a=0$; in this case, $\dd F_2=F_0 H$ is an identity, and $\dd F_4=H\wedge F_2$ is again implied by~\eqref{eq:massive-Toda-derivation}.

We have shown that supersymmetry, imposed through the system~\eqref{eq:6d-bispinor-system}, necessarily implies that the solution takes the form~\eqref{eq:massive-Toda}--\eqref{eq:introduction-potentials}. However, we have not imposed all of~\eqref{eq:6d-bispinor-system}. Starting from a function $u$ that satisfies~\eqref{eq:massive-Toda}, writing the fluxes as in~\eqref{eq:introduction-fluxes}--\eqref{eq:introduction-potentials}, and expressing all of the functions appearing in the bispinors (Table~\ref{tab:all-bilinears}) in terms of the function $u$, using the equations derived in this section, it is straightforward to check via computer algebra that all of the components of~\eqref{eq:6d-bispinor-system} hold. Together with the Bianchi identities, this implies the equations of motion, as we have discussed after~\eqref{eq:6d-bispinor-system}. Therefore, away from sources every solution of~\eqref{eq:massive-Toda} defines a local $\mathcal{N}=3$ solution and \textit{vice versa}.

\subsection{Page fluxes} \label{sec:Page-fluxes}

In the following we will impose flux quantisation on our global solutions. Since $\dd F=H\wedge F$ away from sources, the Page fluxes are closed for any potential $B$ such that $H=\dd B$, but they are not gauge invariant in general. The general potential is given by $B=B_0+4\pi^2b$ up to gauge transformations, where $b=b^a\omega_a$ is a closed two-form and $\omega_a$ is an integral basis of $H^2(M_6,\Z)$. Explicitly, the Page fluxes are then
\begin{equation}
\ee^{-B}\wedge F=\ee^{-4\pi^2 b}\wedge \tilde{F}, \quad \tilde{F}\equiv \ee^{-B_0}\wedge F, 
\end{equation}
where we have introduced $\tilde{F}$ as the Page fluxes at $b=0$. In terms of~\eqref{eq:derivation-fluxes}, we have
\begin{subequations}\label{eq:Page-fluxes-definition}
\begin{align}
\tilde{F}_2 &=F_2-F_0 B_0=\dd C_1-\frac{1}{2c_0}\Omega+F_0\dd\lambda,  \\
\tilde{F}_4 &= F_4-B_0\wedge F_2+\frac{F_0}{2}B_0\wedge B_0=\dd C_3+\dd\lambda\wedge \bigg(\dd C_1-\frac{1}{2c_0}\Omega\bigg)+\frac{F_0}{2}\dd\lambda\wedge\dd\lambda,\\
\tilde{F}_6 &=F_6-B_0\wedge F_4+\frac{1}{2}B_0\wedge B_0 \wedge F_2-\frac{F_0}{6}B_0\wedge B_0\wedge B_0.
\end{align}
\end{subequations}
We now define the Page charge of a $p$-cycle
\begin{equation}\label{eq:Page-charges-definition}
n_p(\Sigma_p)=\frac{1}{(2\pi)^{p-1}}\int_{\Sigma_p}\ee^{-4\pi^2 b}\wedge \tilde{F}, \quad n_0=2\pi F_0,
\end{equation}
where we have set the string length $\ell_s=1$; flux quantisation requires\footnote{This is true up to fractional shifts~\cite{Aharony:2009fc, Bergman:2010xd}, which are due to the lower-dimensional charges induced on D-branes. For instance, a D8-brane wrapping $\CP^3$ in $\AdS_4\times \CP^3$ with $m$ units of worldvolume flux sources $(n_0, n_2, n_4, n_6)=(1,m, \frac{m^2}{2}, \frac{m^3}{6})$, up to curvature corrections, so that $n_4-\frac{1}{2}n_2$ is an integer, while $n_4$ is not when $m$ is odd. The precise quantisation conditions are invariant under $b\mapsto b+1$; however, since the shifts are subleading for large charges, we will neglect them.} that $n_p(\Sigma)\in\Z$. The shifts $b^a\mapsto b^a+1$ are large gauge transformations, so they change the charges but not the solution. For this reason, we will characterise the solutions through combinations of the $n_p$ that are $b$-invariant. 

It is now a good time to note that the equations of motion of massive IIA supergravity enjoy two scaling symmetries
\begin{equation}\label{eq:massive-IIA-scaling-symmetries}
g \mapsto L^2 g, \quad \ee^\phi\mapsto g_s\ee^{\phi}, \quad B\mapsto L^2 B,\quad F_p \mapsto \frac{L^{p-1}}{g_s}F_p;
\end{equation}
so, the radius of $\AdS_4$ is $L\ee^A$ in string units and the physical string coupling is $g_s\ee^\phi$, where $A$ and $\phi$ are the ones before the rescaling.
Note that on the general solution~\eqref{eq:massive-Toda}--\eqref{eq:introduction-potentials}  the rescaling acts as
\begin{equation}\label{eq:massive-IIA-scaling-Toda-gauge}
z\mapsto \frac{z}{L^2}, \quad \ee^u\mapsto \frac{L^2}{g_s^2}\ee^u, \quad c_0\mapsto \frac{L^3}{g_s}c_0, \quad F_0\mapsto \frac{F_0}{g_s L},
\end{equation}
leaving $x$ and $y$ unchanged. Moreover, $(c_0, F_0, x, y)\mapsto -(c_0, F_0,x,y)$ merely changes the sign of all RR fluxes. 
Therefore, when $c_0\neq 0$ we set $c_0=1$, and we call this choice the \emph{Toda gauge}. This choice fixes $g_s\propto L^3$, but still allows the rescaling 
\begin{equation}\label{eq:massive-IIA-scaling-remaining}
z\mapsto \frac{z}{L^2}, \quad \ee^u\mapsto \frac{\ee^u}{L^4}, \quad F_0\mapsto \frac{F_0}{L^4},
\end{equation}
which we will fix case by case. In the following, we will work in the Toda gauge and restore the physical scales with~\eqref{eq:massive-IIA-scaling-symmetries}. In particular, restoring the physical scales in the Page charges~\eqref{eq:Page-charges-definition} at $b=0$ and in the free energy~\eqref{eq:free-energy-definition} amounts to
\begin{equation}\label{eq:physical-charges-free-energy-rescaling}
n_p\mapsto \frac{L^{p-1}}{g_s}n_p, \quad \mathcal{F}\mapsto \frac{L^8}{g_s^2}\mathcal{F}.
\end{equation}

\section{Separable solutions} \label{sec:separable-class}
We now turn our attention to finding solutions to the massive Toda equation~\eqref{eq:massive-Toda}. We first try a separable 
Ansatz for the function $u$, namely we take 
\begin{equation}
\ee^u=F(z)g(x,y). 
\end{equation}
Substituting this Ansatz in the massive Toda equation yields
\begin{subequations}
\begin{align}
\partial^2_{x}\log g(x,y) +	\partial^2_{y}\log g(x,y) &=-2 \kappa g(x,y), \\
h(z) F''(z) &=2\kappa.
\end{align}
\end{subequations}
The first equation tells us that $g$ has constant curvature $\kappa\in \R$, while the second one implies 
\begin{equation}\label{eq:separable-F}
F=\kappa c_0^2 z^2+\alpha z+\beta+\frac{\kappa F_0^2}{3 z^2},
\end{equation}
where $\alpha$ and $\beta$ are two arbitrary real constants. 
By rescaling $F$ and $g$ we can restrict to $\kappa=0$ or $\kappa=\pm 1$; we also take the surface $\Sigma$ with metric $g|\dd w|^2$ to be closed. 
From now on, we work in the Toda gauge of Section~\ref{sec:Page-fluxes} with $c_0=1$. 
We will see at the end of Section~\ref{sec:separable-solutions-families} that the $c_0=0$ case is not acceptable.

Since the function $u(x,y,z)$ is real, we need to impose $F>0$, and the positivity condition~\eqref{eq:regularity-condition-massive-Toda} $P>0$. After defining $D\equiv z F'-2F$, they read
\begin{equation}\label{eq:separable-domain-conditions}
F > 0, \quad D\equiv z F'-2F=2FP>0,
\end{equation}
which forces $F'>0$.

The metric~\eqref{eq:AdS4-N3-general-metric-M6} becomes
\begin{equation}\label{eq:6d-metric-separable-case}
\dd s^2(M_6)=\ee^{2A}\left[\frac{D}{2z^2 F}\dd z^2+\frac{2F}{z F'}(\sigma^3+A^3)^2+q^2|\sigma+\hat{m}\sqrt{g}\dd w|^2+\frac{D g |\dd w|^2}{2z^2(1+F_0^2/z^4)}\right], 
\end{equation}
where
\begin{equation}
|\sigma+\hat{m}\sqrt{g}\dd w|^2=(\sigma^1+\hat{m}\sqrt{g}\dd x)^2+(\sigma^2+\hat{m}\sqrt{g}\dd y)^2, \quad 	\hat{m}=\frac{z^3\sqrt{F}}{z^4+F_0^2},
\end{equation}
and
\begin{equation}\label{eq:separable-dilaton}
\ee^{4A}=\frac{F'}{zD}, 
\quad q^2=\left(1+\frac{F_0^2}{z^4}\right)\frac{D}{D+F_0^2 F'/z^3},\quad \ee^{2\phi}=\frac{D}{D+F_0^2 F'/z^3}\ee^{6A},
\end{equation}
with
\begin{equation}\label{eq:separable-D-combo-definition}
D=z F'-2F =-\alpha z-2\beta-4\kappa\frac{F_0^2}{3z^2}.
\end{equation}
\subsection{Acceptable ends and families} \label{sec:separable-solutions-families}
The solution lives on a space parametrised by $z>0$ where~\eqref{eq:separable-domain-conditions} holds. Therefore, it can end at a zero of $F$, where the $\sigma^3+A^3$-circle shrinks (a bolt), at a zero of $D$, where $\cos(2\chi)=0$, or finally at $z\to\infty$. 

Let us now describe the possible ends that we will encounter in the separable families; a summary can be found in Table~\ref{tab:acceptable-ends}.

\subsubsection*{The bolt and $\RP^3$ end}
The first possible end, as we have already anticipated, is a bolt. To be more precise, at a simple root $z_b$ of $F$ with $F'(z_b)>0$, the $\sigma^3+A^3$-circle shrinks and the ten-dimensional metric~\eqref{eq:AdS4-N3-general-metric-ten-dimensional} becomes
\begin{equation}
\dd s^2_{10}\simeq \frac{1}{z_b}\dd s^2(\AdS_4)+\dd r^2+r^2(\sigma^3+A^3)^2+\dd s^2_{\mathrm{bolt}}, \quad r=\frac{\sqrt{2(z-z_b)}}{z_b},
\end{equation}
where $\dd s^2_{\mathrm{bolt}}$ is the metric on the bolt at $z=z_b$
\begin{equation} \label{eq:separable-bolt-metric}
\dd s^2_{\mathrm{bolt}}=\frac{1}{z_b}[(\sigma^1)^2+(\sigma^2)^2]+\frac{z_b^2 F'(z_b)}{2(z_b^4+F_0^2)}g(w)|\dd w|^2.
\end{equation}

For $\kappa=1$ and $\alpha=0$, the solution can also have a smooth end at $z\to\infty$, where the orbit becomes $\RP^3$; we will describe this end in Section~\ref{sec:CP3-family}.
\subsubsection*{The O4-plane}
The other possibility we will encounter is a smeared O4-plane. For $F_0\neq 0$, let $z_*$ be a \emph{simple} zero of $D$, and define $\delta=|z-z_*|$. Then, by~\eqref{eq:separable-dilaton} $\ee^{4A}\propto \delta^{-1}$ and $\ee^{\phi}\propto \delta^{-1/4}$; introducing $H\propto \ee^{-4A}\propto \delta$, the ten-dimensional metric~\eqref{eq:AdS4-N3-general-metric-ten-dimensional} becomes up to constant factors
\begin{equation}
\dd s^2_{10}\simeq H^{-1/2}\big[\dd s^2(\AdS_4)+(\sigma^3+A^3)^2\big]+H^{1/2}\big[\dd \delta^2+|\sigma+\hat{m} \sqrt{g}\dd w|^2+g|\dd w|^2 \big], \quad H\propto \delta.
\end{equation} 
This is the near-horizon of a D4-type object which extends along $\AdS_4$ and the $\sigma^3+A^3$ circle. Since $H$ only depends on $z$, the source is smeared over the $S^2$ of $\sigma^{1,2}$ and over $\Sigma$. The function $H$ vanishes at the source, instead of diverging, so the latter has negative tension, and it corresponds to a smeared O4-plane. (The same holds for $c_0=0$.) 
A smeared O$p$-plane is only acceptable when it is the average of localised O$p$-planes, where the latter are fixed points of an involution that preserves the supersymmetry (see for example~\cite{DeWolfe:2005uu}). In our case, the $\SO(3)_R$ isometry rotates the $S^2$ of $\sigma^{1,2}$, and so an involution that preserves $\N=3$ must act on this $S^2$ as the identity or the antipodal map, but neither map can support an O4. Thus, we will discard solutions ending on O4-planes.

\subsubsection*{The O6-plane}
When $F_0=0$, at a simple zero $z_*$ of $D$, using again $\delta=|z-z_*|$, $\ee^{4A}\propto\delta^{-1}$, $q\to 1$ and $\ee^{\phi}\propto \delta^{-3/4}$. So, the ten-dimensional metric~\eqref{eq:AdS4-N3-general-metric-ten-dimensional} reads
\begin{equation}
\dd s^2_{10}\simeq H^{-1/2}\big[\dd s^2(\AdS_4)+(\sigma^3+A^3)^2+|\sigma+\hat{m} \sqrt{g}\dd w|^2\big]+H^{1/2}\big[\dd \delta^2+g|\dd w|^2 \big], \quad H\propto \delta.
\end{equation} 
The leading behaviour of $H$ shows this is an O6 along $\AdS_4$ and the $\SO(3)_R$ orbit, smeared over $\Sigma$. An involution of $\Sigma$ now commutes with $\SO(3)_R$ and the projection $\eta_2^I=-\ii\gamma_{123}\eta_1^I$ is compatible with supersymmetry. Therefore, localised O6-planes that preserve $\N=3$ cannot be excluded.

Another possible end, sourced by D6-branes, will be described in Section~\ref{sec:D6-family}. 

\begin{table}
\begin{center}\small
\begin{tabular}{llll}
\toprule
End & Locus & Geometry & Acceptable? \\
\midrule
Bolt & $F(z_b)=0$ &  $\sigma^3+A^3$ circle shrinks & Smooth for $\psi\sim\psi+2\pi$\\
$\RP^3$ & $z\to\infty$, $\kappa=1$, $\alpha=0$ &  $w$-sphere shrinks on an $\RP^3$ orbit & Smooth\\
D6 & $z\to\infty$, $\kappa=1$, $\alpha<0$ & $|\alpha|$ D6-branes on $\AdS_4\times\RP^3$ & Acceptable\\
O4 & $D(z_*)=0$, $F_0\neq0$ & O4-plane smeared over $S^2\times\Sigma$ & Not acceptable\\
O6 & $D(z_*)=0$, $F_0=0$ & O6-plane smeared over $\Sigma$ & See Appendix~\ref{app:uplift-O6-planes}\\
\bottomrule
\end{tabular}
\end{center} 
\caption{List of the possible ends}
\label{tab:acceptable-ends}
\end{table}

\subsubsection*{The three cases}
Since~\eqref{eq:separable-domain-conditions} imposes $F'>0$, a zero of $F$ can only be at the lower end of the domain, where there is a bolt if the zero is simple. The lower end can also be a zero of $D$, while the upper end of the domain is either $z\to\infty$ or a zero of $D$: a smeared O4 for $F_0\neq 0$ and a smeared O6 for $F_0=0$. We now discuss the values of the free parameters that lead to acceptable solutions. 
We distinguish three main cases ($\spadesuit$), depending on the sign of $\kappa$.

\begin{itemize}
\item[$\spadesuit$] $\kappa=0$. We have $F=\alpha z+\beta$ and $D=-\alpha z-2\beta$, so~\eqref{eq:separable-domain-conditions} imposes $\alpha>0$, $\beta<0$. The solution extends from a bolt at $z_b=-\beta/\alpha$ to a zero of $D$ at $z_*=2z_b$. We have the following subcases.
\begin{itemize}
\item[$\clubsuit$] $F_0\neq 0$: $z_*$ is a smeared O4, and the solution is not acceptable.
\item[$\clubsuit$] $F_0=0$: $z_*$ is a smeared O6, but at $z_b$ the base $\Sigma$ of the bolt is a torus: this will be discussed in Appendix~\ref{app:uplift-O6-planes}. 
\end{itemize}
\item[$\spadesuit$]  $\kappa=-1$. We have $F''<0$ and $F\to-\infty$ at $z\to \infty$, so the upper end is a zero of $D$, and a solution needs $\max F>0$. The lower end of the domain is the smallest of the two roots of $F$, that we call $z_b$, where $D=z_b F'(z_b)>0$, and $z=z_b$ is a bolt. Between $z_b$ and the maximum of $F$, $D$ is monotonically decreasing since $D'=z F''-F'<0$ and $D=-2F<0$ at the point where  $\max F$ is attained, so $D$ has a unique simple zero between them. Thus, the domain is $z_b<z<z_*$.
\begin{itemize}
\item[$\clubsuit$] 
$F_0\neq 0$: $z_*$ is a smeared O4, and we discard the solution.
\item [$\clubsuit$] $F_0= 0$: now~\eqref{eq:separable-domain-conditions} requires $\alpha>0$ and $-\alpha^2/4<\beta<0$, and $z_*=-2\beta/\alpha$ is a smeared O6. Here the base $\Sigma$ of the bolt has genus $g_{\Sigma}\geq 2$, and this case is left for Appendix~\ref{app:uplift-O6-planes}, as for $\kappa=0$. 
\end{itemize}
\item[$\spadesuit$]  $\kappa=1$. Now $F''>0$, and we distinguish two subcases, depending on the value of $\alpha$.
\begin{itemize}
\item[$\diamondsuit$] $\alpha>0$. $D<0$ at $z\to\infty$, so the upper end is a zero of $D$. For $F_0\neq 0$, this is a smeared O4 and not acceptable. When $F_0=0$,~\eqref{eq:separable-domain-conditions} requires  $\beta<0$, so the solutions run from the bolt at the simple zero $z_b$ of $F$ to a smeared O6 at $z_*=-2\beta/\alpha$ (see Appendix~\ref{app:uplift-O6-planes}).
\item [$\diamondsuit$] $\alpha\leqslant 0$. In this case, $D'=-\alpha+8F_0^2/(3z^3)\geq 0$, so the solution extends to $z\to\infty$. This end is the $\RP^3$ orbit of Section~\ref{sec:CP3-family} for $\alpha = 0$, while it corresponds to $|\alpha|$ D6-branes for $\alpha<0$, as we will see in Section~\ref{sec:D6-family}. Depending on the zeroes of $F$ we have three possible subcases for the lower end; as before, we denote with $z_b$ the largest root of $F$, if it exists. 
\begin{itemize}
\item[$\heartsuit$] If $z_b$ is a simple zero, then $D(z_b)=z_b F'(z_b)>0$ and the lower end at $z_b$ is a bolt. These are the $\CP^3$ family ($\alpha=0$) and the D6 family ($\alpha<0$).
\item[$\heartsuit$] If $z_b$ is a double zero, $F'(z_b)=D(z_b)=0$ and the bolt degenerates. This is the degenerate member of these families, namely the $t\to 0$ limit in Section~\ref{sec:CP3-family}.
\item[$\heartsuit$] If $F$ has no roots for $z>0$, then $D<0$ at $z\to 0$, so the lower end can only be a zero of $D$: a smeared O4 for $F_0\neq 0$, which is not acceptable, while for $F_0=0$ it is a smeared O6 (see Appendix~\ref{app:uplift-O6-planes}).
\end{itemize}
\end{itemize}

\end{itemize}

Let us now comment on the case $c_0=0$. 
From~\eqref{eq:separable-F} and~\eqref{eq:separable-D-combo-definition}, we see that $F$ and $D$ are never both positive at $z\to\infty$, so every solution ends at a zero of $D$; this corresponds to an O4-plane end, so we discard it as in the previous cases.

To summarise, the only separable solutions that we study have $\kappa=1$, $\alpha \leqslant 0$ and start at the largest root of $F$. They are the $\CP^3$ family ($\alpha=0$) that we study in Section~\ref{sec:CP3-family} and the D6 family of Section~\ref{sec:D6-family}. For ease of reference, in the following paragraph we describe their common local geometry.

\subsubsection*{The $\kappa=1$ case}
Henceforth, we will focus on the $\kappa=1$ case. 
Here $g=\frac{4}{(1+|w|^2)^2}$, and we introduce coordinates $(\Ranglea,\Rangleb,\wanglea, \wangleb,\psi)$ on $\SU(2)\times \SU(2)/\U(1)$, with 
\begin{subequations}\label{eq:CP3-invariant-forms}
\begin{align}
\sigma^1+\ii \sigma^2 &=\ee^{-\ii\psi}(\dd \Ranglea+\ii \sin\Ranglea\dd\Rangleb) \quad &\sigma^3 &=\dd\psi+\cos\Ranglea\dd\Rangleb, \label{eq:CP3-invariant-forms-R}\\
\SigmaP^1 &=\dd\wanglea, \quad \SigmaP^2=\sin\wanglea\dd\wangleb, \quad &\SigmaP^3 &=\cos \wanglea\dd\wangleb,\label{eq:CP3-invariant-forms-w}
\end{align}
\end{subequations}
and $\eta=\frac{1}{2}(\sigma^3-\SigmaP^3)$. In these coordinates, the complex coordinate $w$ reads
\begin{equation}
w=\tan\left(\frac{\wanglea}{2}\right)\ee^{\ii\wangleb},\quad \Tangle=\psi-\wangleb,
\end{equation}
while the forms $\sigma^a$ of Section~\ref{sec:massive-Toda} are those above with $\Tangle\equiv\psi-\wangleb$ instead of $\psi$; we have used the residual $\U(1)$ freedom of~\eqref{eq:U1-gauge-A-connection} with $\theta=\wangleb$ to relate the two sets. 
The metric~\eqref{eq:6d-metric-separable-case} becomes
\begin{equation}\label{eq:CP3-metric}
\dd s^2(M_6)=\ee^{2A}\left[\frac{D}{2z^2 F}\dd z^2+\frac{8F}{z F'}\eta^2+q^2\bigg((\sigma^1+\hat{m}\SigmaP^1)^2+(\sigma^2+\hat{m}\SigmaP^2)^2\bigg)+\frac{D \big((\SigmaP^1)^2+(\SigmaP^2)^2\big)}{2z^2(1+F_0^2/z^4)}\right]. 
\end{equation}
The metric is invariant under $\SU(2)\times \SU(2)$, and it is cohomogeneity-one. We now set 
\begin{equation}
J_1=\sigma^1\wedge\sigma^2, \quad J_2=\SigmaP^1\wedge\SigmaP^2, \quad \Omega_I=\sigma^1\wedge\SigmaP^2-\sigma^2\wedge \SigmaP^1,
\end{equation}
so that $\dd \eta=\tfrac{1}{2}(J_2-J_1)$. The potential $B_0$ of~\eqref{eq:B0-exact} is
\begin{equation}
B_0=F_0\left[\frac{2F}{z^3D+F_0^2F'}\bigg(\sigma^1+\big(\sqrt{F}\big)'\SigmaP^1\bigg)\wedge\bigg(\sigma^2+\big(\sqrt{F}\big)'\SigmaP^2\bigg)+\frac{J_1}{3z^3}+\frac{2\dd z\wedge\eta}{z^4}\right], 
\end{equation}  
and the Page fluxes~\eqref{eq:Page-fluxes-definition} at $b=0$ are
\begin{equation}\label{eq:separable-Page-fluxes}
\tilde{ F}_2=-\dd(p_2\eta)-\frac{\alpha}{2}J_1, \quad \tilde{F}_4=\dd\big[\eta\wedge(h_1 J_1+h_2 J_2)\big], \quad \tilde{F}_6=\dd(G J_1\wedge J_2\wedge\eta),
\end{equation}
where
\begin{equation}\label{eq:separable-Page-potentials}
\begin{aligned}
p_2 &=F'-\frac{4F}{F'},\quad h_1-h_2 =\frac{F_0}{3z^3}\left(F'+\frac{8F}{F'}\right),\quad h_2=-\frac{F_0}{3z^3}\left(F'+z+\frac{F_0^2}{3z^3}\right), \\
G &= \frac{W^2+\tfrac{1}{2}F'W-2F}{z^3},\quad W=z+\frac{F_0^2}{9z^3}. 
\end{aligned}
\end{equation}

At a simple zero $z_b$ of $F$ with $F'(z_b)>0$, we have $D=z_b F'(z_b)$, $\ee^{2A}=1/z_b$, $q=1$ and $\hat{m}=0$. The radius $\ee^A \sin{2\chi}=\ee^A \sqrt{\frac{2F}{zF'}}$ of the $\sigma^3+A^3$ circle and the distance $r$ from the bolt are both equal to $\sqrt{2}\ee^A\sqrt{\frac{z-z_b}{z_b}}$ at leading order, so the absence of conical singularities requires $\psi\sim\psi+2\pi$. At fixed $z$, the space is a circle bundle over the two spheres $C_1=\{\Ranglea, \Rangleb\}$ and $C_2=\{\wanglea, \wangleb\}$. At $z=z_b$ the $\psi$-circle shrinks, and the bolt is $Q=C_1\times C_2=S^2\times S^2$, and its metric~\eqref{eq:separable-bolt-metric} becomes
\begin{equation}\label{eq:spherical-bolt}
\dd s^2_{\mathrm{bolt}}=\frac{1}{z_b}[(\sigma^1)^2+(\sigma^2)^2]+\frac{z_b^2 F'(z_b)}{2(z_b^4+F_0^2)}\big[(\SigmaP^1)^2+(\SigmaP^2)^2\big].
\end{equation}

Up to now, we have only described the geometry close to the bolt. Since the topology of $M_6$ also depends on the end at $z\to\infty$, we discuss them separately for the two families.

\subsection{The $\mathbb{CP}^3$ family} \label{sec:CP3-family}
We now set $\kappa=1$ and $\alpha=0$, and work out the corresponding separable solution. We use the remaining scaling~\eqref{eq:massive-IIA-scaling-remaining} to set $\beta=-1$. Explicitly, the solution reads
\begin{equation}\label{eq:CP3-family-metric}
\ee^u=F(z)g(w),\quad F=z^2-1+\frac{F_0^2}{3z^2}=\frac{(z^2-z_b^2)(z^2-z_m^2)}{z^2}, \quad g=\frac{4}{(1+|w|^2)^2},
\end{equation}
with $z_b^2=\frac{1}{2}(1+\sqrt{1-4F_0^2/3})$, $z_m^2=\frac{1}{2}(1-\sqrt{1-4F_0^2/3})$, $0<F_0^2<\frac{3}{4}$ and $z\in[z_b,+\infty)$\footnote{Note that $z_m$ is just the second root of $F$ and plays no role in the domain of $z$.}. Then,
\begin{equation}
F'=2z-\frac{2F_0^2}{3z^3}, \quad D=2-\frac{4 F_0^2}{3z^2}, 
\end{equation}
which are positive on the domain, and~\eqref{eq:separable-dilaton} gives
\begin{equation}
\ee^{4A}=\frac{3z^4-F_0^2}{z^2(3z^2-2F_0^2)}, \quad \ee^{2\phi-6A}=\frac{z^4(3z^2-2F_0^2)}{3z^6+F_0^2 z^4-F_0^4},
\end{equation}
and the potentials are 
\begin{equation}
\begin{aligned}
p_2 &=\frac{2(9z^6-9 F_0^2 z^4+F_0^4)}{3z^3(3z^4-F_0^2)},\quad &h_1 &=\frac{F_0(27 z^8-36 z^6+12 F_0^2 z^4+F_0^4)}{9z^6(3z^4-F_0^2)}, \\
h_2 &=-\frac{F_0(9z^4-F_0^2)}{9 z^6}, \quad &G &=\frac{2}{z^3}-\frac{2F_0^2}{3z^5}-\frac{2F_0^4}{81z^9}.
\end{aligned}
\end{equation}

\subsubsection{Topology of the family} \label{sec:CP3-topology}
For the following it will be convenient to parametrise the family by $t\in (0,1)$
\begin{equation}\label{eq:F0-CP3-parametrisation}
F_0=\sqrt{3}\frac{\sqrt{1-t^2}}{2-t^2}, \quad z_b^2=\frac{1}{2-t^2}, \quad z_m^2=\frac{1-t^2}{2-t^2},
\end{equation}
so that $t\to 1$ is $F_0\to 0$ and $t\to 0$ is the double root $F_0^2=\frac{3}{4}$. Let us take $\ql_1,\ql_2\in\SU(2)$ as the group elements whose left-invariant forms are $\sigma^a$ and $\SigmaP^a$, that is
\begin{equation}
\ql_1^{-1}\dd\ql_1=-\frac{\ii}{2}\sigma^a\tilde{\sigma}_a,\quad \ql_2^{-1}\dd\ql_2=-\frac{\ii}{2}\SigmaP^a\tilde{\sigma}_a,
\end{equation}
where $\tilde{\sigma}_a$ are the Pauli matrices. In explicit coordinates they read $\ql_1=\ee^{-\ii\Rangleb\tilde\sigma_3/2}\ee^{-\ii\Ranglea\tilde\sigma_1/2}\ee^{-\ii\psi\tilde\sigma_3/2}$ and $\ql_2=\ee^{-\ii\wangleb\tilde\sigma_3/2}\ee^{-\ii\wanglea\tilde\sigma_1/2}$. The space is $[z_b,\infty)\times \SU(2)\times \SU(2)$ with the identification $(\ql_1,\ql_2)\sim (\ql_1\ee^{-\ii\lambda\tilde\sigma_3},\ql_2\ee^{-\ii \lambda\tilde\sigma_3})\sim (-\ql_1,\ql_2)$, where the second identification imposes $\psi\sim\psi+2\pi$, and with the orbits at the two ends that collapse as follows.

At the bolt the $\psi$ circle shrinks, and by~\eqref{eq:spherical-bolt}, we have
\begin{equation}\label{eq:CP3-bolt}
\dd s^2_{\mathrm{bolt}}=\sqrt{2-t^2}\bigg[(\sigma^1)^2+(\sigma^2)^2+\frac{t^2}{4-3t^2}\big((\SigmaP^1)^2+(\SigmaP^2)^2\big)\bigg],
\end{equation}
from which we can see that $C_2$ shrinks as $t\to 0$.

At the other end, namely $z\to +\infty$, the $w$-sphere shrinks and $\ee^{2A},\ee^\phi,q,\hat{m}\to 1$. Writing $\rho=1/z$,~\eqref{eq:CP3-metric} becomes
\begin{equation}
\dd s^2\sim \underbrace{\dd \rho^2+\rho^2\dd s^2_w(S^2)}_{\R^3}+\underbrace{(\sigma^1+\SigmaP^1)^2+(\sigma^2+\SigmaP^2)^2+(\sigma^3-\SigmaP^3)^2}_{\RP^3},
\end{equation}
so near $z\to +\infty$ the space is $\R^3\times \RP^3$.

Let us now illustrate the topology of this family of solutions. Let us start with $t=1$ (namely $F_0=0$). We can see $\CP^3=\frac{\C^4\setminus\{\mathbf{0}\}}{\C^*}$ as the space of $2\times 2$ non-zero complex matrices $Z$ up to rescaling, and $(g_1,g_2)\in\SU(2)\times \SU(2)$ acts on it (with a cohomogeneity-one action) by $Z\mapsto g_1 Z g_2^{-1}$. This action brings every $Z$ to a diagonal matrix, so we can choose a point in the orbit
\begin{equation}
Z=\ql_1\tilde{Z}\ql_2^{-1}\in \mathrm{Mat}(2,\C)=\C^4, \quad \tilde{Z}=\cos \tau+\sin\tau \tilde{\sigma}_3,\quad \tau\in [\tfrac{\pi}{4},\tfrac{\pi}{2}],
\end{equation}
so that $\tfrac{1}{2}\tr(Z^\dagger Z)=1$. (With $\tau$ in this interval, every orbit contains exactly one $\tilde{Z}$.) Since $\tr(Z^\dagger Z)$ and $|\det Z|$ are invariant, the orbit can be labelled by $2|\det Z|/\tr(Z^\dagger Z)=|\cos 2\tau|$. 
At $\tau=\pi/4$, $\det Z=0$, so $Z=\sqrt{2}u v^\dagger$ has rank one, with $u=\ql_1\begin{pmatrix}1 \\ 0\end{pmatrix}$ and $v=\ql_2\begin{pmatrix}1 \\ 0\end{pmatrix}$. Hence the bolt is the quadric $\det Z=0$ in $\CP^3$ and $[Q]=2[\CP^2]$; in particular, $C_1$ and $C_2$ are $\CP^1\subset \CP^3$, and each of them generates $H_2(\CP^3,\Z)=\Z$.

At $\tau=\pi/2$, instead, $\tilde{Z}=\tilde{\sigma}_3$ and $-\ii Z=h=-\ii \ql_1\tilde{\sigma}_3\ql_2^{-1}$ is in $\SU(2)$; these matrices generate $\mathrm{P}\U(2)=\RP^3$.
In between, $0<|\cos 2\tau|<1$, the generic orbit is $T^{1,1}/\Z_2$.

In these coordinates, the Fubini--Study metric becomes 
\begin{equation}
\tfrac{1}{4}\big[4\dd \tau^2+4\cos^2 2\tau\,\eta^2+|\sigma-\cos2\tau\,\SigmaP|^2+\sin^22\tau\,|\SigmaP|^2\big],
\end{equation}
which upon the change of coordinates $z=1/\sin 2\tau$ becomes~\eqref{eq:CP3-metric}\footnote{With an overall factor of 4.} at $F_0=0$. Therefore, at $t=1$ the solution is ABJM on $\CP^3$. 

For $0<t<1$, the functions of $z$ change, but the cycles that shrink at both ends and their periods are the same. Therefore, the topology of $M_6$ is $\CP^3$ for every $t\in(0,1]$.

The story is different at $t\to 0$. In this limit, $z_b=1/\sqrt{2}$ is a double root of $F$, and introducing $r=2\sqrt{2(z-z_b)}$ at leading order in $r$ the part of~\eqref{eq:CP3-metric} transverse to $C_1$ becomes
\begin{equation}
\dd r^2+\frac{r^2}{4}\bigg[(\dd \psi+\cos\Ranglea\,\dd\Rangleb-\cos\wanglea\,\dd \wangleb)^2+\dd\wanglea^2+\sin^2\wanglea\,\dd\wangleb^2\bigg].
\end{equation}
If $\psi$ had periodicity $4\pi$, this would be the cone over $S^3$, namely $\R^4$; however, in our family $\psi\sim \psi+2\pi$, so this is $\R^4/\Z_2$. The fibration over $C_1$ gives $S^6/\Z_2$; so the limit is an orbifold with an $A_1$ singularity along $C_1$. Locally it is the solution of~\cite{DeLuca:2018buk}. Explicitly, the map between our coordinates is given by
\begin{equation}
\cos\alpha_{\mathrm{there}}=\frac{z_b}{z}=\frac{1}{\sqrt{2}z},\quad q_{\mathrm{there}}=h=-\ii \ql_1\tilde{\sigma}_3\ql_2^{-1},\quad \tilde{\mu}^i\tilde{\sigma}_i=\ql_1\tilde\sigma_3\ql_1^{-1},
\end{equation}
where $\alpha_{\mathrm{there}}$, $q_{\mathrm{there}}$ and $\tilde{\mu}^i$ are the angle on the hemisphere of $S^4$, the quaternionic coordinate and the coordinates of the $S^2$ of~\cite{DeLuca:2018buk}, respectively. The scales are fixed by imposing
\begin{equation}
L^2_{\mathrm{there}}=2^{-3/8}, \quad \ee^{\phi_{0, \mathrm{there}}}=2^{-1/4},
\end{equation}
where $L_{\mathrm{there}}$ and $\phi_{0, \mathrm{there}}$ are the constants in~\cite[5.1]{DeLuca:2018buk}, which make their $\hat F_{(0)}=\frac{\sqrt{3}}{2}$ like ours.

\begin{figure}[t]
	\centering
	\def\topPsiA{(0.000,0.000) (0.004,0.068) (0.010,0.106) (0.018,0.144) (0.042,0.218) (0.057,0.254) (0.075,0.290) (0.116,0.360) (0.140,0.394) (0.165,0.426) (0.221,0.490) (0.251,0.520) (0.281,0.549) (0.346,0.605) (0.379,0.631) (0.413,0.657) (0.480,0.705) (0.514,0.728) (0.580,0.770) (0.612,0.789) (0.673,0.826) (0.702,0.842) (0.757,0.873) (0.782,0.887) (0.828,0.911) (0.867,0.932) (0.885,0.941) (0.916,0.957) (0.940,0.970) (0.968,0.984) (0.980,0.990) (0.992,0.996) (0.997,0.999) (1.000,1.000)}
	\def\topPsiAE{0.2/0.466,0.4/0.647,0.6/0.782,0.8/0.896,1/1.000}
	\def\topWA{(0.000,0.750) (0.004,0.751) (0.010,0.751) (0.018,0.751) (0.042,0.753) (0.057,0.753) (0.075,0.754) (0.116,0.754) (0.140,0.754) (0.165,0.753) (0.221,0.749) (0.251,0.745) (0.281,0.741) (0.346,0.728) (0.379,0.720) (0.413,0.710) (0.480,0.686) (0.514,0.672) (0.580,0.639) (0.612,0.621) (0.673,0.580) (0.702,0.558) (0.757,0.511) (0.782,0.487) (0.828,0.437) (0.867,0.386) (0.885,0.360) (0.916,0.310) (0.940,0.261) (0.968,0.193) (0.980,0.152) (0.992,0.099) (0.997,0.056) (1.000,0.000)}
	\def\topWAE{0/0.750,0.2/0.750,0.4/0.714,0.6/0.628,0.8/0.467}
	\def\topRA{(0.000,1.044) (0.004,1.044) (0.010,1.043) (0.018,1.041) (0.042,1.036) (0.057,1.033) (0.075,1.030) (0.116,1.023) (0.140,1.019) (0.165,1.015) (0.221,1.006) (0.251,1.002) (0.281,0.998) (0.346,0.990) (0.379,0.987) (0.413,0.984) (0.480,0.979) (0.514,0.977) (0.580,0.974) (0.612,0.974) (0.673,0.973) (0.702,0.974) (0.757,0.976) (0.782,0.977) (0.828,0.980) (0.867,0.983) (0.885,0.985) (0.916,0.989) (0.940,0.992) (0.968,0.995) (0.980,0.997) (0.992,0.999) (0.997,1.000) (1.000,1.000)}
	\def\topRAE{0/1.044,0.2/1.009,0.4/0.985,0.6/0.974,0.8/0.978,1/1.000}
	\def\topPsiB{(0.000,0.000) (0.001,0.024) (0.012,0.085) (0.022,0.116) (0.035,0.147) (0.051,0.177) (0.070,0.208) (0.114,0.268) (0.140,0.298) (0.167,0.328) (0.197,0.357) (0.259,0.415) (0.293,0.444) (0.326,0.472) (0.396,0.528) (0.430,0.554) (0.465,0.581) (0.534,0.632) (0.567,0.657) (0.631,0.704) (0.661,0.727) (0.718,0.770) (0.745,0.790) (0.794,0.828) (0.837,0.862) (0.856,0.878) (0.890,0.905) (0.919,0.929) (0.942,0.949) (0.967,0.971) (0.979,0.981) (0.991,0.992) (0.998,0.998) (1.000,1.000)}
	\def\topPsiBE{0.2/0.360,0.4/0.531,0.6/0.682,0.8/0.833,1/1.000}
	\def\topWB{(0.000,0.000) (0.001,0.024) (0.012,0.085) (0.022,0.116) (0.035,0.147) (0.051,0.177) (0.070,0.208) (0.114,0.268) (0.140,0.298) (0.167,0.327) (0.197,0.356) (0.259,0.412) (0.293,0.438) (0.326,0.464) (0.396,0.512) (0.430,0.534) (0.465,0.554) (0.534,0.588) (0.567,0.601) (0.631,0.618) (0.661,0.622) (0.718,0.618) (0.745,0.611) (0.794,0.587) (0.837,0.550) (0.856,0.528) (0.890,0.477) (0.919,0.421) (0.942,0.363) (0.967,0.276) (0.979,0.222) (0.991,0.149) (0.998,0.072) (1.000,0.000)}
	\def\topWBE{0.2/0.359,0.4/0.515,0.6/0.610,0.8/0.582}
	\def\topRB{(0.000,1.189) (0.001,1.189) (0.012,1.185) (0.022,1.182) (0.035,1.178) (0.051,1.173) (0.070,1.167) (0.114,1.152) (0.140,1.143) (0.167,1.134) (0.197,1.124) (0.259,1.102) (0.293,1.090) (0.326,1.079) (0.396,1.054) (0.430,1.042) (0.465,1.030) (0.534,1.007) (0.567,0.997) (0.631,0.978) (0.661,0.971) (0.718,0.959) (0.745,0.955) (0.794,0.950) (0.837,0.950) (0.856,0.952) (0.890,0.957) (0.919,0.964) (0.942,0.972) (0.967,0.982) (0.979,0.988) (0.991,0.995) (0.998,0.999) (1.000,1.000)}
	\def\topRBE{0/1.189,0.2/1.123,0.4/1.053,0.6/0.987,0.8/0.950,1/1.000}
	\def\toptube#1#2#3#4{\begin{scope}[yshift=#4]
			\fill[#3!12] plot[smooth,tension=0.4] coordinates {#1} -- (1,0) -- (0,0) -- cycle;
			\fill[#3!12,yscale=-1] plot[smooth,tension=0.4] coordinates {#1} -- (1,0) -- (0,0) -- cycle;
			\foreach \xx/\hh in #2 {\draw[#3!55,line width=0.3pt] (\xx,0) ellipse ({0.022*\hh} and {\hh});}
			\draw[#3,thick] plot[smooth,tension=0.4] coordinates {#1};
			\draw[#3,thick,yscale=-1] plot[smooth,tension=0.4] coordinates {#1};
	\end{scope}}
	\def\topaxis{\draw[thick] (0,-7.6) -- (1,-7.6); \fill (0,-7.6) circle (2pt); \fill (1,-7.6) circle (2pt);
		\draw[densely dashed,gray!70] (0,0.9) -- (0,-7.6); \draw[densely dashed,gray!70] (1,0.9) -- (1,-7.6);}
	\begin{tikzpicture}[x=4.6cm,y=0.5cm,lab/.style={font=\footnotesize,align=center,anchor=north},
		row/.style={font=\footnotesize,align=right,anchor=east}]
		\node[row] at (-0.08,0) {$\psi$ circle};
		\node[row] at (-0.08,-3) {$w$-sphere $C_2$};
		\node[row] at (-0.08,-6) {R-symmetry\\sphere $C_1$};
		\node[font=\small,anchor=south] at (0.5,1.5) {$0<t\leqslant1$: $\CP^3$};
		\topaxis
		\toptube{\topPsiA}{\topPsiAE}{gaugecol}{0cm}
		\toptube{\topWA}{\topWAE}{flavourcol}{-1.5cm}
		\toptube{\topRA}{\topRAE}{gray}{-3cm}
		\node[lab] at (0,-7.8) {\strut$z=z_b$: bolt\\$C_1\times C_2$\\normal space $\R^2$};
		\node[lab] at (0.5,-7.8) {\strut generic orbit\\$T^{1,1}/\Z_2$};
		\node[lab] at (1,-7.8) {\strut$z\to\infty$\\$\RP^3$\\normal space $\R^3$};
		\draw[-{Stealth[length=6pt]},thick,gray!70!black] (1.2,-3) -- node[above,font=\footnotesize] {$t\to0$} (1.48,-3);
		\begin{scope}[xshift=7.6cm]
			\node[font=\small,anchor=south] at (0.5,1.5) {$t\to0$: $S^6/\Z_2$};
			\topaxis
			\toptube{\topPsiB}{\topPsiBE}{gaugecol}{0cm}
			\toptube{\topWB}{\topWBE}{flavourcol}{-1.5cm}
			\toptube{\topRB}{\topRBE}{gray}{-3cm}
			\node[lab] at (0,-7.8) {\strut$z=z_b$\\$C_1$\\normal space $\R^4/\Z_2$};
			\node[lab] at (0.5,-7.8) {\strut generic orbit\\$T^{1,1}/\Z_2$};
			\node[lab] at (1,-7.8) {\strut$z\to\infty$\\$\RP^3$\\normal space $\R^3$};
		\end{scope}
	\end{tikzpicture}
	\caption{The figure shows the topology of the $\CP^3$ family. The three rows show the radii of the $\psi$ circle, of the $w$-sphere $C_2$ and of the R-symmetry sphere $C_1$ on the interval $z\in[z_b,+\infty)$. For $0<t\leqslant1$, on the left, the $\psi$ circle shrinks at the bolt $z=z_b$ and the $w$-sphere shrinks at $z\to\infty$, where the $\psi$-circle and $C_1$ form an $\RP^3$; the space is $\CP^3$, and $t=1$ is the ABJM solution. In the limit $t\to0$, on the right, the $w$-sphere shrinks at $z=z_b$ as well, so only $C_1$ is left there; the space becomes $S^6/\Z_2$, with an $A_1$ singularity along $C_1$.}
	\label{fig:CP3-topology}
\end{figure}
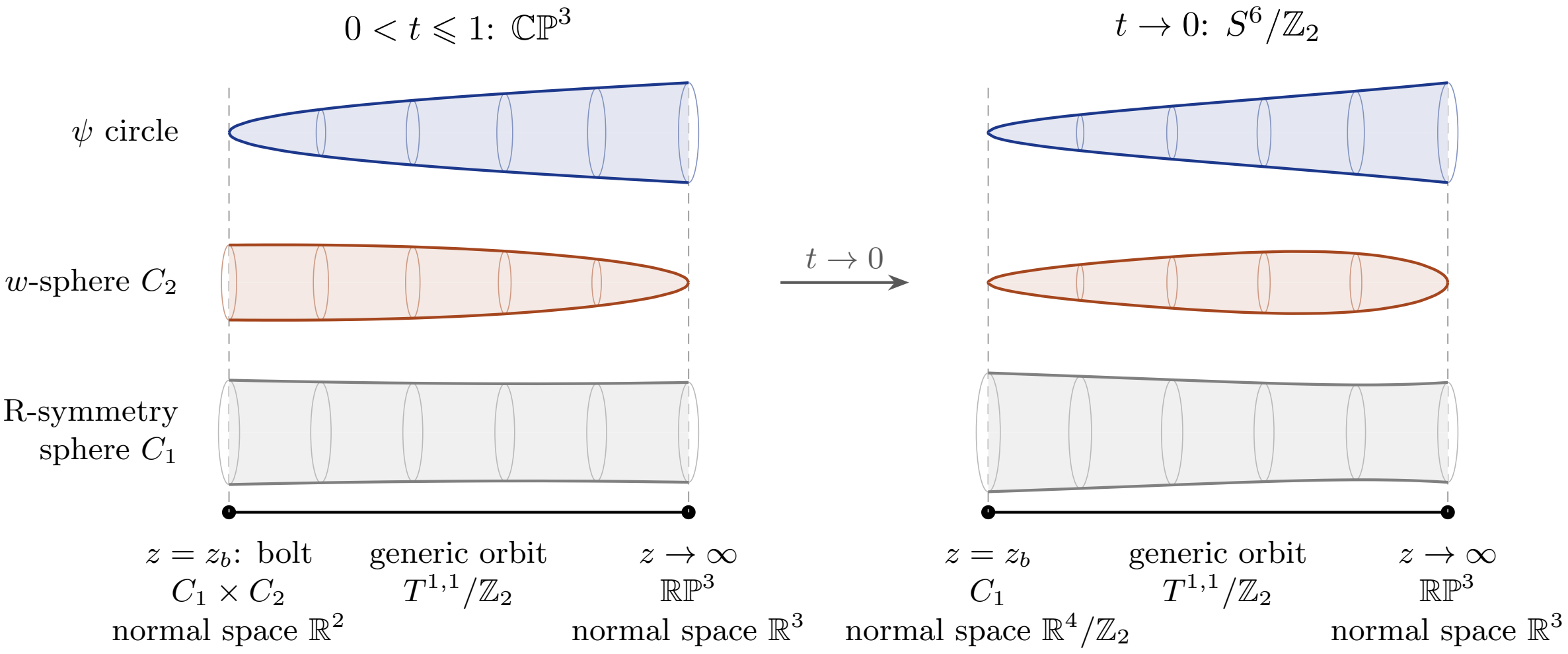

The topology of the family for $t\in [0,1]$ is summarised in Figure~\ref{fig:CP3-topology}.

\subsubsection{Flux quantisation and free energy} \label{sec:flux-quantisation-CP3-family}

We work in the Toda gauge, where we fix the additional scaling~\eqref{eq:massive-IIA-scaling-remaining} setting $\beta=-1$ in~\eqref{eq:CP3-family-metric}. We restore the scales with~\eqref{eq:massive-IIA-scaling-Toda-gauge}; in particular, the physical Romans mass is $F_0/(g_sL)$, where $F_0$ is the value in~\eqref{eq:F0-CP3-parametrisation}.

We showed in Section~\ref{sec:CP3-topology} that each of the spheres $C_1$ and $C_2$ of the bolt generates $H_2(\CP^3,\Z)=\Z$, while the bolt itself $Q=C_1\times C_2$ belongs to the class $[Q]=2[\CP^2]$. The integral cohomology $H^2(\CP^3,\Z)$ is generated by
\begin{equation}
\omega=-\tfrac{1}{2\pi}\dd(\cos 2\chi\, \eta), \quad \text{since } \int_{C_1}\omega=\int_{C_2}\omega=1, 
\end{equation}
so 
\begin{equation}
\int_{Q}\omega^2=2.
\end{equation}
We orient $M_6$ such that $\int_{M_6}\omega^3=1$: this orientation is opposite to $\vol_6$.

Note that there are three independent charges 
\begin{equation}
n_2 \equiv n_2(C_1)=n_2(C_2), \quad n_4\equiv n_4(\CP^2)=\frac{1}{2}n_4(Q), \quad n_6 \equiv n_6(M_6).
\end{equation}
We now present the Page charges~\eqref{eq:Page-charges-definition} at $b=0$. Using~\eqref{eq:separable-Page-potentials} at the bolt, where $F(z_b)=0$,~\eqref{eq:separable-Page-fluxes} restricted at the bolt $Q$ gives
\begin{equation}
\tilde{F}_2\big|_Q=\frac{1}{2}\big[F'(z_b)-\alpha\big]J_1-\frac{1}{2}F'(z_b)J_2, \quad \tilde{F}_4\big|_Q=\frac{F_0 F'(z_b)}{6z_b^3}J_1\wedge J_2,
\end{equation}
and the charges $n_2$ and $n_4$ by integration over $C_1$ and $Q$.  The six-form $\tilde{F}_6$ reads
\begin{equation}
\tilde{F}_6=\dd(GJ_1\wedge J_2\wedge \eta),
\end{equation}
and integrating over the whole $M_6$ yields
\begin{equation*}
n_6=-\frac{16\pi^3}{(2\pi)^5}\int_{z_b}^{\infty}G'(z)\,\dd z=\frac{G(z_b)}{2\pi^2}\,,
\end{equation*}
where we have used that $G$ vanishes at $z\to\infty$ and $\psi\sim \psi+2\pi$.

All in all, in the Toda gauge, with $b=0$, the Page charges read
\begin{equation} \label{eq:kappa-1-charges}
	\begin{aligned}
n_2(C_2) &=F'(z_b), \quad &n_2(C_1) &=F'(z_b) \\
 \tfrac{1}{2}n_4(Q) &=-\frac{F_0 F'(z_b)}{6\pi z_b^3},\quad &n_6 &=\frac{W(z_b)(W(z_b)+\tfrac{1}{2}F'(z_b))}{2\pi^2 z_b^3}.
 \end{aligned}
\end{equation}

The general $B$ field is $B=B_0+4\pi^2 b\omega$. At $b=0$, in the Toda gauge, the charges are given by~\eqref{eq:kappa-1-charges}, and shifting $b$ results in
\begin{equation}\label{eq:b-field-CP3}
n_2\mapsto n_2-b n_0, \quad n_4\mapsto n_4-b n_2+\tfrac{1}{2}b^2 n_0, \quad n_6\mapsto n_6-b n_4+\tfrac{1}{2}b^2 n_2-\tfrac{1}{6}b^3 n_0.
\end{equation}
We now restore the physical scales with~\eqref{eq:massive-IIA-scaling-Toda-gauge}, so that at $b=0$, using~\eqref{eq:F0-CP3-parametrisation}, we have
\begin{equation}\label{eq:CP3-quantised-charges}
n_2=\Lambda t^2, \,\, n_4=-\frac{t^2(1-t^2)\Lambda^2}{2n_0}, \,\, n_6=\frac{(1-t^2)(2+t^2)(4-t^2)\Lambda^3}{6n_0^2}, \,\, \Lambda=\frac{2F_0 L^2}{\sqrt{3}}\sqrt{\frac{2-t^2}{1-t^2}},
\end{equation}
where $n_0=2\pi F_0$ and $F_0$ is now the physical Romans mass. The combinations that do not depend on $b$ are 
\begin{equation}\label{eq:CP3-gauge-invariant-combos}
\mathcal{D}=n_2^2-2n_0 n_4=\Lambda^2 t^2, \quad \mathcal{E}=n_0^2 n_6-n_0n_2 n_4+\frac{n_2^3}{3}=\frac{\Lambda^3(4-3 t^2)}{3}.
\end{equation}
In this way, we have fixed the parameters $(t,L,g_s,b)$  in terms of the charges $(n_0,n_2,n_4,n_6)$.

The putative CFT duals are the $\mathcal{N}=3$ Chern--Simons--matter theories $\U(N_1)_{k_1}\times \U(N_2)_{k_2}$ of~\cite{Gaiotto:2009mv}, with $n_0=k_1+k_2$. We take $n_0>0$ and we write $K=\frac{1}{2}(k_1-k_2)$. As with ABJM, $n_2$ corresponds to the CS level and $n_6$, the D2 charge, is the rank of the gauge group, while $n_4$ corresponds to the difference of the ranks $N_2-N_1$~\cite{Aharony:2008gk, Aharony:2010af}. We take $N_1=N_2=N$; therefore, at leading order in $n_0/K$, and up to large gauge transformations of $B$, we have\footnote{The $O(K)$ term in $n_4$ is due to the fractional shifts discussed in Section~\ref{sec:Page-fluxes} (see also~\cite{Aharony:2009fc, Bergman:2010xd}), and it does not contribute to $\mathcal{D}$ and $\mathcal{E}$ at this order.}
\begin{equation}\label{eq:CP3-charges-large-N}
n_2 \simeq K, \quad n_4 = O(K), \quad n_6 \simeq N \implies \mathcal{D}\simeq K^2, \quad \mathcal{E}\simeq n_0^2 N+\tfrac{1}{3}K^3.
\end{equation}
Employing now~\eqref{eq:CP3-quantised-charges}, we have the relations
\begin{equation}\label{eq:CP3-levels-ranks}
K=\Lambda t, \quad n_0^2 N=\frac{(1-t)(2+t)^2}{3}\Lambda^3,
\end{equation}
and we define
\begin{equation}\label{eq:CP3-xi-definition}
\xi\equiv \frac{n_0^2N}{K^3}=\frac{(1-t)(2+t)^2}{3t^3}.
\end{equation}
So we can label the $\CP^3$ solution by the value of $\xi$, which is monotonically decreasing from $+\infty$ at $t\to 0$ (the $S^6/\Z_2$ limit) to 0 at $t=1$ (ABJM).

We now compute the free energy
\begin{equation}\label{eq:free-energy-definition}
\mathcal{F}=\frac{\pi}{2G_4}=\frac{1}{16\pi^5}\int_{M_6} \ee^{2A-2\phi}\vol_6,
\end{equation}
which, after using $ \ee^{2A-2\phi}\vol_6=\frac{2}{3}z^{-6}(3z^2-2F_0^2)\dd z\wedge J_1\wedge J_2\wedge \eta$ and restoring the scales, becomes
\begin{equation}\label{eq:CP3-free-energy-before-substitution}
\mathcal{F}=\frac{\sqrt{3}\pi}{10}\frac{(1-t^2)^{3/2}(4+t^2)}{n_0^3}\Lambda^5.
\end{equation}
We can rewrite it employing~\eqref{eq:CP3-levels-ranks}:
\begin{equation}\label{eq:CP3-free-energy-for-ABJM-limit}
\frac{\mathcal{F}}{K^{1/2}N^{3/2}}=\frac{9\pi}{10}\frac{(4+t^2)(1+t)^{3/2}}{\sqrt{t}(2+t)^3}.
\end{equation}
In this expression the $n_0$ dependence drops out, so it is particularly handy to compute the $\xi\to 0$ ($n_0^2 N \ll K^3$) limit: this implies $t\to 1$ and~\eqref{eq:CP3-free-energy-for-ABJM-limit} gives
\begin{equation}\label{eq:CP3-free-energy-ABJM-limit}
\mathcal{F}\to \tfrac{\sqrt{2}\pi}{3}K^{1/2}N^{3/2}, \quad \text{for } \xi\to 0,
\end{equation}
which is the ABJM free energy~\cite{Drukker:2010nc}. 

To compute the $\xi\to +\infty$ limit, it is simpler to drop the $K$ dependence in~\eqref{eq:CP3-free-energy-for-ABJM-limit} employing~\eqref{eq:CP3-xi-definition}, so that the expression for the free energy becomes
\begin{equation}\label{eq:CP3-free-energy-for-S6/Z2-limit}
\mathcal{F}=\frac{3^{13/6} \pi}{10} \frac{(t+1)^{3/2} \left(t^2+4\right)}{(1-t)^{1/6} (t+2)^{10/3}} n_0^{1/3} N^{5/3}\,.
\end{equation}
In the $\xi\to +\infty$ limit ($n_0^2 N \gg K^3$), $t\to 0$ in~\eqref{eq:CP3-free-energy-for-S6/Z2-limit} gives
\begin{equation}\label{eq:CP3-free-energy-S6/Z2-limit}
\mathcal{F}\to \frac{3^{13/6}\pi}{5\cdot 2^{7/3}}n_0^{1/3} N^{5/3}\approx 1.348\, n_0^{1/3} N^{5/3}, \quad \text{for } \xi\to +\infty.
\end{equation}
The free energy~\eqref{eq:CP3-free-energy-S6/Z2-limit} is $2^{2/3}$ times the one of~\cite{DeLuca:2018buk}, as expected by the fact that globally our solution is a $\Z_2$ orbifold of theirs. 
Note that this limit does not need $K\gg n_0$; at fixed levels and $N\to\infty$,~\eqref{eq:CP3-gauge-invariant-combos} gives $\frac{4}{3}\Lambda^3\simeq\mathcal E\simeq n_0^2N$ as $t\to0$, and~\eqref{eq:CP3-free-energy-before-substitution} gives
$\mathcal F\to\frac{2\sqrt3\,\pi}{5}\Lambda^5/n_0^3$, which is~\eqref{eq:CP3-free-energy-S6/Z2-limit} again. 

\subsubsection{The matrix model} \label{sec:CP3-matrix-model}

Here we briefly develop the matrix model for the dual theories with $k_1+k_2\neq 0$. The matrix model for ABJM on $S^3$ was developed in~\cite{Kapustin:2009kz}. 

Using supersymmetric localisation, it was shown in~\cite{Kapustin:2009kz} that the $S^3$ partition function of CS--matter theory with two gauge groups $\U(N)_{k_1}\times \U(N)_{k_2}$ with two bifundamental hypermultiplets is an integral over the eigenvalues $\lambda_i$ and $\hat{\lambda}_i$, for $i=1,\ldots, N$ of the scalars of the two vector multiplets
\begin{equation}
Z=\frac{1}{(N!)^2}\int\dd^N\lambda\,\dd^N\hat\lambda\,
\frac{\prod_{i<j}4\sinh^2(\pi\lambda_{ij})\,4\sinh^2(\pi\hat\lambda_{ij})}{\prod_{i,j}4\cosh^2\big(\pi(\lambda_i-\hat\lambda_j)\big)}\,
\ee^{\ii\pi\sum_i(k_1\lambda_i^2+k_2\hat\lambda_i^2)},
\end{equation}
with $\lambda_{ij}=\lambda_i-\lambda_j$ (and analogously for $\hat{\lambda}_{ij}$), and $\mathcal{F}=-\log Z$. We write $k_1=\frac{1}{2}n_0+K$ and $k_2=\frac{1}{2}n_0-K$. 

At large $N$, the ABJM saddle has the form~\cite{Herzog:2010hf, Jafferis:2011zi}
\begin{equation}
\lambda_i=(N/K)^{1/2}x_i+\ii y_i, \quad \hat{\lambda}_i=(N/K)^{1/2}x_i+\ii \hat{y}_i.
\end{equation}
In the $N\to\infty$ limit, the $x_i$ are distributed according to the density $\rho(x)$, with $\int\rho\,\dd x=1$, and the $y_i,\hat{y}_i$ become the functions $y(x),\hat{y}(x)$, whose difference we denote with $\delta(x)=y(x)-\hat{y}(x)$. We adopt the following prescriptions.
\begin{itemize}
\item Since we are interested in the case of $k_1+k_2\neq 0$, the Chern--Simons term is kept. Every eigenvalue contributes with 
\begin{equation}
-\ii \pi K(\lambda_i^2-\hat{\lambda}^2_i)-\ii\pi\frac{n_0}{2}(\lambda_i^2+\hat{\lambda}^2_i)=2\pi K^{1/2}N^{1/2}x_i\delta_i-\ii\pi n_0 \frac{N}{K}x_i^2+\ldots,
\end{equation}
where the dots are subleading in $K/N$ or $n_0/K$. Summing over all the contributions, we get 
\begin{equation}
2\pi K^{1/2}N^{3/2}\int\rho x\delta\,\dd x-\ii \pi n_0 N^2 K^{-1}\int \rho x^2\,\dd x,
\end{equation}
where in the following we will omit $\dd x$, where the integration variable is not ambiguous. 
\item 
When $\Rep(\lambda_i-\lambda_j)$ is large, a pair of eigenvalues of the same gauge node (vector multiplets) contributes, at leading order, $-2\pi |\lambda_{ij}|$ to $\mathcal{F}$, and a pair of eigenvalues of different nodes (hypermultiplets) contributes with the opposite sign, namely $+2\pi|\lambda_i-\hat{\lambda}_j|$. In the sum over all the pairs, these contributions cancel 
as in ABJM, since the matter content is the same, and the fact that $k_1+k_2\neq 0$ plays no role in the argument. In total they give
\begin{equation}
2K^{1/2}N^{3/2}\bigg[\int\frac{\pi}{6}\rho^2+\int\bigg(\frac{\pi}{12}-\pi\delta^2\bigg)\rho^2\bigg]=2\pi K^{1/2}N^{3/2}\int\rho^2\bigg(\frac{1}{4}-\delta^2\bigg),
\end{equation}
where the first addend is the contribution from the vector multiplet and the second one that from the hypermultiplets for $|\delta|\leqslant \frac{1}{2}$. 
\end{itemize}

The free energy can then be obtained by the extremisation of the functional
\begin{equation}\label{eq:CP3-full-functional-free-energy}
\frac{\mathcal{F}_m[\rho,\delta]}{K^{1/2}N^{3/2}}=2\pi\int\rho x\delta+2\pi\int\rho^2\bigg(\frac{1}{4}-\delta^2\bigg)-\ii \pi \xi^{1/2}\int \rho x^2,
\end{equation}   
where $\xi$ is defined by~\eqref{eq:CP3-xi-definition}, namely $\xi^{1/2}=n_0 N^{1/2} K^{-3/2}$.	
At $\xi=0$ this recovers the ABJM functional of~\cite{Herzog:2010hf}, while at $\xi\to\infty$ the first term is subleading and the other two give the saddle of~\cite[Section 8]{Jafferis:2011zi}. 
At fixed $\xi$ all three terms contribute at the same order. Note that for real $\xi>0$ the last term is imaginary, so the functional has no extremum on a real interval with a real density $\rho$. To give it a meaning, we take $n_0$ to be imaginary with $\Imp n_0>0$, so that in~\eqref{eq:CP3-full-functional-free-energy} the last term $-\ii\xi^{1/2}>0$ and the extremisation problem becomes well-defined. Only after the extremisation do we reverse the analytic continuation. In the following the formulas are already the analytically continued ones, where $x$, $\rho$ and $\mu$ are complex.

We now impose the Euler--Lagrange equations, after having implemented the constraint on the normalisation of $\rho$ through a Lagrange multiplier $\mu$. The equations give
\begin{equation}\label{eq:CP3-matrix-model-EL-EOM}
\delta=\frac{x}{2\rho}, \quad \rho=2\mu+\ii \xi^{1/2}x^2.
\end{equation}
At the endpoint $X$ of the domain of $\rho$, we have fixed $\delta(X)=\frac{1}{2}$, so $\rho(X)=X$. Integrating the second in~\eqref{eq:CP3-matrix-model-EL-EOM}, and imposing the normalisation for $\rho$, we get
\begin{equation}\label{eq:CP3-matrix-model-density-normalisation-equation}
4\ii \xi^{1/2} X^3-6X^2+3=0,
\end{equation}
whose root
\begin{equation}\label{eq:CP3-matrix-model-X-extremum}
X=\frac{\sqrt{t} \left(3 \sqrt{t+1}+\ii \sqrt{3} \sqrt{1-t}\right)}{2 (t+2)},
\end{equation}
becomes $1/\sqrt{2}$ when $t=1$, as it should be for ABJM. Among the roots of~\eqref{eq:CP3-matrix-model-density-normalisation-equation}, this is the only one that is real and positive for $-\ii\xi^{1/2}>0$. In particular its analytic continuation is unique; we assume that it commutes with the large-$N$ limit. 
The free energy $\mathcal{F}_m$ is then the value of the functional at the extremum, namely
\begin{equation}
\frac{\mathcal{F}_m}{K^{1/2}N^{3/2}}=\pi\frac{8X^4-18 X^2+27}{60X},
\end{equation}
whose real part, after substituting~\eqref{eq:CP3-matrix-model-X-extremum} becomes exactly~\eqref{eq:CP3-free-energy-for-ABJM-limit} for every $t\in (0,1]$. This agreement then supports the proposed dictionary~\eqref{eq:CP3-charges-large-N}.

\subsection{The D6 family} \label{sec:D6-family}

The $\kappa=1$, $\alpha<0$ solutions of Section~\ref{sec:separable-solutions-families} are the $\CP^3$ family with D6-branes wrapping the $\RP^3$ end. They depend on two parameters: $F_0$ and $\alpha$. In fact, at $z\to\infty$, from~\eqref{eq:separable-dilaton} we have $P\sim-\frac{\alpha}{2 z}$ instead of $\frac{1}{z^2}$ of the $\CP^3$ family. At $z\to\infty$, with $\rho=1/z$ and $H=z^2 P\sim -\frac{\alpha}{2\rho}$, the metric reads
\begin{equation}
\begin{aligned}
\dd s^2_{10} \simeq H^{-1/2}\Big[\dd s^2(\AdS_4)+(\sigma^3+A^3)^2+|\sigma+\sqrt{g}\dd w|^2\Big]+H^{1/2}\bigg[\dd \rho^2+\rho^2\frac{4|\dd w|^2}{(1+|w|^2)^2}\bigg], 
\end{aligned}
\end{equation}
with $\ee^\phi \simeq H^{-3/4}$. The transverse space is $\R^3$ and $H$ is a harmonic function that corresponds to a stack of $|\alpha|$ D6-branes, localised at $\rho=0$ and wrapping $\AdS_4$ times the $\RP^3$ orbit. 

We use the scaling~\eqref{eq:massive-IIA-scaling-remaining} to set $z_b=1$, unlike what we did for the $\CP^3$ family in Section~\ref{sec:CP3-family}, where we used it to set $\beta=-1$; setting $z_b=1$ now results in $\beta=-1-\alpha-\frac{1}{3}F_0^2$. The positivity condition~\eqref{eq:separable-domain-conditions} then imposes
\begin{equation}
-2 <\alpha<0, \quad 0 \leqslant F_0^2 < \frac{3}{2}(2+\alpha).
\end{equation}

The topology of the space is again $\CP^3$, since the shrinking cycles and their periods are the same as those of Section~\ref{sec:CP3-topology}; the only change is that D6-branes now wrap its $\RP^3$ end. An important difference is that $\tilde{F}_2$ is not closed on the D6-branes, so $n_2(C_1)$ and $n_2(C_2)$ now differ, despite the cycles $C_1$ and $C_2$ being homologous inside $\CP^3$. 
In particular, the computation that led to~\eqref{eq:kappa-1-charges}  is mostly unchanged and now the Page charges~\eqref{eq:Page-charges-definition} at $b=0$ read
\begin{equation} \label{eq:D6-charges}
\begin{aligned}
n_2(C_1) &=F'(z_b)-\alpha=\frac{2(3-F_0^2)}{3}, \, &n_2(C_2) &=F'(z_b)=n_2(C_1)+\alpha,\\
\tfrac{1}{2}n_4(Q) &=-\frac{F_0 F'(z_b)}{6\pi z_b^3}=\frac{F_0(2F_0^2-3\alpha-6)}{18\pi},\, &n_6 
&=\frac{(F_0^2+9)(36+9\alpha-4F_0^2)}{324\pi^2}.
\end{aligned}
\end{equation}

The number of D6-branes is then $N_{\mathrm{D6}}=|\alpha|$ in the Toda gauge ($|\alpha| L/g_s$ with the scales restored). Introducing 
\begin{equation}
\bar{n}_2=\frac{n_2(C_1)+n_2(C_2)}{2},
\end{equation}
the shifts of $b$ act as 
\begin{equation}
n_2(C_i)\mapsto n_2(C_i)-b n_0, \quad n_4\mapsto n_4-b \bar{n}_2+\tfrac{1}{2}b^2 n_0, \quad n_6\mapsto n_6-b n_4+\tfrac{1}{2}b^2 \bar{n}_2-\tfrac{1}{6}b^3 n_0.
\end{equation}
We now introduce $\Dsa=\alpha+4$. The invariants are $N_{\mathrm{D6}}$ and 
\begin{equation}
\mathcal{D}=\bar{n}_2^2-2n_0 n_4=\frac{\Dsa^2}{4}-\frac{4 F_0^2}{3}, \quad \mathcal{E}=n_0^2 n_6-n_0\bar{n}_2 n_4+\frac{\bar{n}_2^3}{3}=\frac{\Dsa(\Dsa^2+16 F_0^2)}{24}.
\end{equation}
The free energy in the Toda gauge is
\begin{equation}\label{eq:D6-family-free-energy}
\mathcal{F}=\frac{1}{\pi^2}\int_1^\infty z^{-4} D\, \dd z=\frac{15\Dsa-4F_0^2}{90\pi^2},
\end{equation}
where $D=z F'-2F$, as before. 

We conjecture the CFT dual to be $\U(N)_{k_1}\times \U(N)_{k_2}$ with $N_f$ hypermultiplets transforming in the fundamental; this is the Romans mass generalisation of the ``flavoured'' ABJM theory of~\cite{Gaiotto:2009tk} with chiral multiplets transforming in the fundamentals of the two gauge groups. Since the fundamental group of $\RP^3$ is $\pi_1(\RP^3)=\Z_2$, each D6-brane can carry a $\Z_2$ Wilson line, which decides which node its flavour couples to (\cf~\cite[Section 3.3]{Gaiotto:2009tk}), so $N_f=N_{f,1}+N_{f,2}$. We assume, at leading order in $n_0/K$ with $\xi=n_0^2 N/K^3$ and $\nu_f=N_f/(2K)$ fixed
\begin{equation}\label{eq:D6-holographic-dictionary}
N_f=N_{\mathrm{D6}}, \quad \sqrt{\mathcal{D}}=K+\tfrac{1}{2}N_f,\quad \mathcal{E}=n_0^2 N+\tfrac{1}{3}(K+\tfrac{1}{2}N_f)^3,
\end{equation}
that is~\eqref{eq:CP3-charges-large-N} with $K\mapsto K+\tfrac{1}{2}N_f$. 

Let us define $\Dsd=\sqrt{\mathcal{D}}$ and $\Dss=\Dsa+2\Dsd-4$. In the Toda gauge,~\eqref{eq:D6-holographic-dictionary} gives $N_f=4-\Dsa$ and $K=\frac{1}{2}\Dss$, and we find 
\begin{equation}\label{eq:D6-free-energy}
\nu_f=\frac{4-\Dsa}{\Dss},\quad \xi=\frac{4(\Dsa-2\Dsd)(\Dsa+\Dsd)^2}{3\Dss^3},\quad
\frac{\mathcal{F}}{K^{1/2}N^{3/2}}=\frac{9\pi}{80}\,\frac{(\Dsa+2\Dsd)^{3/2}(20\Dsa-\Dsa^2+4\Dsd^2)}{\sqrt{\Dss}(\Dsa+\Dsd)^3}.
\end{equation}

In the matrix model each fundamental hypermultiplet contributes $\log(2\cosh \pi\lambda_i)$ to the free energy for every eigenvalue; at large $N$ a number $N_f$ of them adds $2\pi\nu_f\int\rho|x|$ to the functional~\eqref{eq:CP3-full-functional-free-energy}. We can then repeat the steps of Section~\ref{sec:CP3-matrix-model}. The second equation in~\eqref{eq:CP3-matrix-model-EL-EOM} now becomes $\rho=2\mu+\ii\xi^{1/2}x^2-2\nu_f |x|$, while~\eqref{eq:CP3-matrix-model-density-normalisation-equation} is replaced by
\begin{equation}
	4\ii\xi^{1/2}X^3-6(1+\nu_f)X^2+3=0.
\end{equation}
The root that is real and positive for $-\ii \xi^{1/2}>0$ is then
\begin{equation}
X=\frac{\sqrt{\Dss}}{\sqrt{\Dsa+2\Dsd}-\ii \sqrt{(\Dsa-2\Dsd)/3}},
\end{equation}
and the real part of the functional at this extremum, that is $\Rep \mathcal{F}_m$, is equal to $\mathcal{F}$ in~\eqref{eq:D6-free-energy} for all $\Dsa,\Dsd$. Note that for $F_0\to 0$, namely $\Dsa=2\Dsd$,~\eqref{eq:D6-free-energy} gives
\begin{equation}
\mathcal{F}=\frac{2\pi}{3}\frac{K+N_f}{\sqrt{2K+N_f}}N^{3/2},
\end{equation}
while for $\Dsa=4$ and $\Dsd=2t$ we recover~\eqref{eq:CP3-free-energy-for-ABJM-limit}. 

Finally, we consider the upper bound $F_0^2=\frac{3}{2}(2+\alpha)$, which corresponds to $\Dss=0$.  Since $F'(z_b)=0$, the sphere $C_2$ shrinks together with the $\psi$-circle, and the space becomes $S^6/\Z_2$ as in the $t\to 0$ limit of Section~\ref{sec:CP3-topology}, but now with $N_f$ D6-branes wrapping $\AdS_4\times \RP^3$. Now we find
\begin{equation}
\frac{n_0^2N}{N_f^3}=\frac{(\Dsa-2)(\Dsa+4)^2}{12(4-\Dsa)^3}, \quad \mathcal{F}= \frac{72 \sqrt{2}\pi}{5}\frac{3\Dsa+4}{\sqrt{4-\Dsa}(\Dsa+4)^3} N_f^{1/2}N^{3/2}.  
\end{equation} 
For $\Dsa\to 4$, namely $N_f^3 \ll n_0^2 N$, the free energy reduces to~\eqref{eq:CP3-free-energy-S6/Z2-limit}, while for $\Dsa\to 2$, namely $F_0\to 0$, it gives $\frac{2\pi}{3}N_f^{1/2}N^{3/2}$. The dual theory is $\U(N)_{n_0/2}\times \U(N)_{n_0/2}$ with $N_f$ fundamental hypermultiplets. This solution corresponds to adding $N_f$ D6-branes to the $\Z_2$ quotient of the $\AdS_4\times S^6$ solution of~\cite{Pang:2015vna, DeLuca:2018buk}. The $\AdS_4\times S^6$ solution is the double cover of ours, and the D6-branes here wrap $\AdS_4\times S^3$ inside it; the dual field theory in this case is~\cite{Pang:2015rwd}, one gauge node and one hypermultiplet in the adjoint, with the addition of $N_f$ hypermultiplets in the fundamental.

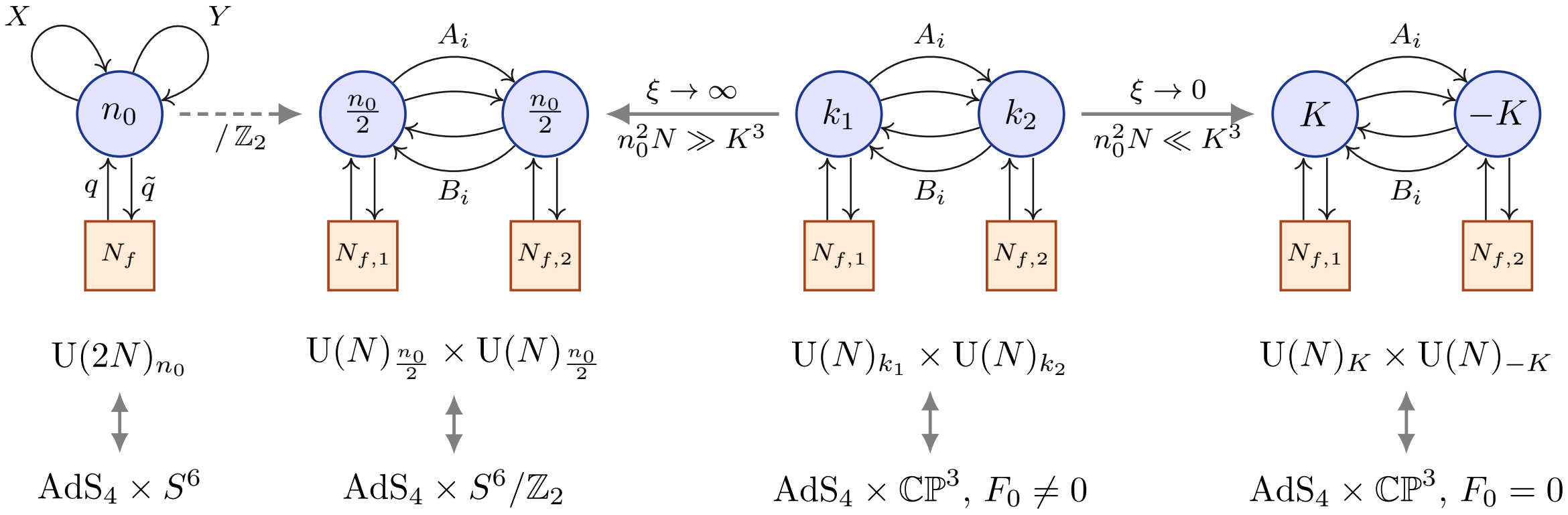
\begin{figure}[!ht]
\centering
\begin{tikzcd}[
ampersand replacement=\&,
cells={nodes={font=\small, anchor=center}},
row sep={14mm,between origins}, column sep={18mm,between origins},
every label/.append style={font=\scriptsize, text=black}]
|[gauge]| n_0
\ar[loop, chiral, out=162, in=108, looseness=7, "X"{pos=.5}]
\ar[loop, chiral, out=72, in=18, looseness=7, "Y"{pos=.5}]
\ar[d, chiral, shift left=.7ex, "\tilde q"]
\ar[r, cover, "/\,\mathbb Z_2"{below}]
\&[6mm]
|[gauge]| \tfrac{n_0}{2}
\ar[r, chiral, bend left=46, "A_i"] \ar[r, chiral, bend left=18]
\ar[d, chiral, shift left=.7ex]
\&
|[gauge]| \tfrac{n_0}{2}
\ar[l, chiral, bend left=46, "B_i"] \ar[l, chiral, bend left=18]
\ar[d, chiral, shift left=.7ex]
\&[11mm]
|[gauge]| k_1
\ar[r, chiral, bend left=46, "A_i"] \ar[r, chiral, bend left=18]
\ar[d, chiral, shift left=.7ex]
\ar[l, limit, "\xi\to\infty"{above}, "n_0^2N\gg K^3"{below}]
\&
|[gauge]| k_2
\ar[l, chiral, bend left=46, "B_i"] \ar[l, chiral, bend left=18]
\ar[d, chiral, shift left=.7ex]
\ar[r, limit, "\xi\to0"{above}, "n_0^2N\ll K^3"{below}]
\&[11mm]
|[gauge]| K
\ar[r, chiral, bend left=46, "A_i"] \ar[r, chiral, bend left=18]
\ar[d, chiral, shift left=.7ex]
\&
|[gauge]| {-}K
\ar[l, chiral, bend left=46, "B_i"] \ar[l, chiral, bend left=18]
\ar[d, chiral, shift left=.7ex]
\\
|[flavour]| \scriptstyle N_f     \ar[u, chiral, shift left=.7ex, "q"] \&
|[flavour]| \scriptstyle N_{f,1} \ar[u, chiral, shift left=.7ex] \&
|[flavour]| \scriptstyle N_{f,2} \ar[u, chiral, shift left=.7ex] \&
|[flavour]| \scriptstyle N_{f,1} \ar[u, chiral, shift left=.7ex] \&
|[flavour]| \scriptstyle N_{f,2} \ar[u, chiral, shift left=.7ex] \&
|[flavour]| \scriptstyle N_{f,1} \ar[u, chiral, shift left=.7ex] \&
|[flavour]| \scriptstyle N_{f,2} \ar[u, chiral, shift left=.7ex]
\\[-4mm]
\mathrm U(2N)_{n_0} \ar[d, dual, shorten <=.1mm, shorten >=.1mm] \&
{} \ar[r, phantom, "\mathrm U(N)_{\frac{n_0}2}\times\mathrm U(N)_{\frac{n_0}2}"{name=T1, anchor=center, font=\small}] \& {} \&
{} \ar[r, phantom, "\mathrm U(N)_{k_1}\times\mathrm U(N)_{k_2}"{name=T2, anchor=center, font=\small}] \& {} \&
{} \ar[r, phantom, "\mathrm U(N)_K\times\mathrm U(N)_{-K}"{name=T3, anchor=center, font=\small}] \& {}
\\[-1mm]
\mathrm{AdS}_4\times S^6 \&
{} \ar[r, phantom, "\mathrm{AdS}_4\times S^6/\mathbb Z_2"{name=S1, anchor=center, font=\small}] \& {} \&
{} \ar[r, phantom, "\mathrm{AdS}_4\times \mathbb{CP}^3{,}\ F_0\neq0"{name=S2, anchor=center, font=\small}] \& {} \&
{} \ar[r, phantom, "\mathrm{AdS}_4\times \mathbb{CP}^3{,}\ F_0=0"{name=S3, anchor=center, font=\small}] \& {}
\ar[from=T1, to=S1, dual] \ar[from=T2, to=S2, dual] \ar[from=T3, to=S3, dual]
\end{tikzcd}
\caption{The figure shows the $\mathcal N=3$ quivers dual to the solutions of Section~\ref{sec:separable-class}, shown on the bottom row. Circles with label $k$ denote gauge groups with CS level $k$, while squares denote flavour groups; each pair of opposite arrows is a hypermultiplet, written as two chiral multiplets in $\N=2$ language. We have $k_{1,2}=\frac{1}{2}n_0\pm K$, and $N_f=N_{f,1}+N_{f,2}$ is the number of D6-branes; $N_f=0$ is the family of Section~\ref{sec:CP3-family}. On the right, there is $\N=3$ ABJM, with flavours for $N_f\neq0$~\cite{Gaiotto:2009tk}, which enhances to $\N=6$ when $N_f=0$. On the left, one can see the $\mathbb Z_2$ quotient of the theory of~\cite{Pang:2015rwd}, which has a single gauge group and two chirals $(X,Y)$ in the adjoint. (Since only $k_1+k_2=n_0$ matters at leading order, we take the two levels to be equal.)} 
\label{fig:quiver-two-nodes}
\end{figure}

A summary of the solutions that we have encountered in this section with their CFT duals can be found in Figure~\ref{fig:quiver-two-nodes}.

\section{Axisymmetric solutions} \label{sec:axisymmetric-class}
In this section we turn our attention to non-separable solutions to the massive Toda. While in general it is very complicated to find solutions in closed form outside the cohomogeneity-one case of Section~\ref{sec:separable-class}, we show that solutions that enjoy at least $\U(1)\times \U(1)$ isometry, that we dub axisymmetric, are governed by a deformation of the Joyce equation. Interestingly, we show that the charges and the free energy can be computed from data on the symmetry axis, without the need to find the solution. We show through a suitable choice of holographic dictionary, that they match the free energy computed from the matrix model of the putative field theory duals, namely the (massive) necklaces of~\cite{Jafferis:2008qz}. We conclude with numerical evidence that such solutions exist.

We work in the Toda gauge of Section~\ref{sec:Page-fluxes} and set $c_0=1$. For ease of notation, in this section we define
\begin{equation}\label{eq:h-Toda-necklace-definition}
\h(z)\equiv z-\frac{F_0^2}{3z^3},\quad \h'(z)=\frac{1}{h(z)}=1+\frac{F_0^2}{z^4},
\end{equation}
so that the massive Toda~\eqref{eq:massive-Toda} reads
\begin{equation}~\label{eq:axisymmetric-intro-massive-Toda}
u_{xx}+u_{yy}+\frac{1}{\h'}(\ee^u)_{zz}=0.
\end{equation}

\subsection{The massive Joyce equation}

We now impose an axisymmetric Ansatz, namely one that enjoys an additional $\U(1)$ isometry on $M_6$ that commutes with the $\SO(3)_R$: 
we write $w=R \ee^{\ii\wangleb}$ and take $u=u(z,R)$. 
Multiplying the massive Toda~\eqref{eq:axisymmetric-intro-massive-Toda} by $R^2$ and introducing $\varrho=R^2\ee^u$, we find
\begin{equation}\label{eq:axisymmetric-equation}
R\,\partial_R(R\,u_R)+\frac{1}{\h'(z)}\varrho_{zz}=0. 
\end{equation}
We introduce a function 
$\y(R,z)$ that satisfies
\begin{equation}\label{eq:axisymmetric-function-integrability-definition}
4\dd \y=-\varrho_z\frac{\dd R}{R}+\h'(z)(R\,u_R+2)\dd z,
\end{equation}
so that taking the differential of~\eqref{eq:axisymmetric-function-integrability-definition} gives~\eqref{eq:axisymmetric-equation}. We now introduce $r\equiv\sqrt{\varrho}=R\ee^{u/2}$ and use $(r,\y)$ as coordinates, taking $z=Z(r,\y)$. Then,~\eqref{eq:axisymmetric-function-integrability-definition} becomes
\begin{equation}\label{eq:axisymmetric-function-integrability-definition-after-change-of-coordinates}
\frac{\dd R}{R}=\frac{\h'(Z)Z_{\y}}{2r}\dd r-\frac{2 Z_r}{r}\dd \y,
\end{equation}
whose integrability condition now reads
\begin{equation}\label{eq:axisymmetric-massive-Joyce}
Z_{rr}-\frac{Z_r}{r}+\frac{1}{4}\partial^2_{\y}\h(Z)=0.
\end{equation}
At $F_0=0$, $\h(Z)=Z$, and in the variables $(r,\y)$ the equation~\eqref{eq:axisymmetric-massive-Joyce} becomes linear
\begin{equation}\label{eq:axisymmetric-Joyce}
Z_{rr}-\frac{Z_r}{r}+\frac{1}{4}Z_{\y\y}=0.
\end{equation}
This is Joyce's equation~\cite{Joyce:1995} in the form of~\cite[Section 5]{Calderbank:2001uz}, see Appendix~\ref{sec:app-Calderbank-Pedersen}. 
In analogy with the main PDE, we will refer to~\eqref{eq:axisymmetric-massive-Joyce} with the nomenclature \emph{massive Joyce equation}. An elementary solution of~\eqref{eq:axisymmetric-Joyce} is clearly given by
\begin{equation}\label{eq:joyce-elementary-solution}
Z=\sqrt{r^2+4(\y-t)^2},
\end{equation}
where $t$ is a real constant.
Given the linearity of the equation, one can construct solutions of~\eqref{eq:axisymmetric-Joyce} by superpositions of the elementary solution~\eqref{eq:joyce-elementary-solution}, namely
\begin{equation}\label{eq:axisymmetric-centre-superposition}
Z=\sum_i\alpha_i\sqrt{r^2+4(\y-t_i)^2},
\end{equation}
where $\alpha_i$ and $t_i$ are real 
constants. 
In terms of $Z/\sqrt{r}$, these are the multipole solutions of~\cite[Section 9]{Calderbank:2001uz}. 
Note that when $F_0$ is non-zero, the equation~\eqref{eq:axisymmetric-massive-Joyce} is no longer linear, and a superposition of elementary solutions is not a solution any more.

We now define
\begin{equation}\label{eq:axcombo-definition}
\axcombo=\h'(Z)Z^2_\y+4Z^2_r,
\end{equation}
so that the functions in~\eqref{eq:AdS4-N3-metric-functions} become
\begin{equation}\label{eq:axisymmetric-fields}
u_z=\frac{8 Z_r}{r\axcombo},\quad R\, u_R=\frac{4 Z_{\y}}{\axcombo}-2,\quad \ee^u=\frac{r^2}{R^2},\quad \sin^2{2\chi}=\frac{r\axcombo}{4Z Z_r}, 
\end{equation}
and the regularity condition~\eqref{eq:regularity-condition-massive-Toda} reads
\begin{equation}\label{eq:axisymmetric-conditions}
Z_r>0,\quad \cos^2{2\chi}=1-\frac{r\axcombo}{4Z Z_r}>0. 
\end{equation}

We use the same angles and left-invariant forms in~\eqref{eq:CP3-invariant-forms-R} of Section~\ref{sec:separable-class}. 
Recall that the potentials~\eqref{eq:introduction-potentials} are written in the frame of Section~\ref{sec:massive-Toda}, where the left-invariant forms $\sigma^a$ contain $\gamma=\psi-\phi_2$ instead of $\psi$.
The isometry algebra is $\mathfrak{so}(3)_R\oplus \mathfrak{u}(1)$, whose space of orbits is the half-plane $r \geq 0$. The connection part of the fibration reads
\begin{equation}
\Sigma^3=\sigma^3+A^3=\dd\psi+\cos\Ranglea \dd\Rangleb-\frac{2 Z_{\y}}{\mathcal{K}}\dd\wangleb.
\end{equation} 
By~\eqref{eq:introduction-potentials} the two-form $\Omega$ can be written as
\begin{equation}\label{eq:axisymmetric-potentials}
\Omega=\dd\Psi\wedge \dd\wangleb,\quad \Psi=2\h(z)-4\y.
\end{equation}

In order to understand the topology of the solutions, let us expand in powers of $r$ near the axis $r=0$. The operator $\partial^2_{r}-\frac{1}{r}\partial_r$ lowers any power of $r$ by two, so at leading order in $r$ at $r=0$,~\eqref{eq:axisymmetric-massive-Joyce} is $Z_{rr}-Z_r/r=0$. A smooth solution of this equation on the axis contains in its expansion $\Zz(\y)\equiv Z(0,\y)$ and $\Zt(\y)$ as the coefficient of the term $r^2$. The source term $\frac{1}{4}\partial^2_{\y}\h(\Zz)$ can be matched at order $r^0$ by $r^2\log r$ on which the leading-order equation gives 2.

The general solution at $r=0$ is then
\begin{equation}\label{eq:axisymmetric-Z-expansion}
Z(r,\y)=\Zz(\y)+r^2 \Zt(\y)-\tfrac{1}{8}\partial^2_{\y}\h(\Zz)r^2\log r+\ldots,
\end{equation}
where $\Zz(\y)$ and $\Zt(\y)$ are the only free data: the higher orders are completely determined by them. 
The logarithm terms, however, are forbidden by regularity of the metric. 
In fact, by the expansion~\eqref{eq:axisymmetric-Z-expansion}
\begin{equation}
Z_r\simeq -\tfrac{r}{4}\partial_{\y}^2\mathcal H(\Zz)\log{r} \stackrel{\eqref{eq:axisymmetric-fields}}{\implies}\sin^2{2\chi}\simeq -\frac{\h'(\Zz)\,\Zz'^2}{\Zz\,\partial_{\y}^2\h(\Zz)\log{r}}\to 0,
\end{equation}
consequently the metric at fixed $(\Ranglea,\Rangleb,\psi,\y)$ behaves as
\begin{equation}
\dd s^2_{(r,\wangleb)}\simeq |\log r| \dd r^2+\frac{\dd\wangleb^2}{|\log r|}\equiv \dd\rho^2+\frac{\dd\wangleb^2}{|\log \rho|}, \quad \rho=r\sqrt{|\log r|},
\end{equation}
which is clearly singular. Therefore, a smooth solution has no logarithm, that is
\begin{equation}\label{eq:necklace-piecewise-continuity}
\partial^2_{\y}\h(\Zz)=0,
\end{equation}
or, in other terms, $\h(\Zz)$ is piecewise linear on the $r=0$ axis. The expansion~\eqref{eq:axisymmetric-Z-expansion} then becomes
\begin{equation}\label{eq:axisymmetric-Z-expansion-no-logarithms}
Z(r,\y)=\Zz(\y)+r^2 \Zt(\y)+\ldots.
\end{equation} 

We now use the language of \emph{rod structures}~\cite{Harmark:2004rm}; 
we call \emph{rod} an interval of the axis on which $\h(\Zz)$ is linear, with slope 
\begin{equation}\label{eq:axisymmetric-slope}
\slope=\h'(\Zz)\Zz'=\partial_{\y} \h(\Zz),
\end{equation}
and \emph{nut} a point where the slope $\slope$ is discontinuous. 

To see which circle shrinks, we consider on a rod with slope $\slope$ the vector
\begin{equation}
\uax_{\slope}=\slope\partial_{\wangleb}+2\partial_{\psi}, 
\end{equation}
whose norm reads
\begin{equation}\label{eq:necklace-vector-shrinking-cycle-norm}
|\uax_{\slope}|^2=\frac{4\ee^{2A}}{1+P}\bigg(1-\frac{\slope Z_\y}{\axcombo}\bigg)^2+\frac{\slope^2 h (1+P)^2}{z^4(1+P-h)}\ee^{-2A}r^2.
\end{equation}
On a rod (so $r\to 0$), we have $Z_{\y}\simeq \Zz'$ and $Z_r\simeq 2r\Zt\to 0$, so~\eqref{eq:axcombo-definition} gives $\mathcal{K}\simeq \h'(\Zz)\Zz'^2\simeq \slope \Zz'$. Then, for $\slope=0$, since $P\to\infty$,~\eqref{eq:necklace-vector-shrinking-cycle-norm} gives $|\uax_{0}|=2|\partial_\psi|=0$, so the $\psi$-circle shrinks; when $\slope\neq 0$ this still gives $|\uax_{\slope}|\to 0$. So for any $\slope$, the shrinking cycle is generated by $\uax_{\slope}$.

From~\eqref{eq:axisymmetric-function-integrability-definition-after-change-of-coordinates}, we find at fixed $\y$
\begin{equation}
\partial_r\log R=\frac{\h'(Z)Z_\y}{2r}\simeq \frac{\h'(\Zz)\Zz'}{2r}=\frac{\slope}{2r},
\end{equation}
from which $R\propto r^{\slope/2}$ at $r\to 0$. Moreover, plugging \eqref{eq:axisymmetric-Z-expansion-no-logarithms} in~\eqref{eq:axisymmetric-fields}, on a rod with $\slope\neq 0$ we find $u_z\to 16 \h'(\Zz)\Zt/\slope^2$, $R u_{R}\to \frac{4}{\slope}-2$ and $\ee^u\propto R^{\frac{4}{\slope}-2}$. We then distinguish three types of rods.
\begin{itemize}
\item $\slope=0$, which implies $u_z\to\infty$ with $R$ constant in $r$ and the circle generated by
$\partial_\psi$, that is the $\sigma^3+A^3$ circle, shrinks. This is the type of bolt that we have met in Section~\ref{sec:separable-class}; note that for $n=2$, $\sigma^3+A^3$ is twice the one-form $\eta$ of Section~\ref{sec:CP3-family}.
\item $\slope=\pm 2$, which implies $R\to 0$ for $\slope=2$ and $R\to\infty$ for $\slope=-2$. Since $\ee^u\propto R^{4/\slope-2}$, for $\slope=2$ $\ee^u$ is finite at $w=0$, while for $\slope=-2$ $\ee^u\propto R^{-4}$ and $\ee^u |\dd w|^2\propto |\dd w'|^2$ with $w'=1/w$ is regular at $w'=0$; hence, these rods are the poles of the $w$-sphere.
\item Generic $\slope$: the $w$-sphere has conical singularities generically, but the total space can be smooth, since the circle that shrinks is a combination of $\partial_\psi$ and $\partial_{\wangleb}$, as we will see below.
\end{itemize}

\subsection{The necklace family}
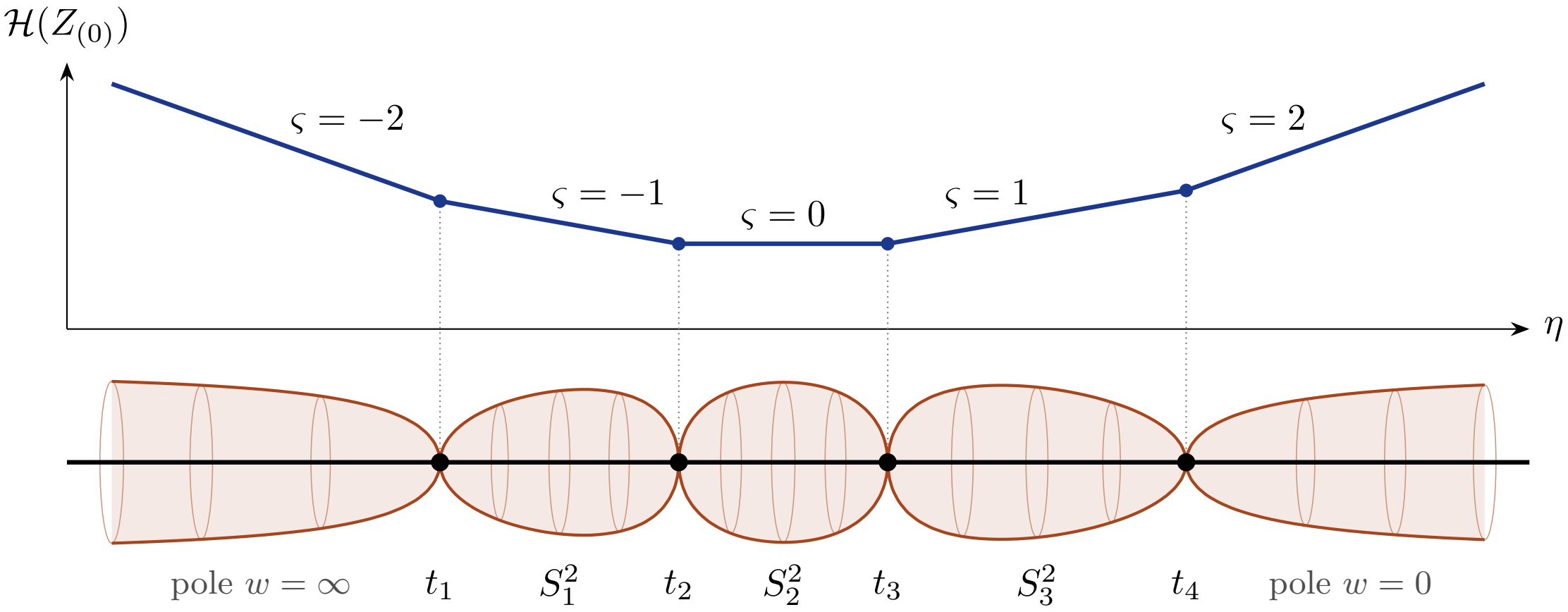
\begin{figure}[t]
	\centering
	\def\nkSA{(-2.400,0) (-2.393,0.069) (-2.373,0.137) (-2.339,0.202) (-2.293,0.265) (-2.235,0.324) (-2.166,0.379) (-2.087,0.428) (-2.000,0.473) (-1.906,0.511) (-1.807,0.542) (-1.704,0.567) (-1.600,0.584) (-1.496,0.593) (-1.393,0.594) (-1.294,0.584) (-1.200,0.565) (-1.113,0.535) (-1.034,0.493) (-0.965,0.438) (-0.907,0.371) (-0.861,0.291) (-0.827,0.201) (-0.807,0.103) (-0.800,0)}
	\def\nkSB{(-0.800,0) (-0.794,0.096) (-0.776,0.189) (-0.747,0.277) (-0.706,0.356) (-0.655,0.426) (-0.595,0.487) (-0.526,0.538) (-0.450,0.580) (-0.368,0.612) (-0.281,0.634) (-0.191,0.648) (-0.100,0.653) (-0.009,0.649) (0.081,0.636) (0.168,0.614) (0.250,0.582) (0.326,0.541) (0.395,0.489) (0.455,0.428) (0.506,0.357) (0.547,0.277) (0.576,0.190) (0.594,0.096) (0.600,0)}
	\def\nkSC{(0.600,0) (0.609,0.115) (0.634,0.224) (0.676,0.322) (0.734,0.408) (0.807,0.478) (0.893,0.534) (0.991,0.576) (1.100,0.605) (1.217,0.622) (1.341,0.628) (1.469,0.625) (1.600,0.613) (1.731,0.593) (1.859,0.565) (1.983,0.531) (2.100,0.490) (2.209,0.444) (2.307,0.392) (2.393,0.335) (2.466,0.274) (2.524,0.209) (2.566,0.141) (2.591,0.071) (2.600,0)}
	\def\nkOL{(-2.400,0) (-2.410,0.082) (-2.439,0.161) (-2.488,0.236) (-2.556,0.304) (-2.644,0.364) (-2.752,0.418) (-2.879,0.464) (-3.026,0.504) (-3.192,0.539) (-3.378,0.568) (-3.583,0.593) (-3.808,0.614) (-4.052,0.632) (-4.316,0.647) (-4.600,0.660)}
	\def\nkOR{(2.600,0) (2.609,0.072) (2.636,0.143) (2.680,0.209) (2.742,0.272) (2.822,0.328) (2.920,0.380) (3.036,0.425) (3.169,0.465) (3.320,0.500) (3.489,0.530) (3.676,0.557) (3.880,0.580) (4.102,0.600) (4.342,0.617) (4.600,0.631)}
	\def\nkSAE{-2.000/0.473,-1.600/0.584,-1.200/0.565}
	\def\nkSBE{-0.450/0.580,-0.100/0.653,0.250/0.582}
	\def\nkSCE{1.100/0.605,1.600/0.613,2.100/0.490}
	\def\nkOLE{-3.200/0.540,-4.000/0.629,-4.600/0.660}
	\def\nkORE{3.400/0.515,4.000/0.591,4.600/0.631}
	\def\nktube#1#2{
		\fill[flavourcol!12] plot[smooth,tension=0.4] coordinates {#1} -- cycle;
		\fill[flavourcol!12,yscale=-1] plot[smooth,tension=0.4] coordinates {#1} -- cycle;
		\foreach \xx/\hh in #2 {\draw[flavourcol!55,line width=0.3pt] (\xx,0) ellipse ({0.12*\hh} and {\hh});}
		\draw[flavourcol,thick] plot[smooth,tension=0.4] coordinates {#1};
		\draw[flavourcol,thick,yscale=-1] plot[smooth,tension=0.4] coordinates {#1};}
	\def\nkopen#1#2#3{
		\fill[flavourcol!12] plot[smooth,tension=0.4] coordinates {#1} -- (#3,0) -- cycle;
		\fill[flavourcol!12,yscale=-1] plot[smooth,tension=0.4] coordinates {#1} -- (#3,0) -- cycle;
		\foreach \xx/\hh in #2 {\draw[flavourcol!55,line width=0.3pt] (\xx,0) ellipse ({0.12*\hh} and {\hh});}
		\draw[flavourcol,thick] plot[smooth,tension=0.4] coordinates {#1};
		\draw[flavourcol,thick,yscale=-1] plot[smooth,tension=0.4] coordinates {#1};}
	\begin{tikzpicture}[x=1.4cm,y=1.15cm,lab/.style={font=\small},sub/.style={font=\footnotesize,text=gray!60!black}]
		\begin{scope}[yshift=1.25cm,y=0.5cm]
			\draw[-{Stealth[length=5pt]}] (-4.9,0) -- (4.9,0) node[right,lab] {$\y$};
			\draw[-{Stealth[length=5pt]}] (-4.9,0) -- (-4.9,5) node[above,lab] {$\h(\Zz)$};
			\foreach \xx/\hh in {-2.4/2.4,-0.8/1.6,0.6/1.6,2.6/2.6} {\draw[densely dotted,gray] (\xx,\hh) -- (\xx,-2.5);}
			\draw[line width=1.2pt,gaugecol] (-4.6,4.6) -- (-2.4,2.4) -- (-0.8,1.6) -- (0.6,1.6) -- (2.6,2.6) -- (4.6,4.6);
			\foreach \xx/\hh in {-2.4/2.4,-0.8/1.6,0.6/1.6,2.6/2.6} {\fill[gaugecol] (\xx,\hh) circle (1.8pt);}
			\node[lab,anchor=south west] at (-3.5,3.4) {$\varsigma=-2$};
			\node[lab,anchor=south west] at (-1.75,2) {$\varsigma=-1$};
			\node[lab,anchor=south] at (-0.1,1.6) {$\varsigma=0$};
			\node[lab,anchor=south east] at (1.65,2) {$\varsigma=1$};
			\node[lab,anchor=south east] at (3.5,3.4) {$\varsigma=2$};
		\end{scope}
		\nktube{\nkSA}{\nkSAE}
		\nktube{\nkSB}{\nkSBE}
		\nktube{\nkSC}{\nkSCE}
		\nkopen{\nkOL}{\nkOLE}{-4.6}
		\nkopen{\nkOR}{\nkORE}{4.6}
		\draw[line width=1.2pt] (-4.9,0) -- (4.9,0);
		\foreach \xx/\l in {-2.4/1,-0.8/2,0.6/3,2.6/4} {\fill (\xx,0) circle (2.4pt); \node[lab] at (\xx,-1) {$t_\l$};}
		\node[lab] at (-1.6,-1) {$S^2_1$};
		\node[lab] at (-0.1,-1) {$S^2_2$};
		\node[lab] at (1.6,-1) {$S^2_3$};
		\node[sub] at (-3.6,-1) {pole $w=\infty$};
		\node[sub] at (3.7,-1) {pole $w=0$};
	\end{tikzpicture}
	\caption{The figure shows a necklace solution with $n=4$. Above, we draw the function $\h(\Zz)$ on the axis $r=0$: its slope $\slope$ jumps by $4/n$ at each of the four nuts $t_1,\ldots,t_4$. Below, one can see the circle that does not shrink on the axis, at a fixed point of the R-symmetry sphere; over each finite rod it generates a two-sphere $S^2_a$ (see Section~\ref{sec:necklace-topology}), and consecutive spheres meet at a nut. The outer rods extend to $z\to\infty$, and the rod with $\slope=0$ is the same type of bolt of Section~\ref{sec:separable-class}.}
	\label{fig:rod-structure}
\end{figure}

We now consider $n\geq 2$ nuts at $t_1 <\ldots< t_n$, with the assumption $\sum_{i=1}^{n}t_i=0$ and
\begin{equation}\label{eq:axisymmetric-h-Ansatz}
\h(\Zz)=\frac{2}{n}\sum_{i=1}^{n}|\y-t_i| + c. 
\end{equation}
By~\eqref{eq:axisymmetric-slope}, the slope $\slope$ increases by $4/n$ at each nut, from $-2$ on the left outer rod to $2$ on the right outer rod. We define $t_0=-\infty$ and $t_{n+1}=\infty$ so that a rod $j$, between $t_j$ and $t_{j+1}$, has slope 
\begin{equation}\label{eq:necklace-rod-slopes}
\slope_j=2(2j-n)/n.
\end{equation}
From the discussion above, we see that the outer rods are the poles of the $w$-sphere, and that for even $n$ the middle rod has $\slope=0$ and is a bolt. An example with $n=4$ is shown in Figure~\ref{fig:rod-structure}. 
We will comment on the role of $c$ below, but for the moment we set $c=0$ until Section~\ref{sec:necklace-D6}.

On the rods, by~\eqref{eq:necklace-vector-shrinking-cycle-norm}, the $\U(1)$ generated by $\uax_{\slope}$ shrinks; in order for the metric not to have conical singularities at the rods, the orbits of  $\uax_{\slope}$ must close with an appropriate period. On the space transverse to $\SO(3)_R\times \U(1)$ orbit the metric reduces to
\begin{equation}\label{eq:necklace-r-y-plane-metric}
\dd s^2_\perp=\ee^{-2A}\frac{Z_r}{r Z^3}\bigg(\dd r^2+\frac{4}{\h'(Z)} \dd \y^2\bigg).
\end{equation}
At fixed $\y$,~\eqref{eq:necklace-r-y-plane-metric} at leading order in $r$, plugging in the expansion~\eqref{eq:axisymmetric-Z-expansion-no-logarithms},  gives $\dd s^2_\perp=\dd \rho^2$, with $\rho=\ee^{-A}\sqrt{2\Zt/\Zz^3}\, r$. The norm of the shrinking circle, in the directions orthogonal to the rod, is at leading order
\begin{equation}
|\uax_{\slope}|_\perp^2\simeq \frac{8 \Zt}{\Zz^3}\ee^{-2A}r^2=4\rho^2,
\end{equation}
and the metric on the plane normal to the rod is
\begin{equation}
\dd \rho^2+4\rho^2\dd\tau^2, \quad \uax_{\slope}=\partial_\tau.
\end{equation}
Therefore conical singularities are avoided if and only if $\tau\sim \tau+\pi$, which means
\begin{equation}
(\psi,\wangleb)\sim (\psi,\wangleb)+(2\pi,\slope\pi);
\end{equation}
basically the shift $\ell_j\equiv(2\pi,\varsigma_j\pi)$ must be a primitive vector of the period lattice $\Lambda$ (the set of the shifts of $(\psi, \wangleb)$ that act trivially on $M_6$). 
From~\eqref{eq:necklace-rod-slopes}, we find that two consecutive vectors differ by
\begin{equation}\label{eq:necklace-rod-vectors-difference}
(2\pi,\slope_j\pi)-(2\pi,\slope_{j-1}\pi)=\bigg(0,\frac{4\pi}{n}\bigg),
\end{equation}
so every pair of consecutive vectors generates the lattice
\begin{equation}\label{eq:necklace-period-lattice}
\Lambda=\Z(2\pi,2\pi)\oplus \Z(0,4\pi/n).
\end{equation}
Away from the orbit at $z\to\infty$, the space $M_6$ is a bundle over the R-symmetry sphere, which we parametrised by $(\Ranglea,\Rangleb)$ with fibre the four-dimensional $M_4$ with coordinates $(r,\y,\psi,\wangleb)$. The $T^2$ parametrised by $(\psi,\wangleb)$ acts on $M_4$ with the rod structure above, and near a nut it is a smooth $\C^2$ if and only if the vectors $\ell_j$ and $\ell_{j-1}$ of the two rods meeting there form a basis of $\Lambda$. The determinant of two consecutive vectors is by~\eqref{eq:necklace-rod-vectors-difference} $8\pi^2/n$, which is the area of a cell of the lattice. Therefore, every nut is a smooth point. Note that if we had $k$ coincident nuts at a point, the slope would have jumped by $4k/n$ there, and the point would have been a $\C^2/\Z_k$ orbifold. We comment on this case at the end of Section~\ref{sec:necklace-holography}.
As an example, let us take $n=2$: this gives $\psi\sim \psi+2\pi$ and $\wangleb\sim \wangleb+2\pi$, as for the $\CP^3$ solution; the rods with slopes $\pm 2$ are the two poles of the $w$-sphere, while the rod with vanishing slope is the bolt at $z=z_b$. 

The isometry algebra contains $\so(3)_R\oplus \ua(1)$ for every $n$, while the group that acts effectively depends on the parity of $n$. At fixed $\psi$, the $\U(1)$ generated by $\partial_{\wangleb}$ always has period $4\pi/n$. At fixed $\wangleb$, the element $-\mathbf{1}\in\SU(2)_R$ acts as $\psi\mapsto \psi+2\pi$, but by the discussion above the shift $(2\pi,0)$ belongs to the lattice $\Lambda$ if and only if $n$ is even; therefore, for even $n$ the isometry group contains $\SO(3)_R\times \U(1)$. On the contrary, for odd $n$, $\psi$ (at fixed $\wangleb$) has periodicity $4\pi$, and the isometry group is then  $(\SU(2)_R\times \U(1))/\Z_2\simeq \U(2)$.

If we evaluate $\h$ at a nut $t_i$, and plug the resulting expression in~\eqref{eq:h-Toda-necklace-definition}, we find
\begin{equation}\label{eq:necklace-z-at-a-nut}
\h(Z_i)=\h_i\equiv \frac{2}{n}\sum_{k=1}^{n}|t_i-t_k| \iff 3Z_i^4-3 \h_i Z_i^3-F_0^2=0.
\end{equation} 
Since, as a function of $Z$, $\h$ is monotonically increasing and it maps\footnote{Technically this is true only for $F_0\neq0$, but for $F_0=0$ it is immediate to see that $Z_i=\h_i$.} $(0,\infty)$ to the whole $\R$, the quartic in~\eqref{eq:necklace-z-at-a-nut} fixes the value of $Z_i\equiv \Zz(t_i)$ at the nut $t_i$ to be its only positive root. 

We would now like to see the behaviour of $Z$ near the nuts; in fact, the expansion~\eqref{eq:axisymmetric-Z-expansion} assumes that $\h(\Zz)$ is smooth: this is true on the rods, but not at the nuts, where the slope $\slope$ is discontinuous. We zoom in on the nuts with
\begin{equation}
r=\epsilon \tilde{r}, \quad \y-t_i=\epsilon \tilde{\y}, \quad Z=Z_i+\epsilon \zeta(\tilde{r},\tilde{\y})+O(\epsilon^2).
\end{equation}
At leading order in $\epsilon$, the equation~\eqref{eq:axisymmetric-massive-Joyce} becomes
\begin{equation}\label{eq:axisymmetric-equation-near-nuts}
\zeta_{ \tilde{r} \tilde{r}}-\frac{\zeta_{\tilde{r}}}{\tilde{r}}+\frac{\h_i'}{4}\zeta_{\tilde{\y}\tilde{\y}}=0, \quad \h_i'\equiv \h'(Z_i),
\end{equation}
which is the massless equation~\eqref{eq:axisymmetric-Joyce}, but with the change of variable $\y=\tilde{\y}/\sqrt{\h_i'}$. Then, using~\eqref{eq:axisymmetric-slope}, a solution of~\eqref{eq:axisymmetric-equation-near-nuts} is given by
\begin{equation}\label{eq:axisymmetric-solution-near-nuts}
Z \simeq Z_i+\frac{1}{n}\sqrt{\frac{r^2}{\h_i'}+\frac{4(\y-t_i)^2}{\h_i'^2}}+d_i(\y-t_i), \quad d_i=\frac{\slope_{i-1}+\slope_i}{2\h_i'}.
\end{equation}

Expanding~\eqref{eq:axisymmetric-solution-near-nuts} in $r$ at fixed $\y\neq t_i$, we find
\begin{equation}\label{eq:necklace-Z2-leading-behaviour}
\Zt\simeq \frac{1}{4n |\y-t_i|},
\end{equation}
that is $\Zt$ diverges at the nuts, while the same expansion of~\eqref{eq:axisymmetric-solution-near-nuts} shows that $\Zz'$ stays finite on both sides of the nut. This has two important consequences: the term $1/\Zt\to 0$ at the nuts and, since $Z_r/r$ diverges while $\axcombo$ stays finite, $\cos^2{2\chi}\to 1$; the former will become particularly relevant in Section~\ref{sec:necklace-charges}.

Note that at infinity, that is far from the nuts, $Z$ is large and $\h(Z)\simeq Z$ while $\h'(Z)\simeq 1$. Therefore~\eqref{eq:axisymmetric-massive-Joyce} becomes again the massless one~\eqref{eq:axisymmetric-Joyce}. This alone, however, is not sufficient to fix the behaviour at infinity, since~\eqref{eq:axisymmetric-Joyce} also admits solutions that vanish on the axis and grow at infinity, \eg $r^2$. Therefore, we exclude them by imposing that $Z(r,\y)$ approaches the solution~\eqref{eq:joyce-elementary-solution} with a centre at the origin
\begin{equation}\label{eq:necklace-at-infinity}
Z=\sqrt{r^2+4 \y^2}+O(1/\sqrt{r^2+4 \y^2}), 
\end{equation}
which is compatible with~\eqref{eq:axisymmetric-h-Ansatz}, namely $\h(\Zz)=2|\y|$. That is, at infinity, the solution locally has the same $\RP^3$ end of Table~\ref{tab:acceptable-ends}, where now the angles are identified according to~\eqref{eq:necklace-period-lattice}. 
We can now see the meaning of the constant $c$ in~\eqref{eq:axisymmetric-h-Ansatz}: it adds a $c$ on the right of~\eqref{eq:necklace-at-infinity}, recovering the D6 end of Table~\ref{tab:acceptable-ends}, which we study in Section~\ref{sec:necklace-D6}. As already remarked, until then, we set $c=0$.

In the following, we call \emph{necklace solution} a solution of~\eqref{eq:axisymmetric-massive-Joyce} with the positivity conditions~\eqref{eq:axisymmetric-conditions}, the Ansatz for $\h$ on the axis~\eqref{eq:axisymmetric-h-Ansatz} with the behaviour~\eqref{eq:axisymmetric-solution-near-nuts} near each nut and the behaviour~\eqref{eq:necklace-at-infinity} at infinity. Note that the massive Joyce~\eqref{eq:axisymmetric-massive-Joyce} and these conditions are invariant under the map $Z(r,\y)\mapsto L^{-2} Z(L^{2}r, L^{2}\y)$, $t_i\mapsto L^{-2} t_i$ and $F_0\mapsto L^{-4} F_0$, the scaling~\eqref{eq:massive-IIA-scaling-remaining}; thus, the necklace solutions only depend on the $n-1$ lengths of the finite rods, and the Romans mass $F_0$ only enters through its ratio with the square of these lengths: long rods are equivalent to small $F_0$. 

One may be worried that these conditions are quite arbitrary. Some motivation is provided by two exact solutions of~\eqref{eq:axisymmetric-massive-Joyce}. The first is in the massless case $F_0=0$, where the Joyce equation~\eqref{eq:axisymmetric-Joyce} is linear and the solution with the Ansatz~\eqref{eq:axisymmetric-h-Ansatz} becomes a superposition
\begin{equation}\label{eq:axisymmetric-massless-necklace-solution}
Z=\frac{1}{n}\sum_{i=1}^{n}\sqrt{r^2+4(\y-t_i)^2},
\end{equation}
which satisfies~\eqref{eq:axisymmetric-conditions} for $r>0$ and distinct $t_i$, and the other conditions~\eqref{eq:axisymmetric-h-Ansatz},~\eqref{eq:axisymmetric-solution-near-nuts} and~\eqref{eq:necklace-at-infinity}. 

The second one is with $n=2$ 
\begin{equation}\label{eq:necklace-n2-solution}
\frac{r^2}{F(Z)}+\frac{4\y^2}{\h(Z)^2}=1,\quad F(z)=z^2+\beta+\frac{F_0^2}{3z^2}, \quad t_1=-\tfrac{1}{2}\h(z_b), \quad t_2=\tfrac{1}{2}\h(z_b),
\end{equation}
where $z_b$ is the largest root of $F$. This corresponds to the solution on $\CP^3$ of Section~\ref{sec:CP3-family}. There we had $\ee^u=4F(z)/(1+R^2)^2$ with $R=\tan(\wanglea/2)$, so $r=R\ee^{u/2}=\sqrt{F}\sin \wanglea$. Since $F'=2\h$,~\eqref{eq:axisymmetric-function-integrability-definition} gives
\begin{equation}
4\dd \y=-2\h\sin{\wanglea}\dd \wanglea+2\h'\cos{\wanglea}\dd z=\dd(2\h \cos{\wanglea}).
\end{equation}
Then $\y=\frac{1}{2}\h(z)\cos{\wanglea}$, where the integration constant has been fixed by $t_1+t_2=0$; using $\cos^2{\wanglea}=1-r^2/F$, this gives~\eqref{eq:necklace-n2-solution}. In particular, the two outer rods are the poles of the $w$-sphere, while the inner finite rod is the bolt $z=z_b$.

All in all, these two examples motivate our definition of necklace solutions and we \emph{conjecture} that these solutions of~\eqref{eq:axisymmetric-massive-Joyce} exist also for $n>2$ and $F_0\neq 0$, limiting ourselves to providing some numerical arguments for their existence in Section~\ref{sec:necklace-existence}. Moreover, we will show in the following that, with this definition, the properties of these solutions match those of their field theory dual through an appropriate dictionary.

\subsubsection{The necklace topology}\label{sec:necklace-topology}

Before moving to the computation of the Page charges of these solutions, we need to provide some additional details on the topology of these necklace solutions. The internal space $M_6$ has $\U(1)^2$ isometry, generated by $\partial_{\wangleb}$ 
and by $\partial_{\Rangleb}$, the Cartan $\U(1)\subset\SO(3)_R$. Therefore, the fixed points of the $\U(1)^2$ action are the poles of the R-symmetry sphere, where $\partial_{\Rangleb}$ acts on the space transverse to the R-symmetry sphere as $\pm\partial_\psi$, hence both $\partial_\psi$ and $\partial_{\wangleb}$ must vanish as well at the fixed points. This happens at each nut; in total, we have $2n$ such fixed points, so $\chi(M_6)=2n$. On the finite rods between $t_a$ and $t_{a+1}$, the circle that does not shrink is always generated by $\partial_{\wangleb}$ and its period is $4\pi/n$; this circle shrinks at the adjacent nuts, and over each finite rod it generates a two-sphere $S^2_a$.
The four-dimensional space $M_4$ spanned by $(r,\y,\psi,\wangleb)$ is then the resolution of $\C^2/\Z_n$. Each $S^2_a$ has self-intersection equal to $-2$ in $M_4$, 
and two consecutive spheres meet only once, at their common nut. The $S^2_a$ bundles over the R-symmetry sphere $S^2_R$ are four-cycles, that we denote with $D_a$. The resulting intersection matrix\footnote{We orient the four-cycles $D_a$ such that for $n=2$ we recover the bolt $Q$ of Section~\ref{sec:CP3-family}. With this choice, the Cartan matrix~\eqref{eq:necklace-topology-intersection-matrix} is minus the intersection matrix of the $S^2_a$ in $M_4$.} is
\begin{equation}\label{eq:necklace-topology-intersection-matrix}
\langle S^2_a, D_b \rangle =C_{ab}, \quad C=\begin{pmatrix}
2 & -1 & & \\ -1 & 2 & \ddots & \\ & \ddots & \ddots & -1 \\ & & -1 & 2
\end{pmatrix},
\end{equation}
where $C$ is the Cartan matrix of $A_{n-1}$. 
The $S^2_a$ generate $H_2(M_6,\Z)$; we introduce the dual basis $\tilde{D}_a$ of $H_4(M_6,\Z)$, which satisfies $\langle S^2_a,\tilde{D}_b\rangle=\delta_{ab}$, and the basis $\omega_a$ of $H^2(M_6,\Z)$ which is Poincaré dual to $\tilde{D}_a$, that is $\int_{S^2_a}\omega_b=\delta_{ab}$. Moreover, we can write
\begin{equation}\label{eq:necklace-topology-four-cycles-integral-basis}
D_b=\sum_a C_{ab}\tilde{D}_a, 
\end{equation}
and, since $\det C=n$, the $D_b$ generate a sublattice of index $n$ 
of $H_4(M_6, \Z)$\footnote{For instance, for the $\CP^3$ solution of Section~\ref{sec:separable-class}, we had $Q=2\CP^2$.}. The integral four-cycles are then
\begin{equation}\label{eq:necklace-topology-inverse-Cartan}
\tilde{D}_a=\sum_b (C^{-1})_{ab}D_b, \quad (C^{-1})_{ab}=\min(a,b)-\frac{ab}{n}.
\end{equation}
The cubic intersection form is 
\begin{equation}\label{eq:necklace-topology-cubic-invariant}
\kappa_{acd}=\int_{M_6}\omega_a\wedge\omega_c\wedge\omega_d=\min(a,c,d)\big(n-\max(a,c,d)\big).
\end{equation}
To compute it, we use equivariant localisation with respect to a generic combination of $\partial_{\wangleb}$ and $\partial_{\Rangleb}$; we sum over the $2n$ fixed points and find that the only non-vanishing triple intersections of the $D_a$ are 
\begin{equation}
D_a^3=8, \quad D^2_a\cdot D_{a+1}=n-2a-2, \quad D_a\cdot D^2_{a+1}=2a-n,
\end{equation}
and then using~\eqref{eq:necklace-topology-inverse-Cartan} we arrive at~\eqref{eq:necklace-topology-cubic-invariant}. 
We introduce the notations
\begin{equation}
\kappa(x,y,z)= \sum_{a,c,d}\kappa_{acd} x_a y_c z_d, \quad \kappa(x)\equiv \kappa(x,x,x),
\end{equation}
noting the property
\begin{equation}
\kappa(x) =\sum_{1\leqslant p< q\leqslant n}(x_p+x_{p+1}+\ldots+x_{q-1})^3.
\end{equation}

\subsubsection{Page charges and free energy} \label{sec:necklace-charges}

The main result of this section is to show that all the charges are integrals of total derivatives on the half-plane. 
More precisely, the computation of the Page charges reduces to integrals along the $r=0$ axis, where the integrand contains $\Zz$ and 
$\Zt$; although the latter cannot be inferred without solving the equation, 
it only enters through a total derivative along $\y$ multiplied by $\Zz'/\Zt$, which vanishes at the nuts (since $\Zt\to\infty$ by~\eqref{eq:necklace-Z2-leading-behaviour}).

We now compute the Page charges~\eqref{eq:Page-charges-definition} at $b=0$, for the cycles of Section~\ref{sec:necklace-topology}
\begin{equation}
n_2^a\equiv n_2(S^2_a), \quad n_4^a\equiv n_4(\tilde{D}_a)=\sum_b(C^{-1})_{ab} n_4(D_b), \quad n_6\equiv n_6(M_6),
\end{equation}
where the inverse of the Cartan matrix $(C^{-1})_{ab}$ is given in~\eqref{eq:necklace-topology-inverse-Cartan}. Note that for $n=2$ we have $S^2_1=C_2$, $D_1=Q$ and $\tilde{D}_1=\frac{1}{2}Q$, as in Section~\ref{sec:flux-quantisation-CP3-family}. 
Using~\eqref{eq:axisymmetric-potentials}, $\Omega=\dd(\Psi\dd\wangleb)$, so with $\tilde C_1\equiv C_1-\tfrac{1}{2}\Psi\dd\wangleb$, the Page fluxes~\eqref{eq:Page-fluxes-definition} at $b=0$ become
\begin{equation}
\tilde{F}_2=\dd(\tilde{C}_1+F_0\lambda),\quad \tilde{F}_4=\dd(C_3+\lambda\wedge\dd\tilde{C}_1+\tfrac{F_0}{2}\lambda\wedge\dd\lambda).
\end{equation}
Noting that
\begin{equation}
(\tilde{C}_1+F_0\lambda)_{\wangleb}=2\y-\frac{r Z_\y}{2 Z_r}, 
\end{equation}
on every rod we find
\begin{align}
\tilde{F}_2(\partial_\y,\partial_{\wangleb})|_{r=0}=\partial_\y\left[2\y-\frac{\Zz'}{4\Zt}\right], \\
\frac{\tilde{F}_4(\partial_\y,\partial_{\Ranglea},\partial_{\Rangleb},\partial_{\wangleb})}{\sin\Ranglea}|_{r=0}=-\frac{2F_0}{3\Zz^3}-\partial_\y\left[\frac{F_0 \Zz'}{6\Zz^3\Zt}\right].
\end{align}

The key observation is that $1/\Zt\to 0$ at the nuts by~\eqref{eq:necklace-Z2-leading-behaviour}, so the terms containing $\Zt$ drop out.  Integrating over the rods, with the period $4\pi/n$ of the circle of $S_a^2$, we find
\begin{equation}\label{eq:necklace-charges-n2-n4}
n_2^a=\frac{4}{n}(t_{a+1}-t_a), \quad n_4(D_b)=-\frac{4F_0}{3\pi n}\int_{t_b}^{t_{b+1}}\frac{\dd \y}{\Zz^3}=-\frac{4F_0}{3\pi n}\frac{\mathcal{P}_3(Z_b)-\mathcal{P}_3(Z_{b+1})}{\slope_b}, 
\end{equation}
where from~\eqref{eq:axisymmetric-slope} we have used $\dd \y=\h'(\Zz)\dd \Zz/\slope$, and we have defined 
\begin{equation}
\mathcal{P}_k(Z)=\frac{1}{(k-1)Z^{k-1}}+\frac{F_0^2}{(k+3)Z^{k+3}}.
\end{equation}
On a rod where $\slope=0$, $\Zz$ is constant and the integral becomes $(t_{b+1}-t_b)/Z_b^3$. 

The angular part of the free energy~\eqref{eq:free-energy-definition} is $4\pi\cdot 8\pi^2/n$, where $4\pi$ is the contribution from the R-symmetry sphere and $8\pi^2/n$ the area of a cell of the lattice $\Lambda$. Thus, the free energy is
\begin{equation}
\mathcal{F}=\frac{2}{n\pi^2}\int\mathfrak{f}\,\dd r\,\dd \y, \quad \mathfrak{f}=\frac{2 Z_r \cos^2{2\chi}}{Z^3}.
\end{equation}
Using~\eqref{eq:axisymmetric-massive-Joyce}, one can see that $\mathfrak{f}$ and $\mathfrak{f}_6/\sin\Ranglea$, defined by $\tilde{F}_6=\frac{\mathfrak{f}_6}{\sqrt{g_6}}\vol_6$, where $g_6$ is the determinant of the metric on $M_6$, are total derivatives, in particular
\begin{equation}
\mathfrak{f}=\partial_r\left(\frac{2rZ_r}{3Z^3}-\frac{1}{3Z^2}\right)+\partial_\y\left(\frac{r \h'(Z)Z_\y}{6Z^3}\right), \quad \mathfrak{f}_6/\sin\Ranglea=-3\mathfrak{f}+\partial_r\left(\frac{F_0^2}{9Z^6}\right).
\end{equation}  

The boundary of the half-plane $r\geqslant 0$ consists of the half-circle at infinity and the $r=0$ axis. At infinity, by~\eqref{eq:necklace-at-infinity}, one sees that all the terms in the brackets are of order $1/Z^2$ or higher; since the radius of the half-circle is of order $Z^1$, they do not contribute. On the axis, that is $r=0$, the only contributions come from the terms proportional to $1/Z^2$ and $1/Z^6$, which results in
\begin{equation}\label{eq:necklace-free-energy-gravity}
\mathcal{F}=\frac{2}{3n\pi^2}\int_{\R}\frac{\dd \y}{\Zz^2},\quad n_6=\frac{1}{n\pi^2}\int_{\R}\left[\frac{1}{\Zz^2}+\frac{F_0^2}{9\Zz^6}\right]\dd \y.
\end{equation}
On a rod, $\dd \y=\h'(\Zz)\dd \Zz/\slope_j$, so the integrals in~\eqref{eq:necklace-free-energy-gravity} become sums over the rods
\begin{equation}\label{eq:necklace-integrals-rod-sum}
\int_{\R}\frac{\dd \y}{\Zz^k}=\sum_{j=0}^n\frac{\mathcal P_k(Z_j)-\mathcal P_k(Z_{j+1})}{\varsigma_j},
\end{equation}
where $Z_j$ is the value of $Z$ at the nut $t_j$. The outer rods end at $Z=\infty$, where $\mathcal{P}_k=0$, and a rod $b$ with $\slope_b=0$ contributes with $(t_{b+1}-t_b)/Z_b^k$, instead. Recall that these are the Page charges and the free energy in the Toda gauge: to restore the physical scales it is sufficient to use~\eqref{eq:physical-charges-free-energy-rescaling}. Moreover, note that with~\eqref{eq:axisymmetric-h-Ansatz}, the Page charges and free energy are functions of $F_0$ and the position of the nuts: the massive Joyce equation only enters for the existence of these necklace solutions, which we will discuss in Section~\ref{sec:necklace-existence}.
In the $n=2$ case these formulas reproduce the charges and free energy of the $\CP^3$ solution.

\subsection{Holography} \label{sec:necklace-holography}

We propose that the duals of the necklace solutions are the necklace quivers $\U(N)_{k_1}\times \cdots \times\U(N)_{k_n}$ with bifundamental hypermultiplets and the $\mathcal{N}=3$ superpotential~\cite{Jafferis:2008qz}, with the prescription $\sum_{a}k_a=n_0$. A picture of the quiver is given in Figure~\ref{fig:quiver-necklaces}. 
By~\eqref{eq:Page-charges-definition}, the large gauge transformations  $B\mapsto B+4\pi^2 b^a \omega_a$, with $b^a\in\Z$, act as for the $\CP^3$ family in Section~\ref{sec:flux-quantisation-CP3-family}, but now with the cubic form in~\eqref{eq:necklace-topology-cubic-invariant}
\begin{equation}
\begin{aligned}
n_2^a &\mapsto n_2^a-n_0 b^a, \\
n_4^a &\mapsto n_4^a-\kappa_{acd}b^c n_2^d+\tfrac{n_0}{2}\kappa_{acd}b^c b^d, \\
n_6 &\mapsto n_6-b\cdot n_4+\tfrac{1}{2}\kappa(b,b,n_2)-\tfrac{n_0}{6}\kappa(b,b,b),
\end{aligned}
\end{equation}
where we have used the notation $x\cdot y\equiv \sum_{a=1}^{n-1} x_a y_a$. The $b$-invariant quantities are
\begin{equation}\label{eq:necklace-holographic-invariants}
\mathcal{D}^a=\kappa_{acd} n_2^c n_2^d-2n_0 n_4^a, \quad \mathcal{E}=n_0^2 n_6-n_0 n_2\cdot n_4+\tfrac{1}{3}\kappa(n_2,n_2,n_2),
\end{equation}
which for $n=2$ reduce to~\eqref{eq:CP3-gauge-invariant-combos}. In analogy with~\eqref{eq:CP3-xi-definition}, we write the levels as $k_a=K_a+\frac{n_0}{n}$ and define the quantities
\begin{equation}
	\xi=\frac{n_0^2 N}{K^3}, \quad K=\max_a |K_a|.
\end{equation}
At leading order in $n_0/K$ the invariants fix the levels and $N$ with
\begin{equation}\label{eq:necklace-holographic-dictionary}
\kappa_{acd}K_c K_d=\mathcal{D}^a, \quad \sum_{a=1}^{n}K_a=0, \quad n_0^2 N=\cE-\tfrac{1}{3}\kappa_{acd} K_a K_c K_d.
\end{equation}
In other words, up to large gauge transformations of $B$, we have $n_2^a\simeq K_a$, $n_4^a= O(K)$ and $n_6\simeq N$.
Note that for $n=2$,~\eqref{eq:necklace-holographic-dictionary} is precisely~\eqref{eq:CP3-charges-large-N} with $(K_1,K_2)=(K,-K)$ and $k_{1,2}=\pm K+\frac{1}{2}n_0$.  

The dictionary has a particularly simple form at the nuts. We define $q_1<\ldots < q_n$ to be the partial sums of $K_a$, that is $q_{a+1}-q_a=K_a$, fixing $\sum_a q_a=0$ through a common shift of the $q_a$, and we introduce
\begin{equation}\label{eq:necklace-sum-of-partial-sums}
f(q)=\sum_{a=1}^{n}|q-q_a|, \quad f_a\equiv f(q_a).
\end{equation}
This function is piecewise linear and has slope $\slopeq_a=2a-n$ between $q_a$ and $q_{a+1}$; it has the same role for the quiver that $\h(\Zz)$ has on the axis. We now multiply~\eqref{eq:necklace-holographic-dictionary} by the Cartan matrix in~\eqref{eq:necklace-topology-intersection-matrix}, and find
\begin{equation}
	K_a(f_a+f_{a+1})=\frac{16}{n}\int^{t_{a+1}}_{t_a} \Zz \dd\eta.
\end{equation}
Since $f_{a+1}-f_a=\slopeq_a K_a$, this yields
\begin{equation}\label{eq:necklace-h-dual-equations}
\frac{f_a^2}{4}=Z_a^2-\frac{F_0^2}{Z_a^2}+\nu,
\end{equation}
where $\nu$ is a constant and, for a rod with $\slopeq_b=0$, $K_b=8(t_{b+1}-t_b) Z_b/(n f_b)$. These give $n$ equations for $n-1$ (independent) levels and the constant $\nu$. 

In particular, at $F_0=0$, by~\eqref{eq:necklace-holographic-invariants} and~\eqref{eq:necklace-holographic-dictionary}, we have $K_a=n_2^a$; thus~\eqref{eq:necklace-charges-n2-n4} gives $q_a-q_b=\tfrac{4}{n}(t_a-t_b)$, which means the levels are proportional to the lengths of the rods, and, by~\eqref{eq:necklace-sum-of-partial-sums}, $f_a=\tfrac{4}{n}\sum_b|t_a-t_b|$. On the other hand,~\eqref{eq:axisymmetric-massless-necklace-solution} at the nut $r=0$, $\y=t_a$ gives $Z_a=\tfrac{2}{n}\sum_b|t_a-t_b|$. Therefore $f_a=2Z_a$ and~\eqref{eq:necklace-h-dual-equations} implies $\nu=0$. For $F_0\neq 0$,~\eqref{eq:necklace-h-dual-equations} shows how the levels are shifted by the Romans mass. For example, in the $n=2$ case, one can work out that~\eqref{eq:necklace-holographic-invariants} and~\eqref{eq:necklace-holographic-dictionary}, together with~\eqref{eq:necklace-charges-n2-n4}, 
give $\nu= 2F_0^2/(3z_b^2)$.

Note that the same set of partial sums $\{q_a\}_{a=1}^{n}$ with a different order corresponds to different levels. However, the matrix-model free energy below only depends on the set $\{q_a\}_{a=1}^{n}$, so at this order different quivers have the same dual. We expect the duals to differ by discrete data, such as the periods of $B$, which are invisible to this leading-order analysis. We will come back to this in the outlook, Section~\ref{sec:conclusions}.

At $F_0=0$, we have $B=0$, $N=n_6=\frac{3}{2}\mathcal{F}$ and $K_a=k_a$. By Appendix~\ref{app:11d-sugra-limit}, the uplift is $\AdS_4\times M_7$, with $M_7$ a tri-Sasaki. In this case, we can exploit the results of~\cite{Herzog:2010hf}, where from the matrix model it was found
\begin{equation}\label{eq:necklace-quiver-massless-free-energy}
\mathcal{F}_{m}=N^{3/2}\sqrt{\frac{2\pi^6}{27\mathrm{Vol}(M_7)}},\quad \frac{\mathrm{Vol}(M_7)}{\mathrm{Vol}(S^7)}=R(q),
\end{equation}
with $R(q)$ a rational function of the partial sums, 
which is half the area of the polygon~\cite{Gulotta:2011si}
\begin{equation}
\mathfrak{P}=\bigg\{(x,s)\in\R^2:\sum_a |s+q_a x|\leqslant 1\bigg\},
\end{equation}
that is 
\begin{equation}\label{eq:necklace-Gulotta-polygon-area}
2R(q)=\sum_{a=1}^{n-1}\frac{q_{a+1}-q_a}{f_a f_{a+1}}+\frac{q_n-q_1}{f_n f_1}.
\end{equation}
Since at $F_0=0$ we have $\Zz=\tfrac{1}{2}f(q)$ and $\y=\frac{n}{4}q$, the free energy~\eqref{eq:necklace-free-energy-gravity} becomes
\begin{equation}
\mathcal{F}=\frac{2}{3}N=\frac{2}{3\pi^2}\int_\R \frac{\dd q}{f^2}=\frac{2\pi}{3}N^{3/2}\bigg(\int_\R\frac{\dd q}{f^2}\bigg)^{-\frac{1}{2}}.
\end{equation} 
Given that $\vol(S^7)=\pi^4/3$, this is exactly~\eqref{eq:necklace-quiver-massless-free-energy} if
\begin{equation}
\int \frac{\dd q}{f^2}=2 R(q),
\end{equation}
which, in fact, holds term by term. To be precise, on the rod between $q_a$ and $q_{a+1}$  the integral gives $(q_{a+1}-q_{a})/(f_a f_{a+1})$, while the two outer rods contribute $(q_n-q_1)/(f_1 f_n)$, thus reconstructing~\eqref{eq:necklace-Gulotta-polygon-area}. This can also be seen more directly; in terms of $q=-s/x$, the polygon $\mathfrak{P}$ is $|x|f(q)\leqslant 1$, so its area is $\int\dd q\int |x|\dd x=\int\frac{\dd q}{f^2}$.

When the Romans mass $F_0$ is non-zero, the free energy at large $N$ can be computed by extremising a matrix functional built with ingredients and assumptions completely analogous to the ones in Section~\ref{sec:CP3-matrix-model}. More precisely, using the Ansatz $\lambda_{a,j}=(N/K)^{1/2}x_j+\ii y_{a,j}$ for the eigenvalues of the gauge node $a$, the free energy is the extremum of
\begin{equation}\label{eq:necklace-matrix-model}
\frac{\mathcal{F}_m[\rho,y_a]}{K^{1/2}N^{3/2}}=\underbrace{2\pi\int \rho x\sum_a  y_a\frac{K_a}{K}}_{T_1}\underbrace{+\pi \int\rho^2\sum_{a}(\tfrac{1}{4}-\delta_a^2)}_{T_2}\underbrace{-\ii\pi\xi^{1/2}\vphantom{\sum_a}\int \rho x^2}_{T_3}\equiv T_1+T_2+T_3,
\end{equation}
where $\delta_a=y_a-y_{a+1}$, the density is normalised to $\int\rho=1$ and $|\delta_a|\leqslant1/2$.

Let us now compute the extremum of this functional. We denote $2\pi\mu$ the Lagrange multiplier of $\int\rho=1$. Recalling that the quiver is circular, so $y_1=y_{n+1}$ and $\sum_a\delta_a=0$, the variations with respect to $\rho$ and $\delta_a$ give
\begin{equation}\label{eq:necklace-eigenvalues}
\rho(x)=\frac{|x|}{K}(q_+-q_-),
\end{equation}
where $q_\pm(x)$ are the two roots of 
\begin{equation}\label{eq:necklace-boundary-curve}
|x| f(q)=K(2\mu+\ii \xi^{1/2}x^2).
\end{equation}
At $\xi=0$, with $s=-qx$, this is the boundary of the polygon $\mathfrak{P}$ rescaled by $2K\mu$, as in~\cite[(3.10)]{Gulotta:2011si}.
For $x>0$, we can use $q$ as the coordinate on the curve, and of the two roots of the quadratic equation we take
\begin{equation}\label{eq:necklace-boundary-curve-root}
x(q)=-\frac{\ii \xi^{-1/2}}{K}\bigg(\tfrac{1}{2}f-\sqrt{\tfrac{1}{4}f^2-2\ii\xi^{1/2}K^2\mu}\bigg),
\end{equation}
which vanishes at $q\to \pm\infty$. We now switch the order of the integrals in the normalisation of $\rho$ and in $T_3$, which gives
\begin{equation}\label{eq:necklace-density-piecewise-integration}
\int \rho \dd x=\frac{1}{K}\int_{\R} x(q)^2\dd q, \quad \int \rho x^2 \dd x=\frac{1}{2K}\int_{\R} x(q)^4 \dd q. 
\end{equation}
Multiplying the variation of~\eqref{eq:necklace-matrix-model} with respect to $\rho$ by $\rho$ and integrating in $\dd x$ gives $T_1+2T_2+T_3=2\pi\mu$. At the extremum, the functional is stationary
under the rescaling $\rho(x)\mapsto\tfrac{1}{\lambda}\rho(x/\lambda)$, $y_a(x)\mapsto y_a(x/\lambda)$, which preserves $\int\rho=1$; 
thus $T_1-T_2+2T_3=0$ and, combining with $T_1+2T_2+T_3=2\pi\mu$, we find $T_1+T_2+T_3=\tfrac{1}{3}(4\pi\mu-T_3)$, that is 
\begin{equation}\label{eq:necklace-free-energy}
\frac{\mathcal{F}_m}{K^{1/2}N^{3/2}}=\frac{4\pi}{3}\mu+\frac{\ii\pi\xi^{1/2}}{3}\int\rho x^2 \dd x.
\end{equation}

It is the dictionary~\eqref{eq:necklace-holographic-dictionary} 
that relates the quiver to the axis $r=0$ of the geometry where the nuts are present. On each rod we define $q(\y)$ 
by
\begin{equation}\label{eq:necklace-map}
\tfrac{1}{4}f(q)^2=\mathcal{G}(\Zz(\y))+\nu, \quad \mathcal{G}(Z)=Z^2-\frac{F_0^2}{Z^2},
\end{equation} 
which at the nuts reduces to~\eqref{eq:necklace-h-dual-equations}. This maps the rod $b$ of the geometry to the segment $[q_b,q_{b+1}]$ of the quiver, where $f$ has slope $\slopeq_b$ and $\h(\Zz)$ has slope $\slope_b=2\slopeq_b/n$. On a rod with $\slopeq_b=0$, both sides of~\eqref{eq:necklace-map} are constant and do not determine $q(\y)$, so $q(\y)$ is taken to be linear between $q_b$ and $q_{b+1}$; using the expression for $K_b$ below~\eqref{eq:necklace-h-dual-equations}, we have $
q'(\y)=K_b/(t_{b+1}-t_b)=8Z_b/(n f_b)$. 
Using $\mathcal{G}'=2Z \h'$, and defining $\hat{\y}\equiv \frac{n}{4}q$, we find on every rod
\begin{equation}\label{eq:necklace:q-derivative}
\frac{\dd \hat{\y}}{\dd \y}=\frac{2\Zz}{f}, \quad \hat{\y}-\y\to 0,\text{ for } \y\to\pm\infty,
\end{equation}
where the second follows from the fact that on the outer rods $f=\pm 4\hat{\y}$, $\h(\Zz)=\pm 2\y$ and $\frac{1}{4}f^2=\h(\Zz)^2-\frac{2}{3}F_0^2\mathcal{P}_3(\Zz)+\nu$. 
Now take 
\begin{equation}
2\ii\xi^{1/2}K^2\mu=\nu+2\ii F_0,
\end{equation}
then~\eqref{eq:necklace-map} gives 
\begin{equation}
\frac{1}{4}f^2-2\ii\xi^{1/2}K^2\mu=\mathcal{G}-2\ii F_0= \bigg(\Zz-\frac{\ii F_0}{\Zz}\bigg)^2, 
\end{equation}
and the curve~\eqref{eq:necklace-boundary-curve}, whose solution is~\eqref{eq:necklace-boundary-curve-root}, is given explicitly in terms of the data of the solution on the axis
\begin{equation}
\mu=\frac{\nu+2\ii F_0}{2\ii \xi^{1/2}K^2}, \quad \ii\xi^{1/2}K x=\tfrac{1}{2}f-\Zz+\frac{\ii F_0}{\Zz}.
\end{equation}

We now have to check that $\int\rho=1$, and then compute the extremum of $\mathcal{F}_m[\rho,y_a]$. Both are integrals along the axis; we define
\begin{equation}
I_k=\int_\mathbb{R}(\ii\xi^{1/2}K x)^k\dd q,  
\end{equation}
where by~\eqref{eq:necklace:q-derivative} $\dd q=\frac{8}{nf}\Zz\dd \y$. Using~\eqref{eq:necklace-density-piecewise-integration}, $\int\rho=-I_2/(\xi K^3)=-I_2/(n_0^2N)$, so the normalisation requires $I_2=-n_0^2 N$. Let us check that this holds. The imaginary part vanishes, in fact
\begin{equation}\label{eq:necklace-density-normalisation-imaginary-part}
\Imp I_2=F_0\int\frac{f-2\Zz}{\Zz}\dd q=\frac{8F_0}{n}\int \left(1-\frac{2 \Zz}{f} \right)\dd \y=\frac{8F_0}{n}\big[\y-\hat{\y}\big]_{-\infty}^{\infty}=0.
\end{equation}
We now show that $\Rep I_2+n_0^2 N=\Rep I_2+\mathcal{E}-\frac{1}{3}\kappa_{abc}K_aK_bK_c=0$. By~\eqref{eq:necklace-charges-n2-n4},~\eqref{eq:necklace-free-energy-gravity} and~\eqref{eq:necklace-topology-cubic-invariant}
\begin{equation}
\begin{aligned}
n_0^2 n_6 &=\frac{4 F_0^2}{n}\int\bigg[\frac{1}{\Zz^2}+\frac{F_0^2}{9\Zz^6}\bigg]\dd \y, \quad & n_0 n_2\cdot n_4 &=-\frac{8 F_0^2}{3n}\int\frac{\h-\y\partial_{\y}\h(\Zz)}{\Zz^3}\dd \y, \\
\tfrac{1}{3} \kappa(n_2) &=\frac{8}{n}\int (\h(\Zz)^2-4\y^2)\dd \y, \quad & \tfrac{1}{3}\kappa_{acd}K_a K_c K_d &=2\int(\tfrac{1}{4}f^2-4\hat{\y}^2)\dd q.
\end{aligned}
\end{equation}
Using~\eqref{eq:necklace-map} and~\eqref{eq:necklace:q-derivative}, we have
\begin{equation}
\frac{n}{4}(n_0^2 N+\Rep I_2)=-\int\frac{\dd}{\dd \y}\bigg[\nu \hat{\y}-\frac{8}{3}(\hat{\y}^3-\y^3)-\frac{2}{3}F_0^2\mathcal{P}_3(\Zz)\y
\bigg]\dd \y=0.
\end{equation}

The free energy can be worked out analogously, and we find
\begin{equation}\label{eq:necklace-free-energy-holographic-match}
\Rep \mathcal{F}_m-\mathcal{F}\propto -8F_0\Rep I_2-\Imp I_4-\frac{32 F_0^3}{n}\int \Zz^{-2}\dd \y \propto\int\bigg(1-2\frac{\Zz}{f}\bigg)\dd \y=0,
\end{equation}
as in~\eqref{eq:necklace-density-normalisation-imaginary-part}, where $\mathcal{F}$ is the free energy from gravity while $\Rep\mathcal{F}_m$ is the one from the matrix model.

Analogously, one can compute $\Imp \mathcal{F}_m$. However, as we did for the $\CP^3$ family, we do not compare it with any gravity result, since the imaginary part of the $S^3$ free energy depends on the CS contact terms of the background fields~\cite{Closset:2012vg}. It would be interesting to carry out this comparison, as well. 

For $n=2$, the necklace is the $\CP^3$ family and~\eqref{eq:necklace-free-energy-holographic-match} reduces to the match in Section~\ref{sec:CP3-matrix-model}. We now make some comments on the $\xi\to 0$ and $\xi \to \infty$ limits. 

When $\xi= 0$,~\eqref{eq:necklace-boundary-curve} gives $x=2K\mu/f$, so $\int\rho=1$ becomes $8 K \mu^2 R(q)=1$. Then 
the free energy becomes $\mathcal{F}_m=\frac{\sqrt{2}\pi}{3}R(q)^{-1/2}N^{3/2}$. For example, for $n=2$, $R(q)=1/K$, and we recover the ABJM result~\eqref{eq:CP3-free-energy-ABJM-limit}.

In the $\xi\to\infty$ limit, on the gravity side $t_i\to 0$: all the nuts merge  
and $Z_i\to z_*=(F_0^2/3)^{1/4}$, with $\h(z_*)=0$. The Page charges $n_2^a$ and $n_4^a$ vanish in this limit, so $N=n_6$, and only the outer rods contribute to \eqref{eq:necklace-free-energy-gravity}, which gives $\mathcal{F}=\frac{3}{5}N=\frac{16}{15n\pi^2 z_*}$. Since $n_0=2\sqrt{3}\pi z_*^2$, the free energy becomes 
\begin{equation}
\mathcal{F}\to c_n n_0^{1/3}N^{5/3}, \quad c_n=\bigg(\frac{n}{2}\bigg)^{2/3}c_2=\frac{3^{13/6}\pi}{40}n^{2/3},
\end{equation}
where $c_2$ is the coefficient of~\eqref{eq:CP3-free-energy-S6/Z2-limit}. This reproduces the $N^{5/3}$ scaling of theories with $\sum_a k_a\neq 0$~\cite[Section 8]{Jafferis:2011zi}, 
while $c_n$ is the real part of the leading coefficient $\frac{3^{5/3}\pi}{20}\ee^{-\ii\pi/6}n^{2/3}$ found for the CS necklaces at fixed levels in~\cite[(1.2)]{Hong:2021bsb}.

We conclude with a remark about coincident nuts and their field theory duals. So far, we have taken the nuts to be non-coincident. When $m$ of them coincide, the $m-1$ rods between them collapse leaving a $\C^2/\Z_m$ singularity. Since the Page charges and the free energy are continuous in this limit, we can still apply the results of this section, taking $K_a=0$ for the collapsed rods. In particular, let us consider the case of $m$ nuts at $t_1$ and $m'=n-m$ nuts at $t_2$, so that we take the levels to be $(K_1,\ldots, K_n)=(\underbrace{0,\ldots, 0}_{m-1},K,\underbrace{0,\ldots, 0}_{m'-1},-K)$. At $F_0=0$ these are the theories of~\cite{Imamura:2008nn}, whose supersymmetry we expect to enhance to $\N=4$. Their gravity duals uplift to $\AdS_4\times S^7/\Gamma$, where $\Gamma$ is a finite group of order $m m ' K$ and their free energy is
\begin{equation}
\mathcal{F}=\frac{\pi}{3}\sqrt{2m m' K} N^{3/2}.
\end{equation}
For $F_0\neq 0$ our necklace solutions are the gravity duals of their $\N=3$ deformation with $\sum k_a=n_0$. When $m=m'$, the solution is the $\CP^3$ family quotiented by $\Z_m$. Finally, when all the nuts coalesce we recover the $\xi\to\infty$ limit of Section~\ref{sec:CP3-family}, but now $M_6=S^6/\Z_n$; for $n=1$ it is the solution of~\cite{Pang:2015vna, DeLuca:2018buk} and the necklace becomes its dual: the theory with one gauge group and one adjoint hypermultiplet of~\cite{Pang:2015rwd}.

\subsection{D6-branes} \label{sec:necklace-D6}

When $c>0$, the end at infinity has $Z=\sqrt{r^2+4 \y^2}+c+O(1/\sqrt{r^2+4 \y^2})$, so by~\eqref{eq:axisymmetric-fields}
\begin{equation}
\cos^2{2\chi}\simeq  \frac{c}{\sqrt{r^2+4 \y^2}} \simeq \frac{c}{Z},
\end{equation}
which corresponds to the D6 end of Section~\ref{sec:D6-family} where now $\alpha=-2c$; this is a stack of $N_{\mathrm{D6}}=2c$ D6-branes in the Toda gauge. At infinity the angle $\Tangle=\psi-\wangleb$ is identified with $\Tangle\sim\Tangle+4\pi/n$, so the D6-branes wrap $\AdS_4\times S^3/\Z_n$, which correctly reduces to $\AdS_4\times S^3/\Z_2=\AdS_4\times \RP^3$ for $n=2$. They are the gravity duals of the necklaces with $N_f$ fundamental hypermultiplets. In a similar fashion to the $n=2$ case in Section~\ref{sec:D6-family}, each D6-brane can carry a $\Z_n$ Wilson line on $S^3/\Z_n$, which controls the node its hypermultiplet couples to~\cite{Gaiotto:2009tk}, but at leading order the charges and free energy only depend on the total $N_f$.

At $F_0=0$ the solution is~\eqref{eq:axisymmetric-massless-necklace-solution} plus the constant $c$. 
Since $\Zz=\frac{1}{2}(f+2c)$ on the axis $r=0$, the free energy~\eqref{eq:necklace-free-energy-gravity} becomes
\begin{equation}
\mathcal{F}=\frac{2}{3\pi^2}\int\frac{\dd q}{(f+2c)^2},
\end{equation}
and the integral is the area of the polygon $\{(x,s)\in\R^2:\sum_a |s+q_a x| +N_f |x| \leqslant 1\}$ with $N_f=2c$ of~\cite[(3.10)]{Gulotta:2011si} for the necklace quivers with $N_f$ fundamental hypermultiplets. 

When $F_0\neq 0$, each fundamental hypermultiplet contributes $\log(2\cosh{\pi\lambda})\simeq \pi |\Rep\lambda|$ for every eigenvalue, which provides an extra term $2\pi \frac{N_f}{2K}\int\rho|x|$ in~\eqref{eq:necklace-matrix-model}, and the computation goes through unchanged but for the replacement $f\mapsto f+N_f$ in~\eqref{eq:necklace-boundary-curve} and~\eqref{eq:necklace-map}. On the outer rods we now have 
\begin{equation}
\tfrac{1}{2}(f+N_f)=2|\hat{\y}|+\tfrac{1}{2}N_f, \quad \h(\Zz)=2|\y|+c,
\end{equation}
so the condition $\hat{\y}-\y\to 0$, which is required for~\eqref{eq:necklace-density-normalisation-imaginary-part}, now holds if and only if $N_f=2c=N_{\mathrm{D6}}$. The holographic dictionary we use is
\begin{subequations} \label{eq:necklace-D6-holographic-dictionary}
\begin{align}
&\kappa_{acd}K_cK_d+2N_f(C^{-1}K)_a =\mathcal{D}^a+2N_f(C^{-1}n_2)_a, \label{eq:necklace-D6-holographic-dictionary-1}\\
&n_0^2 N =\mathcal{E}-\tfrac{1}{3}\kappa_{acd}K_aK_cK_d+\tfrac{1}{2}N_f(n_2\cdot C^{-1}n_2-K\cdot C^{-1}K), 
\end{align}
\end{subequations}
with the Page charges at $b=0$.
The first equation~\eqref{eq:necklace-D6-holographic-dictionary-1} is equivalent to~\eqref{eq:necklace-map}	with $f\mapsto f+N_f$ evaluated at the nuts, which defines $\nu$, together with $K_b=\frac{8}{n}(t_{b+1}-t_b)Z_b/(f_b+N_f)$ for a rod with $\slopeq_b=0$. To see this, we multiply~\eqref{eq:necklace-D6-holographic-dictionary-1} by the Cartan matrix~\eqref{eq:necklace-topology-intersection-matrix} and use $f_{a+1}-f_a=\slopeq_a K_a$. The second condition is $\int\rho=1$. One can then check that, with this dictionary, $\Rep \mathcal{F}_m$ matches $\mathcal{F}$ for every $n$, $\xi$ and $N_f$.

Note that for $n=2$,~\eqref{eq:necklace-D6-holographic-dictionary} reduces to~\eqref{eq:D6-holographic-dictionary}, while for $F_0\to 0$ it gives $K_a=n_2^a$ and $N=n_6$.

A summary of the necklace solutions and their CFT duals is shown in Figure~\ref{fig:quiver-necklaces}.

\newcommand{\necklace}[7]{
\begin{scope}[shift={(#2,0)}]
\draw[black!60, line width=1pt, line cap=round, dash pattern=on 0pt off 3.2pt] (-52:12mm) arc[start angle=-52, end angle=-128, radius=12mm];
\foreach \ang/\lab/\flav [count=\i] in
{90/{#3}/{N_{f,1}}, 30/{#4}/{N_{f,2}}, -30/{#5}/{N_{f,3}}, 210/{#6}/{\scalebox{.8}{$\scriptscriptstyle N_{f,n-1}$}}, 150/{#7}/{N_{f,n}}}{
\node[gauge=7.2mm] (#1\i) at (\ang:12mm) {\footnotesize$\lab$};
\node[flavour=5.9mm] (#1f\i) at (\ang:23mm) {\scalebox{.84}{$\scriptscriptstyle\flav$}};
\foreach \d in {.65,-.65}{
\pgfmathsetmacro\s{min((2.95-sign(cos(\ang))*\d*sin(\ang))/max(abs(cos(\ang)),.001), (2.95+sign(sin(\ang))*\d*cos(\ang))/max(abs(sin(\ang)),.001))}
\pgfmathsetmacro\e{23-\s-.35}
\coordinate (P) at ([shift={(\ang+90:\d mm)}]\ang:15.8mm);
\coordinate (Q) at ([shift={(\ang+90:\d mm)}]\ang:\e mm);
\ifdim\d pt>0pt \draw[chiral] (P) -- (Q); \else \draw[chiral] (Q) -- (P); \fi
}
}
\foreach \a/\b in {1/2, 2/3, 4/5, 5/1}{
\draw[chiral] (#1\a) to[bend left=38] (#1\b);
\draw[chiral] (#1\b) to[bend left=12] (#1\a);
}
\end{scope}}
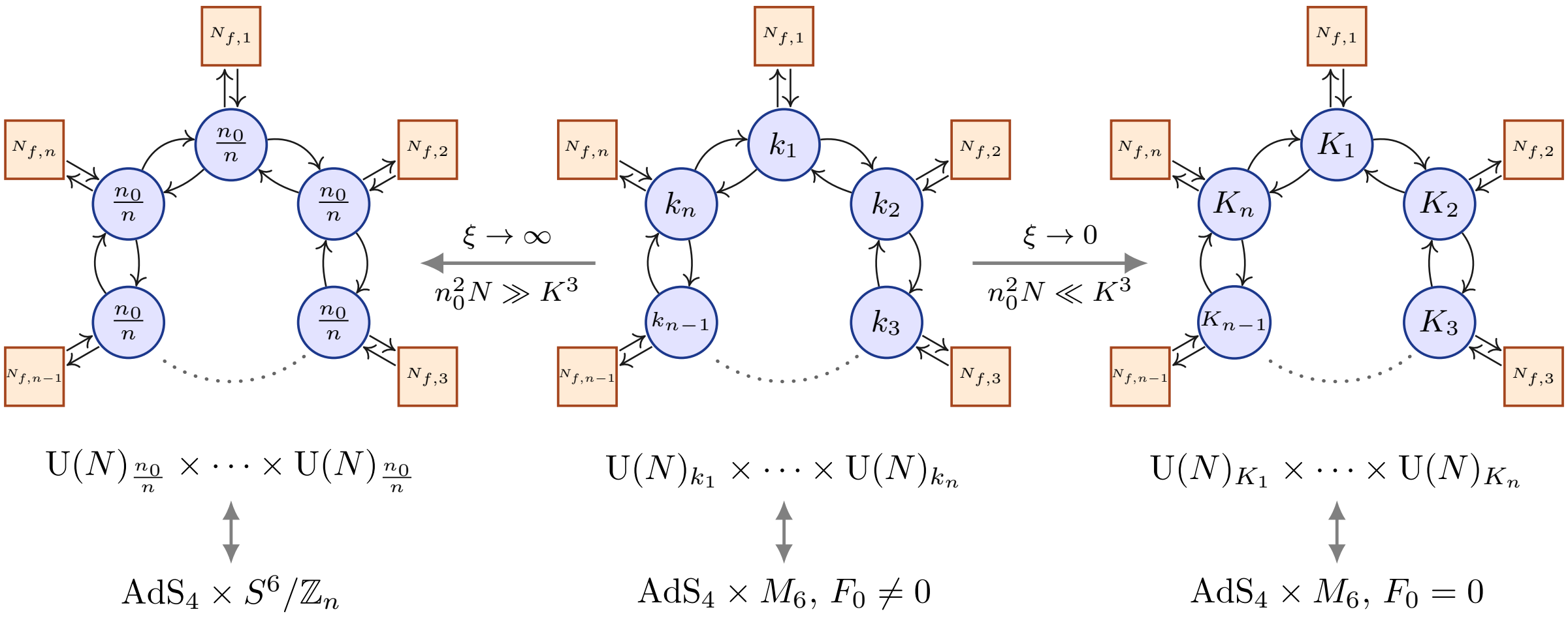
\begin{figure}[!ht]
\centering
\begin{tikzpicture}[every node/.append style={font=\small}, lab/.style={font=\scriptsize, text=black}]
\necklace{l}{-5.6}{\frac{n_0}n}{\frac{n_0}n}{\frac{n_0}n}{\frac{n_0}n}{\frac{n_0}n}
\necklace{c}{0}{k_1}{k_2}{k_3}{\scriptstyle k_{n-1}}{k_n}
\necklace{r}{5.6}{K_1}{K_2}{K_3}{\scriptstyle K_{n-1}}{K_n}
\draw[limit] (-1.75,0) -- node[lab,above]{$\xi\to\infty$} node[lab,below]{$n_0^2N\gg K^3$} (-3.85,0);
\draw[limit] (1.75,0) -- node[lab,above]{$\xi\to0$} node[lab,below]{$n_0^2N\ll K^3$} (3.85,0);
\foreach \x/\g/\m in {
-5.6/{\mathrm U(N)_{\frac{n_0}n}\times\cdots\times\mathrm U(N)_{\frac{n_0}n}}/{\mathrm{AdS}_4\times S^6/\mathbb Z_n},
0/{\mathrm U(N)_{k_1}\times\cdots\times\mathrm U(N)_{k_n}}/{\mathrm{AdS}_4\times M_6{,}\ F_0\neq0},
5.6/{\mathrm U(N)_{K_1}\times\cdots\times\mathrm U(N)_{K_n}}/{\mathrm{AdS}_4\times M_6{,}\ F_0=0}}{
\node (G) at (\x,-2.1) {$\g$};
\node (M) at (\x,-3.35) {$\m$};
\draw[dual, shorten <=0pt, shorten >=0pt] (\x,-2.4) -- (\x,-3.05);}
\end{tikzpicture}
\caption{The figure shows the necklace quivers dual to the axisymmetric solutions, in the same notation as Figure~\ref{fig:quiver-two-nodes}; note that for $n=2$ it reduces to it. The levels are $k_a=K_a+\frac{n_0}n$ with $\sum_aK_a=0$, and $N_f=\sum_aN_{f,a}$ is the number of D6-branes. On the right, one can see the massless necklaces of~\cite{Jafferis:2008qz} with chirals in the fundamental, whose duals uplift to $\mathrm{AdS}_4\times M_7$ with $M_7$ tri-Sasaki. 
On the left, there is the $\mathbb Z_n$ quotient of the one-node theory in Figure~\ref{fig:quiver-two-nodes}, and in the gravity dual all the nuts coincide. (Since only $\sum_ak_a=n_0$ matters at leading order, we take all the levels to be equal.)} 
\label{fig:quiver-necklaces}
\end{figure}

\subsection{Existence} \label{sec:necklace-existence}

The only explicit solutions in the section above are the necklaces with $F_0=0$ and the one with $F_0\neq 0$ and $n=2$, which corresponds to the $\CP^3$ family of Section~\ref{sec:CP3-family} with the possible addition of D6-branes. In this section we provide numerical evidence that the necklace solutions exist also when $F_0\neq 0$ and $n>2$.

To do so, we solve~\eqref{eq:axisymmetric-massive-Joyce} as a boundary-value problem on the half-plane. We use the Ansatz $Z=Z_{\mathrm{ref}}+\delta Z$ with $Z_{\mathrm{ref}}=\h^{-1}(Q)$, where $Q$ is the massless solution~\eqref{eq:axisymmetric-massless-necklace-solution} with the same nuts. For $F_0\neq 0$, the function $Z_{\mathrm{ref}}$ does not solve~\eqref{eq:axisymmetric-massive-Joyce}, but 
it has the correct behaviour~\eqref{eq:necklace-at-infinity}  at infinity and on the axis~\eqref{eq:axisymmetric-h-Ansatz}; thus, we impose that $\delta Z$ vanishes on the axis and at infinity. Plugging the Ansatz into the massive Joyce, it becomes an equation for $\delta Z$
\begin{equation}
(\delta Z)_{rr}-\frac{(\delta Z)_r}{r}+\frac{1}{4}\,\partial_\y^2\big[\h(Z_{\mathrm{ ref}}+\delta Z)-\h(Z_{\mathrm{ ref}})\big]
=-\Big(\partial_r^2-\frac{1}{r}\,\partial_r\Big)\frac{F_0^2}{3Z_{\mathrm{ ref}}^3}\equiv -S,
\end{equation}
with
\begin{equation}
S=\frac{F_0^2\,r^2}{n\,(Z_{\mathrm{ ref}}^4+F_0^2)}\bigg[\sum_i\frac1{\rho_i^3}
+\frac{4Z_{\mathrm{ ref}}^7}{n\,(Z_{\mathrm{ ref}}^4+F_0^2)^2}\Big(\sum_i\frac1{\rho_i}\Big)^2\bigg]>0,
\end{equation}
and $\rho_i=\sqrt{r^2+4(\y-t_i)^2}$.

\begin{figure}[t]
\includegraphics[scale=.6]{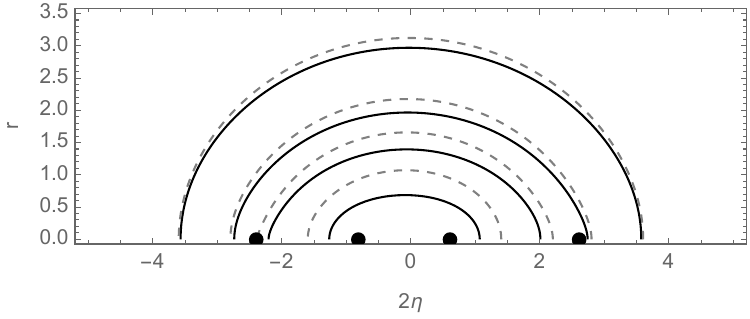}
\includegraphics[scale=.6]{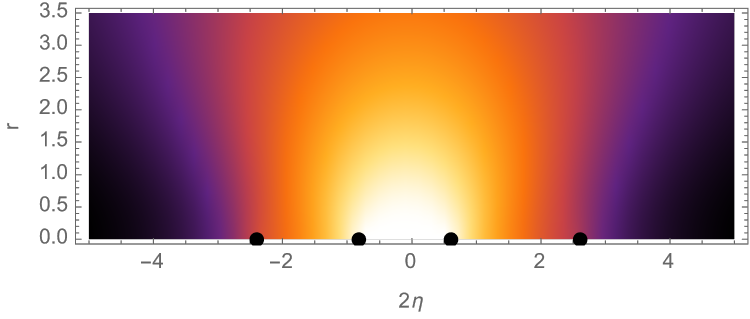}
\caption{A massive necklace with $n=4$ and $F_0=2$. On the left, we have the level sets of $Z$ (solid) versus the massless solution~\eqref{eq:axisymmetric-massless-necklace-solution} with the same nuts (dashed). On the right, the figure shows the difference between the massive and massless solutions, which is largest on the rod with $\slope=0$ and decays at infinity.} 
\label{fig:numerics-F0-vs-nF0}
\end{figure}

\begin{figure}[t]
\centering
\includegraphics[scale=.6]{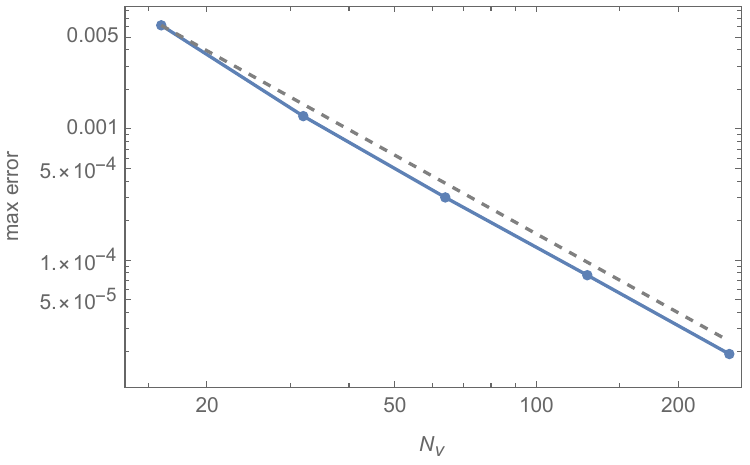}
\caption{The figure shows the largest error of the numerical solution versus the exact one~\eqref{eq:necklace-n2-solution} for $n=2$, $t_{1,2}=\mp \frac{1}{2}$ and $F_0=\frac{4}{5}$, as a function of the number of points $N_v$. (The error is always evaluated at the same points, the ones of the lattice with $N_v=16$.) The dashed line has slope $-2$.}
\label{fig:numerics-convergence-rate}
\end{figure}

We map the half-plane to a rectangle using $r=L v/(1-v^2)$ and $\y=Ls/(1-s^2)$, where $L$ is a constant length, $v\in[0,1)$ and $s\in(-1,1)$, and discretise the derivatives with second-order differences on a lattice of $N_v\times 2N_v$ points. Then, we solve with Newton's method: at each step we correct $\delta Z\to \delta Z+\varphi$, where $\varphi$ vanishes on the axis and at infinity and solves the linearised equation
\begin{equation}
\varphi_{rr}-\frac{\varphi_r}{r}+\frac{1}{4}\partial_\y^2[\h'(Z)\varphi]=-E[Z],
\end{equation}
where $E[Z]$ is the left-hand side of~\eqref{eq:axisymmetric-massive-Joyce}, with $Z$ the solution of the previous step. 
Starting from $\delta Z=0$, we find that it converges in a few steps. For $n=2$ the numerical solution matches~\eqref{eq:necklace-n2-solution}, differing at fixed points by an error that decreases as $1/N_v^2$, as shown in Figure~\ref{fig:numerics-convergence-rate}. For $n=3,\ldots, 8$, where we have no exact solutions, the difference between the solutions on successive lattices decreases at the same rate; a solution with $n=4$ is shown in Figure~\ref{fig:numerics-F0-vs-nF0}. For each configuration, different starting points 
lead to the same solution. The method also converges in presence of coincident nuts and D6-branes, where $Q\mapsto Q+c$.

The positivity conditions~\eqref{eq:axisymmetric-conditions} hold at every interior node. On the rods $Z_r/r$ and $\cos^2{2\chi}$ have positive limits, and at infinity so does $Z^2\cos^2{2\chi}$ (or $Z\cos^2{2\chi}$ in presence of D6-branes). 
Near each nut the solution approaches~\eqref{eq:axisymmetric-solution-near-nuts} with a remainder of order $\epsilon^2$ at a distance $\epsilon$, with no visible signs of $\log \epsilon$. The free energy integrated over the half-plane converges to~\eqref{eq:necklace-free-energy-gravity}.

All in all, this is strong numerical evidence that for every configuration of nuts and every $F_0$ there exists a regular solution. We leave an analytic proof for future work.

\section{Outlook} \label{sec:conclusions}
We have classified all vacua of massive IIA supergravity on $\AdS_4\times M_6$ that preserve at least $\mathcal{N}=3$ supersymmetry, showing that they are governed by a single function that solves the \emph{massive Toda equation}~\eqref{eq:massive-Toda}. We have studied the separable solutions of this PDE, which include a class with the topology of $\AdS_4\times \CP^3$ that we have argued to be dual to CS--matter theories with gauge group $\U(N)_{k_1}\times \U(N)_{k_2}$ and $k_1+k_2= 2\pi F_0$; moreover, we have argued that adding D6-branes at the $\RP^3$ end of this family corresponds to adding fundamental hypermultiplets in the dual field theory. In the non-separable class, we have found that imposing that the solutions preserve at least $\U(1)\times \U(1)$ isometry leads to a deformation of a PDE studied in~\cite{Calderbank:2001uz} that we have called the massive Joyce equation. After imposing suitable boundary conditions, we have defined the geometry of the necklace solutions, showing that their Page charges and free energy are completely fixed by boundary data; assuming an appropriate holographic dictionary, we have matched them against the matrix model of necklace quivers $\U(N)_{k_1}\times \cdots\times\U(N)_{k_n}$ with $\sum_i k_i=2\pi F_0$, supporting the interpretation of the necklace solutions as the geometry of their gravity duals. We have concluded by providing numerical evidence for the existence of these solutions in the massive case beyond $n=2$. 

Several interesting open questions stem from our results, and we plan to develop some of them in the near future. 

Clearly, an important open problem is to prove the existence (and uniqueness) of our necklace solutions, that is to say solutions of the massive Joyce equation with the Ansatz~\eqref{eq:axisymmetric-h-Ansatz} that behave according to~\eqref{eq:necklace-at-infinity} at infinity and~\eqref{eq:axisymmetric-solution-near-nuts} close to the nuts. We provided numerical evidence in Section~\ref{sec:necklace-existence}, but a fully analytic argument would be more reassuring. More ambitiously, it would be very interesting to explore whether the necklace solutions admit a closed-form description at non-zero Romans mass, despite the loss of linearity enjoyed by the equation of their massless cousins.

The dependence of the Page charges and free energy on the axis data alone, without the need for an explicit solution, is suggestive of a connection with equivariant localisation. Indeed, the free energy~\eqref{eq:necklace-integrals-rod-sum} can be written as a sum over the nuts, where both $\U(1)$'s shrink, as expected from a fixed-point formula. It would be interesting to derive these quantities using the methods of~\cite{Couzens:2024vbn, Couzens:2026xmi} and compare them with our results; their methods rely on a single $\U(1)$, that of the R-symmetry, so we expect them to extend the computation of the Page charges and free energy beyond our axisymmetric case which preserves an additional $\U(1)$. 

We also leave for future work to derive the proposed holographic dictionary from a brane construction and to extend it to quivers with unequal ranks, which should correspond to adding fractional branes~\cite{Aharony:2008gk}. As we have mentioned, the ordering of the partial sums of the CS levels, which corresponds to different quivers, is invisible to our analysis; an interesting question is therefore whether it is captured by discrete data, such as the periods of $B$, and whether it becomes visible in the subleading corrections, which have been studied on the field theory side in~\cite{Hong:2021bsb}.

Another desirable result would be a more systematic study of the sources allowed by supersymmetry. In this paper we have focussed our attention on sources corresponding to a relatively small set of behaviours at the boundary; it would be interesting to see whether allowing more general sources also in the interior of the geometry can lead to new families of solutions. 
More generally, one may ask whether other solutions of the massive Toda equation exist beyond the separable and axisymmetric Ansätze that we considered here. An even more ambitious question is whether the massive Toda equation corresponds to a general geometric structure that generalises the self-dual Einstein metrics with one Killing vector described by the usual $\SU(\infty)$-Toda equation~\cite{Przanowski:1991ru, Tod:1995vm}. For example, a different modification of the $\SU(\infty)$-Toda equation describes conformally Kähler Einstein--Maxwell metrics~\cite{Araneda:2023xnv}. Developing a similar interpretation for our case would turn finding solutions to the massive Toda equation and, consequently, of $\N=3$ vacua of massive IIA on $\AdS_4$ into a geometric problem.

\section*{Acknowledgements and methodological note}
\noindent 
I am grateful to Dario Martelli and Alessandro Tomasiello for discussions, correspondence and precious comments on the draft. 

This project started with a prompt I gave to Opus 5.5 on 5 October 2026, a few days after reading~\cite{Conti:2026cyd}. The latter reminded me that results for $\N=3$ were scarce, and that hope for a cohomogeneity-one solution on $\CP^3$ was given in the outlook of~\cite{DeLuca:2018buk}. Opus 5.5 was able to identify the cohomogeneity-one metric on $\CP^3$ (even though in a different form than the current one in Section~\ref{sec:CP3-family}). A suitable change of coordinates, also found by Opus 5.5, made the whole metric depend on a single function obeying a deformation of the $\SU(\infty)$-Toda equation, which suggested an $\N=3$ classification was worth attempting. In addition to Opus 5.5, I have used Opus 5.6, Fable 5.2, Astra 6, 6.1, 6.2 and 6.3. Despite the heavy use of AI, I have personally checked the results by hand or with Mathematica, and written the resulting prose; full responsibility for the contents of this paper rests solely on me. 

\appendix

\section{Conventions} \label{app:conventions}

In this appendix we state the main conventions used throughout the paper. In Sections~\ref{sec:susy-system} and~\ref{sec:massive-Toda} we use an orthonormal frame $e^1,\ldots,e^6$, the complex one-forms $E^k=e^{2k-1}+\ii\,e^{2k}$, and the two-forms $\omega_k=e^{2k-1}\wedge e^{2k}$. With these conventions, the fundamental two-form $J$ is $J=\omega_1+\omega_2+\omega_3$ and the volume form is $\vol_6=e^{123456}$. Note that, by~\eqref{eq:SO3R-frame-Killing}, we choose the frame so that $e^1, e^2, e^3$ are along the orbits of $\SO(3)_R$ and $e^4,e^5,e^6$ along the base $B_3$.

The generators of $\Cliff(6)$ are taken to be in the creator basis
\begin{equation}\label{eq:app-6d-gamma-matrices}
\begin{aligned}
\gamma_1 &=\sigma_1\otimes \mathbf{1}\otimes \mathbf{1}, \quad &\gamma_2 &=\sigma_2\otimes \mathbf{1}\otimes \mathbf{1},\quad
&\gamma_3 &=\sigma_3\otimes\sigma_1\otimes \mathbf{1},\\
\gamma_4 &=\sigma_3\otimes\sigma_2\otimes \mathbf{1}, \quad &\gamma_5 &=\sigma_3\otimes\sigma_3\otimes\sigma_1,\quad &\gamma_6 &=\sigma_3\otimes\sigma_3\otimes\sigma_2,
\end{aligned}
\end{equation}
with the chirality matrix in six dimensions given by
\begin{equation}
\gamma_*=\ii\gamma_{123456}=\sigma_3\otimes \sigma_3\otimes \sigma_3.
\end{equation}
Consequently, the spinors are taken to be in the basis $\ket{s_1s_2s_3}$, with $s_k=\pm$ and
$\sigma_3\ket\pm=\pm\ket\pm$ on each factor. 

The combinations $\frac{1}{2}(\gamma_{2k-1}\pm\ii\gamma_{2k})$ annihilate the states with $s_k=\pm $ and flip the sign of $s_k$ when $s_k=\mp$. For example, since the one-forms $E^k$ act on the spinors as $\gamma_{2k-1}+\ii \gamma_{2k}$, the state $\kpm +++$ is annihilated by $E^1$, $E^2$ and $E^3$.

The ten-dimensional frame is $(\ee^A\hat e^\mu,e^m)$ with $\hat e^\mu$ a frame for
$\dd s^2(\AdS_4)$ and $e^m$ a frame for $g_6$. The generators of $\Cliff(1,9)$ then decompose as
\begin{equation}
\Gamma_\mu=\gamma_\mu\otimes1,\qquad \Gamma_{m}=\gamma_{(5)}\otimes\gamma_m,\qquad \gamma_{(5)}=\ii\gamma_0\gamma_1\gamma_2\gamma_3.
\end{equation}
Then the chirality matrix in ten dimensions reads $\Gamma_{11}\equiv\Gamma^{0123}\Gamma^{123456}=\gamma_{(5)}\otimes\gamma_*$. 

In the democratic formulation, the supersymmetry variations are (see for example~\cite[(10.1.33a)--(10.1.33b), (10.1.34)]{Tomasiello:2022dwe})
\begin{subequations}\label{eq:app-IIAm-KSE}
	\begin{align}
		\delta\psi^1_M&=\big(\nabla_M-\tfrac{1}{4}H_M\big)\epsilon_1+\tfrac{\ee^\phi}{16}\,\slashed{F}^{(10d)}\Gamma_M\epsilon_2, &
		\delta\lambda^1&=\big(\slashed{\partial}\phi-\tfrac{1}{2}\slashed H\big)\epsilon_1+\tfrac{\ee^\phi}{16}\,\Gamma^M\slashed{F}^{(10d)}\Gamma_M\epsilon_2,\\
		\delta\psi^2_M&=\big(\nabla_M+\tfrac{1}{4}H_M\big)\epsilon_2+\tfrac{\ee^\phi}{16}\,\lambda\slashed{F}^{(10d)}\Gamma_M\epsilon_1, &
		\delta\lambda^2&=\big(\slashed\partial\phi+\tfrac{1}{2}\slashed H\big)\epsilon_2+\tfrac{\ee^\phi}{16}\,\Gamma^M\lambda \slashed{F}^{(10d)}\Gamma_M\epsilon_1.
	\end{align}
\end{subequations}

The Majorana conjugate is given by $\eta^c=B\eta^*$ with $B=\gamma_2\gamma_4\gamma_6$; it obeys
$B\gamma_mB^{-1}=-\gamma_m^*$, $BB^*=1$, and it flips the three signs,
\begin{equation}\label{eq:B}
B\ket{s_1s_2s_3}=-\ii\,s_1s_3\,\ket{(-s_1)(-s_2)(-s_3)},\qquad s_1s_3=\pm1.
\end{equation}
On AdS$_4$, $\zeta^c=B_4\zeta^*$ with $B_4\gamma_\mu^*B_4^{-1}=\gamma_\mu$ and $B_4B_4^*=1$. Then
$B_4\gamma_{(5)}^*B_4^{-1}=-\gamma_{(5)}$, so $\zeta_-=(\zeta_+)^c$ has negative chirality, and $B_{10}=B_4\otimes B$ obeys
$B_{10}\Gamma_M^*B_{10}^{-1}=\Gamma_M$ and $B_{10}B_{10}^*=1$: the $\epsilon_i$ of Section~\ref{sec:susy-system} are Majorana, and
$\zeta=\zeta_++\zeta_-$ obeys $\hat\nabla_\mu\zeta=\frac{1}{2}\hat\gamma_\mu\zeta$. An explicit choice is
\begin{equation}
\gamma_0=\ii\sigma_1\otimes\mathbf{1}, \quad \gamma_1=\sigma_2\otimes\mathbf{1}, \quad \gamma_2=\sigma_3\otimes\sigma_1, \quad \gamma_3=\sigma_3\otimes \sigma_2,
\end{equation}
for which $B_4=-\sigma_3\otimes\sigma_1$.

With an abuse of notation, we drop the slash that denotes the Clifford map, and identify a bispinor $\eta_a\otimes\eta_b^\dagger$ with the polyform whose
components in the frame are
\begin{equation}\label{eq:clifford}
\Phi_{m_1\dots m_k}=\tfrac18\,\eta_b^\dagger\gamma_{m_k\dots m_1}\eta_a .
\end{equation}

We now state a handy rule to compute bilinears from the spinors. 
For $\ket r=\ket{r_1r_2r_3}$ and
$\ket s=\ket{s_1s_2s_3}$, the polyform of $8\ket r\langle s|$ is
\begin{equation}\label{eq:bispinor-ladder-rule}
8\ket r\langle s|=\epsilon_{rs}\,f_1\wedge f_2\wedge f_3,\qquad
f_k=\begin{cases}1-\ii\omega_k,& r_k=s_k=+,\\ 1+\ii\omega_k,& r_k=s_k=-,\\ E^k,& r_k=+,\ s_k=-,\\ \bar E^k,& r_k=-,\ s_k=+,
\end{cases}
\end{equation}
with the signs $\epsilon_{rs}$ of Table~\ref{tab:bispinor-ladder-rule-signs}.
In fact, the operators $\frac12(\gamma_{2k-1}\pm \ii\gamma_{2k})$ act as fermionic raising and lowering operators on
the $k$-th factor, and $\ket r\langle s|$ is a product of one projector or one ladder operator per factor. The signs
come from moving the $\sigma_3$ strings through.

\begin{table}[ht]\centering
\begin{tabular}{c|cccc|cccc}
\toprule
$r\backslash s$ & $\bpm{+}{+}{+}$&$\bpm{+}{-}{-}$&$\bpm{-}{+}{-}$&$\bpm{-}{-}{+}$ & $\bpm{+}{+}{-}$&$\bpm{+}{-}{+}$&$\bpm{-}{+}{+}$&$\bpm{-}{-}{-}$\\\midrule
$\kpm{+}{+}{+}$ & $+$&$-$&$-$&$-$ & $+$&$+$&$+$&$-$\\
$\kpm{+}{-}{-}$ & $+$&$+$&$-$&$+$ & $+$&$-$&$+$&$+$\\
$\kpm{-}{+}{-}$ & $+$&$+$&$+$&$-$ & $+$&$-$&$-$&$-$\\
$\kpm{-}{-}{+}$ & $+$&$-$&$+$&$+$ & $+$&$+$&$-$&$+$\\\bottomrule
\end{tabular}
\caption{The table summarises the signs $\epsilon_{rs}$ in \eqref{eq:bispinor-ladder-rule}, for $\ket r$ of positive chirality in the rows and $\langle s|$ of either chirality
in the columns; we label both by $r_1r_2r_3$ and $s_1s_2s_3$.}\label{tab:bispinor-ladder-rule-signs}
\end{table}

\section{Details on the bilinears} \label{app:bilinears-details}

\subsection{Spinor parametrisation} \label{app:spinor-parametrisation-proof}

Here we prove the opening statement of Section~\ref{sec:parametrisation-of-the-spinors}, namely the spinor parametrisation at a point.  

We start by noting that combining the zero-form components of~\eqref{eq:6d-bispinor-system-3} and~\eqref{eq:6d-bispinor-system-5} 
gives
\begin{equation}\label{eq:scalar-matrix}
\Imp \Phi_{+,0}^{IJ}=-\frac{1}{8}\ee^{2A+\phi}\left(\frac{f}{3}\delta^{IJ}+F_0 \ee^{-A}f^{IJ}\right).
\end{equation}
Since the zero form part of $\Phi_+^{IJ}=\eta_1^I\otimes {(\eta_2^J)^{c}}^\dagger$ is $\frac{1}{8}{(\eta_2^J)^{c}}^\dagger\eta_1^I \equiv \frac{1}{8}\overline{M^{IJ}}$,~\eqref{eq:scalar-matrix} gives
\begin{equation}\label{eq:app-scalar-matrix}
\Imp M^{IJ}=\ee^{2A+\phi}\bigg(\frac{f}{3}\delta^{IJ}+F_0\ee^{-A}f^{IJ}\bigg).
\end{equation}

For ease of notation we introduce $\etaconj\equiv\eta_2^c$. We recall~\eqref{eq:bilinear-system-after-simplification}
\begin{equation}\label{eq:spinors-scalar-product}
(\eta_1^I)^\dagger\eta_1^J=	(\etaconj^I)^\dagger\etaconj^J=\ee^A\delta^{IJ}+\ii f^{IJ}, \quad M^{IJ}=	(\eta_1^I)^\dagger \etaconj^J.
\end{equation}
We now use $\SO(3)_R$ to make the $y^a$ point in the direction of the third axis, namely $y^a=-|y|\delta^{a3}$. Now take the norm of $\eta_1^{(-)}=\eta_1^1 - \ii \eta_1^2$ from~\eqref{eq:bilinear-system-after-simplification}
\begin{equation}
0\leqslant \| \eta_1^1-\ii\eta_1^2 \|^2=2\ee^A+2f^{12}=2\ee^A-2\ee^{-A}|y|,
\end{equation}
where in the last step we used~\eqref{eq:R-symmetry-vectors-definition}, so $|y|\leqslant \ee^{2A}$. Thus, it is useful to introduce $\chi\in [0,\frac{\pi}{4}]$ to parametrise $|y|=\ee^{2A}\cos{2\chi}$, that is $f^{12}=-f^{21}=-\ee^A\cos{2\chi}$ and $f^{13}=f^{23}=0$ by~\eqref{eq:R-symmetry-vectors-definition}. After this $\SO(3)_R$ rotation, the combinations $\eta^{(+)}=\eta^1 + \ii \eta^2$, $\eta^{(-)}=\eta^1 - \ii \eta^2$ and $\eta^{(0)}=\eta^3$, for both $\eta_1^I$ and $\etaconj^I$, are orthogonal with norms $2\ee^{A/2}\cos\chi$, $2\ee^{A/2}\sin\chi$ and $\ee^{A/2}$, respectively. 

Given that both $\eta_1^I$ and $\etaconj^I$ are positive chiral spinors and by~\eqref{eq:spinors-scalar-product} they have the same norms and inner products, there must be a matrix $U\in\Spin(6)\simeq\SU(4)$ such that 
\begin{equation}\label{eq:app-spinor-relation-via-unitary-matrix}
\etaconj^I=U \eta_1^I, \quad U\in \SU(4).
\end{equation}
We use $\Spin(6)$ to fix the $\eta_1^I$ to
\begin{equation}
\begin{aligned}
\eta_1^1 &=\ee^{A/2}(\cos{\chi}\kpm +++- \sin{\chi}\kpm -+-), \\
\eta_1^2 &=-\ii\ee^{A/2}(\cos{\chi}\kpm +++ + \sin{\chi}\kpm -+-), \\
\eta_1^3 &=\ee^{A/2}\kpm +--,
\end{aligned}
\end{equation}
from which we have $\eta_1^{(+)}=2\cos{\chi}\ee^{A/2}\kpm +++$ and $\eta_1^{(-)}=-2\sin{\chi}\ee^{A/2} \kpm -+-$. Since $U\in \Spin(6)$, that is $U=\ee^{\frac{1}{4}\omega^{mn}\gamma_{mn}}$ for some real $\omega^{mn}$, $U$ commutes with charge conjugation, that is $(U\eta)^c=U\eta^c$. Moreover, by the same argument, $U^\dagger \gamma_m U=R_m{}^n\gamma_n$, where $R\in\SO(6)$. Inserting now $\eta_2^I=(U\eta_1^I)^c$ in~\eqref{eq:bispinor-scalar-matrix-1-form-definition}, we find $c_2^{IJ}=-R\bar{c}_1^{IJ}$, and by~\eqref{eq:xiIJ-definition}
\begin{equation}\label{eq:app-im-xi-reflection}
\Imp \xi^{IJ}=(1+R)\Imp c_1^{IJ}.
\end{equation}
By~\eqref{eq:xi-IJ-0}, the left-hand side vanishes, so $R$ reverses the three vectors $\Imp c_1^{IJ}$. Note that they are orthogonal, with $\|\Imp c_1^{12}\|^2=\ee^{2A}\sin^2{2\chi}$ and $\|\Imp c_1^{13}\|^2=\|\Imp c_1^{23}\|^2=\ee^{2A}$, so we need $\chi\neq 0$ to have them independent. With
\begin{equation}
\ket \upsilon =\sin{\chi}\kpm +-- - \cos{\chi} \kpm --+, \quad \ket \tau=\cos{\chi}\kpm +-- + \sin{\chi}\kpm --+,
\end{equation}
we see that the $U$ that acts as
\begin{equation}\label{eq:app-spinor-U-action}
\left\{
\begin{aligned}
&U (-\kpm -+-, \ket \upsilon) =\ii  (-\kpm -+-, \ket \upsilon)V\\
&U (\kpm +++, \ket \tau) = \ii (\kpm +++, \ket \tau) \bar{V} 
\end{aligned}	\right. , \quad V=\begin{pmatrix}\alpha & \beta \\ -\bar{\beta} &\bar{\alpha}\end{pmatrix}\in\SU(2)
\end{equation}
satisfies $\Imp \xi^{IJ}=0$ for all $V\in\SU(2)$. Conversely, all the solutions must be of this form. To see this, we write $U=\ii\gamma_* W$, with $W\in\Spin(6)$. Since $\gamma_*$ anticommutes with $\gamma_m$, we have $U^\dagger \gamma_m U=-W^\dagger \gamma_m W$; so $U$ reverses the three vectors $\Imp c_1^{IJ}$ if and only if $W$ leaves them invariant, that is when $W$ is a rotation of the three directions orthogonal to them
\begin{equation}
n_1=e^3, \quad n_2=-\sin\chi\, e^1+\cos\chi\, e^5, \quad n_3=-\sin\chi\, e^2+\cos\chi\, e^6.
\end{equation}
Such a $W$ is then the exponential of a linear combination of $n_2^mn_3^n\gamma_{mn}$, $n_3^mn_1^n\gamma_{mn}$ and $n_1^mn_2^n\gamma_{mn}$ with real coefficients. On the pair $(-\kpm -+-, \ket\upsilon)$ these act as the matrices $-\ii \sigma_3, \ii\sigma_1$ and $-\ii\sigma_2$, respectively (\eg $n_2^mn_3^n\gamma_{mn}(-\kpm -+-, \ket\upsilon)=\ii(\kpm -+-, \ket\upsilon)$); on the pair $(\kpm +++, \ket \tau)$ they act as their complex conjugates. Therefore, $W$ acts on the two pairs as a matrix $V\in\SU(2)$ and its complex conjugate $\bar V$. Since these spinors have positive chirality, $U=\ii\gamma_* W$ is exactly~\eqref{eq:app-spinor-U-action}.

From $\eta^3_1=\ee^{A/2}(\sin{\chi}\ket \upsilon+\cos{\chi}\ket \tau)$ and~\eqref{eq:app-spinor-relation-via-unitary-matrix}, we find $\Imp M^{13}+\ii \Imp M^{23}=\ee^A \beta$; thus, $\beta=0$ by~\eqref{eq:app-scalar-matrix}, since $f^{13}=f^{23}=0$. This implies $V=\mathrm{diag}(\ee^{-\ii a},\ee^{\ii a})$ for an angle $a$, so we have
\begin{equation}
\etaconj^{(\pm)} =\ii \ee^{\pm\ii a}\eta_1^{(\pm)}, \quad  \etaconj^3 =\ii \ee^{A/2}(\sin{\chi}\,\ee^{\ii a}\ket \upsilon+\cos{\chi}\, \ee^{-\ii a}\ket{\tau}).
\end{equation}
The remaining components of $\Imp M$ are
\begin{equation}
\Imp M^{11}=\Imp M^{22}=\Imp M^{33}=\ee^A \cos a, \quad \Imp M^{12}=\ee^A\sin a,
\end{equation}
which by~\eqref{eq:app-scalar-matrix} yield 
\begin{equation}
\ee^{A+\phi}f=3\cos a, \quad \ee^{A+\phi}F_0\cos{2\chi}=-\sin a,
\end{equation}
which proves~\eqref{eq:spinor-parametrisation-angle-dilaton}.

To conclude, we apply the $\SU(2)$ map
\begin{equation}
\begin{aligned}
\kpm +-- &\mapsto -\ee^{\ii b}(\cos{\chi}\, \ee^{-\ii a}\kpm +--+ \sin{\chi}\, \ee^{\ii a} \kpm --+), \\
\kpm --+ &\mapsto \ee^{-\ii b}(\sin{\chi}\, \ee^{-\ii a}\kpm +--  -\cos{\chi}\, \ee^{\ii a} \kpm --+),
\end{aligned}
\end{equation}
which leaves $\eta_1^{(\pm)}$ and $\etaconj^{(\pm)}$ unchanged. We choose the phase $\ee^{\ii b}$ as in~\eqref{eq:spinor-parametrisation-phase} 
\begin{equation}
\ee^{\ii b}=\frac{\cos a+\ii \cos 2\chi\, \sin a}{q},\quad q^2=\cos^2 a+\cos^2 {2\chi}\, \sin^2 a.
\end{equation}
All in all, using $\eta_2^I=(\etaconj^I)^c$, we have
\begin{subequations}\label{eq:spinor-parametrisation-U1-weight}
\begin{align}
\eta_1^{(+)} &= 2\ee^{A/2}\cos\chi\,\kpm +++ , \notag \\
\eta_1^{(-)} &= -2\ee^{A/2}\sin\chi\,\kpm -+- ,\\
\eta_1^{(0)} &= -\ee^{A/2}\ee^{\ii b}\big(\cos\chi\,\ee^{-\ii a}\kpm +-- + \sin\chi\,\ee^{\ii a}\kpm --+\big), \notag
\intertext{and}
\eta_2^{(+)} &= 2\ee^{A/2}\sin\chi\,\ee^{\ii a}\kpm +-+ , \notag \\
\eta_2^{(-)} &= -2\ee^{A/2}\cos\chi\,\ee^{-\ii a}\kpm --- ,\\
\eta_2^{(0)} &= -\ee^{A/2}\ee^{\ii b}\big(\sin\chi\,\kpm ++- + \cos\chi\,\kpm -++\big). \notag
\end{align}
\end{subequations}
From $\eta^{(\pm)}=\eta^{1}\pm\ii \eta^{2}$ and $\eta^{(0)}=\eta^3$, we recover~\eqref{eq:spinor-parametrisation}.

\subsection{From the bispinors to the frame}

From~\eqref{eq:spinor-parametrisation-U1-weight} and~\eqref{eq:bispinor-ladder-rule}, one can compute all the bispinors $\Phi_{\pm}^{(AB)}$, which we list in Table~\ref{tab:all-bilinears}. The derivation of Section~\ref{sec:massive-Toda} uses only those in Table~\ref{tab:section-bilinears}, while the additional entries of Table~\ref{tab:all-bilinears} are used in Section~\ref{sec:RR-fluxes-and-sufficiency} to argue that the remaining components of~\eqref{eq:6d-bispinor-system} are identically satisfied.

\begin{table}[ht]\centering
\renewcommand{\arraystretch}{1.35}
\setlength{\aboverulesep}{0pt}
\setlength{\belowrulesep}{0pt}
\begin{tabular}{l|l}
\toprule
$(AB)$ & $\Phi_-^{(AB)}$, in units of $\ee^A$ \\
\midrule
$(++)$ & $\tfrac{1}{4}\sin{2\chi}\,\ee^{-\ii a}\,(1-\ii\omega_1)\wedge E^2\wedge(1-\ii\omega_3)$ \\
$(+-)$ & $\tfrac{1}{2}\cos^2\chi\,\ee^{\ii a}\,E^1\wedge E^2\wedge E^3$ \\
$(-+)$ & $\tfrac{1}{2}\sin^2\chi\,\ee^{-\ii a}\,\bar E^1\wedge E^2\wedge\bar E^3$ \\
$(--)$ & $-\tfrac{1}{4}\sin{2\chi}\,\ee^{\ii a}\,(1+\ii\omega_1)\wedge E^2\wedge(1+\ii\omega_3)$ \\
$(+0)$ & $-\tfrac{1}{8}\sin{2\chi}\,\ee^{-\ii b}\,(1-\ii\omega_1)\wedge(1-\ii\omega_2)\wedge E^3
-\tfrac{1}{4}\cos^2\chi\,\ee^{-\ii b}\,E^1\wedge(1-\ii\omega_2)\wedge(1-\ii\omega_3)$ \\
$(-0)$ & $\tfrac{1}{4}\sin^2\chi\,\ee^{-\ii b}\,\bar E^1\wedge(1-\ii\omega_2)\wedge(1+\ii\omega_3)
-\tfrac{1}{8}\sin{2\chi}\,\ee^{-\ii b}\,(1+\ii\omega_1)\wedge(1-\ii\omega_2)\wedge\bar E^3$ \\
$(0+)$ & $\tfrac{1}{8}\sin{2\chi}\,\ee^{\ii(b-2a)}\,(1-\ii\omega_1)\wedge(1+\ii\omega_2)\wedge\bar E^3
-\tfrac{1}{4}\sin^2\chi\,\ee^{\ii b}\,\bar E^1\wedge(1+\ii\omega_2)\wedge(1-\ii\omega_3)$ \\
$(0-)$ & $\tfrac{1}{4}\cos^2\chi\,\ee^{\ii b}\,E^1\wedge(1+\ii\omega_2)\wedge(1+\ii\omega_3)
+\tfrac{1}{8}\sin{2\chi}\,\ee^{\ii(2a+b)}\,(1+\ii\omega_1)\wedge(1+\ii\omega_2)\wedge E^3$ \\
$(00)$ & $\tfrac{1}{8}\big[\tfrac{1}{2}\sin{2\chi}\,\ee^{-\ii a}\,(1-\ii\omega_1)\wedge\bar E^2\wedge(1+\ii\omega_3)
+\cos^2\chi\,\ee^{-\ii a}\,E^1\wedge\bar E^2\wedge\bar E^3$ \\
& $\qquad+\sin^2\chi\,\ee^{\ii a}\,\bar E^1\wedge\bar E^2\wedge E^3
-\tfrac{1}{2}\sin{2\chi}\,\ee^{\ii a}\,(1+\ii\omega_1)\wedge\bar E^2\wedge(1-\ii\omega_3)\big]$ \\
\midrule
$(AB)$ & $\Phi_+^{(AB)}$, in units of $\ee^A$ \\
\midrule
$(++)$ & $-\tfrac{\ii}{4}\sin{2\chi}\,\ee^{\ii a}\,E^1\wedge(1-\ii\omega_2)\wedge E^3$ \\
$(+-)$ & $-\tfrac{\ii}{2}\cos^2\chi\,\ee^{-\ii a}\,(1-\ii\omega_1)\wedge(1-\ii\omega_2)\wedge(1-\ii\omega_3)$ \\
$(-+)$ & $-\tfrac{\ii}{2}\sin^2\chi\,\ee^{\ii a}\,(1+\ii\omega_1)\wedge(1-\ii\omega_2)\wedge(1+\ii\omega_3)$ \\
$(--)$ & $\tfrac{\ii}{4}\sin{2\chi}\,\ee^{-\ii a}\,\bar E^1\wedge(1-\ii\omega_2)\wedge\bar E^3$ \\
$(+0)$ & $-\tfrac{\ii}{4}\cos^2\chi\,\ee^{\ii b}\,(1-\ii\omega_1)\wedge E^2\wedge E^3
-\tfrac{\ii}{8}\sin{2\chi}\,\ee^{\ii b}\,E^1\wedge E^2\wedge(1-\ii\omega_3)$ \\
$(-0)$ & $-\tfrac{\ii}{8}\sin{2\chi}\,\ee^{\ii b}\,\bar E^1\wedge E^2\wedge(1+\ii\omega_3)
+\tfrac{\ii}{4}\sin^2\chi\,\ee^{\ii b}\,(1+\ii\omega_1)\wedge E^2\wedge\bar E^3$ \\
$(0+)$ & $\tfrac{\ii}{8}\sin{2\chi}\,\ee^{\ii b}\,E^1\wedge\bar E^2\wedge(1+\ii\omega_3)
-\tfrac{\ii}{4}\sin^2\chi\,\ee^{\ii(2a+b)}\,(1+\ii\omega_1)\wedge\bar E^2\wedge E^3$ \\
$(0-)$ & $\tfrac{\ii}{4}\cos^2\chi\,\ee^{\ii(b-2a)}\,(1-\ii\omega_1)\wedge\bar E^2\wedge\bar E^3
+\tfrac{\ii}{8}\sin{2\chi}\,\ee^{\ii b}\,\bar E^1\wedge\bar E^2\wedge(1-\ii\omega_3)$ \\
$(00)$ & $\tfrac{\ii}{8}\big[-\cos^2\chi\,\ee^{\ii(2b-a)}\,(1-\ii\omega_1)\wedge(1+\ii\omega_2)\wedge(1+\ii\omega_3)
-\tfrac{1}{2}\sin{2\chi}\,\ee^{\ii(2b-a)}\,E^1\wedge(1+\ii\omega_2)\wedge\bar E^3$ \\
& $\qquad+\tfrac{1}{2}\sin{2\chi}\,\ee^{\ii(a+2b)}\,\bar E^1\wedge(1+\ii\omega_2)\wedge E^3
-\sin^2\chi\,\ee^{\ii(a+2b)}\,(1+\ii\omega_1)\wedge(1+\ii\omega_2)\wedge(1-\ii\omega_3)\big]$ \\
\bottomrule
\end{tabular}
\caption{the table displays all the bispinors of~\eqref{eq:spinor-parametrisation-U1-weight}.
The forms $E^k$, $\omega_k$ are defined in~\eqref{eq:fundamental-holomorphic-vielbein}, while the phase $\ee^{\ii b}$ is in \eqref{eq:spinor-parametrisation-phase}.}
\label{tab:all-bilinears}
\end{table}

\section{The massless limit and the tri-Sasaki class} \label{app:11d-sugra-limit}

In this appendix we consider the massless case $F_0=0$ and uplift our solutions to eleven dimensions. By~\cite{Conti:2026cyd} every $\AdS_4$ solution of eleven-dimensional supergravity that preserves at least $\N=3$ is $\AdS_4\times M_7$ with Freund--Rubin flux and $M_7$ that is tri-Sasaki; 
therefore we expect the uplift of our solutions to be in that class. 

Concretely, we take $F_0=0$ and work in the Toda gauge $c_0=1$. By~\eqref{eq:massive-Toda}, $h=1$ and the function $u$ satisfies the $\SU(\infty)$-Toda equation~\eqref{eq:Toda}. Now~\eqref{eq:AdS4-N3-metric-functions} and~\eqref{eq:AdS4-N3-dilaton} give $q=1$ and $\ee^{\phi}=\ee^{3A}$. Locally $\Omega=\dd\theta$ and from~\eqref{eq:introduction-fluxes} we have
\begin{equation}
B=0, \quad F_4=0, \quad F_2=\dd\bigg(C_1-\frac{1}{2}\theta\bigg).
\end{equation}

\subsection{Uplift}

We call $x^{11}$ the coordinate of the M-theory circle. The uplift is given by 
\begin{equation}\label{eq:app-uplift}
\dd s^2_{11}=\ee^{-2\phi/3}\dd s^2_{10}+\ee^{4\phi/3}(\dd x^{11}+C_1-\frac12\theta)^2,
\end{equation}
which gives
\begin{equation}
\begin{aligned}
\dd s^2_{11} &=\dd s^2(\AdS_4)+\dd s^2(M_7), \quad &\dd s^2(M_7) &=\sum_{m=1}^7(\sfe^m)^2, \\
\sfe^m &=\ee^{-A}e^m\,\,\, (m\leqslant 6), \quad &\sfe^7 &=\ee^{2A}\big(\dd x^{11}+C_1-\tfrac{1}{2}\theta\big),
\end{aligned}
\end{equation}
where $e^m$ is the frame~\eqref{eq:frame-derivation}. The M-theory four-form is of Freund--Rubin type
\begin{equation}
G=F_4^{(10d)}
+H\wedge\bigg(\dd x^{11}+C_1-\tfrac{1}{2}\theta\bigg)=f\ee^{4A}\,\mathrm{vol}(\AdS_4)=3\,\mathrm{vol}(\AdS_4),
\end{equation}
as in \cite[(5.5)]{Conti:2026cyd} with $m=1$ and unit warp factor.

We take the Clifford matrices on $M_7$ to be $\Gamma_m=\gamma_m$ for $m=1,\ldots, 6$ and $\Gamma_7=\gamma_*$, where $\gamma_m$ are the matrices in~\eqref{eq:app-6d-gamma-matrices}. 
We find that the internal part of the uplift of the spinor $\epsilon_1+\epsilon_2$ 
gives 
\begin{equation}\label{eq:app-internal-spinor-lift}
\chi^I=\frac{\ii}{\sqrt{2}}\,\ee^{-\phi/6}\big(\eta_1^I+\eta_2^I\big),\quad \chi^{I\dagger}\chi^J=\delta^{IJ}.
\end{equation}
At $q=1$ (that is $a=0$) the spinors~\eqref{eq:spinor-parametrisation} satisfy $\eta_2^I=-\ii(\eta_1^I)^c$ (note that this fails for $a\neq0$). Thus,
\begin{equation}\label{eq:app-internal-spinor-lift-conjugate}
(\chi^I)^c=-\ii\,\chi^I\implies \chi^I=\frac{1+\ii}{\sqrt2}\,\tilde{\eta}^I,\quad \text{where}\quad (\tilde\eta^I)^c=\tilde\eta^I .
\end{equation}
This is precisely~\cite[(5.6)]{Conti:2026cyd}, which confirms that the uplift of our solution lies in its tri-Sasaki branch $\lambda_-=0$. 
We can compare the bilinears as well, namely we define
\begin{subequations}\label{eq:app-biliners-definition}
\begin{align}
X^{IJ}_n &=\frac{1}{n!}(\chi^{I})^\dagger\Gamma_{a_1\dots a_n}\chi^J\,\sfe^{a_1\dots a_n}, \\
Y^{IJ}_n &=\frac{1}{n!}(\chi^{I}{}^c)^\dagger\Gamma_{a_1\dots a_n}\chi^{J}\,\sfe^{a_1\dots a_n},
\end{align}
\end{subequations}
to find, using~\eqref{eq:app-internal-spinor-lift}
\begin{equation}\label{eq:app-biliners}
\begin{aligned}
\re X_0^{IJ} &=\im Y_0^{IJ}=\delta^{IJ},\quad &\im X_0^{IJ} &=\re Y_0^{IJ}=\im Y_1^{IJ}=0, \\
\re Y_1^{IJ} &=\epsilon^{IJK}\cE_K,\quad &\re X_2^{IJ} &=\cE_I\wedge\cE_J+\epsilon^{IJK}\hat h_K,
\end{aligned}
\end{equation}
where we have defined
\begin{subequations} \label{eq:app-calE}
\begin{align}
\cE_1 &=\sfe^1,\quad &\cE_2 &=\sfe^2,\quad &\cE_3 &=\sin{2\chi}\,\sfe^3+\cos{2\chi}\,\sfe^7,   \label{eq:app-calE-1}\\
\hat h_1 &=\sfe^6\wedge\te+\sfe^{45},\quad &\hat h_2 &=-\sfe^5\wedge\te+\sfe^{46},\quad &\hat h_3 &=\sfe^4\wedge\te+\sfe^{56},  \label{eq:app-calE-2}
\end{align}
with
\begin{equation}
\te=\sin{2\chi}\,\sfe^7-\cos{2\chi}\,\sfe^3.
\end{equation}
\end{subequations}
Up to normalisation and the relabelling $\chi^3\mapsto -\chi^3$, these coincide with~\cite[(3.4), (5.7), (5.11)]{Conti:2026cyd}. 

\subsection{The tri-Sasaki structure}

We now show explicitly that $M_7$ is tri-Sasaki for every solution of the Toda equation~\eqref{eq:Toda}. The one-forms $(\cE^1,\cE^2,\cE^3,\sfe^4,\sfe^5,\sfe^6, \te)$ are an orthonormal frame for $M_7$. The first step is to write them in terms of the function $u$. Using~\eqref{eq:frame-derivation}, the potential $C_1$ in~\eqref{eq:introduction-potentials} and $\cot^2{2\chi}=P=\frac{1}{2}zu_z-1>0$ by~\eqref{eq:regularity-condition-massive-Toda}, we now have
\begin{equation}\label{eq:app-connection}
\cE_K=-(\sigma^K+\cA^K),\quad \cA^1+\ii\cA^2=\frac{\ee^{u/2}}{z}\,\dd w,\quad \cA^3=-\frac{1}{z}\big(\dd x^{11}-\tfrac{1}{2}\theta\big),
\end{equation}
while the remaining part of the frame
\begin{equation}\label{eq:app-base-frame}
\te=\frac{\dd x^{11}+\Theta}{z\sqrt P},\quad \sfe^4=\frac{\sqrt P}{z}\,\dd z,\quad
\sfe^5+\ii\sfe^6=\frac{\sqrt P}{z}\,\ee^{u/2}\,\dd w,\quad \Theta\equiv zA^3-\tfrac{1}{2}\theta,
\end{equation}
with $A^3$ given in~\eqref{eq:AdS4-N3-metric-functions}. Therefore, the metric on $M_7$ reads
\begin{subequations}
\begin{align}
\dd s^2(M_7) &=\sum_{K=1}^3\big(\sigma^K+\cA^K\big)^2+\dd s^2(M_4),\label{eq:app-M7-metric}\\
\dd s^2(M_4) &=\frac{P}{z^2}\big(\dd z^2+\ee^u\,\dd w\,\dd\bar w\big)+\frac{\big(\dd x^{11}+\Theta\big)^2}{P\,z^2}.\label{eq:app-M4-metric}
\end{align}
\end{subequations}
In particular, $M_7$ is locally an $\SO(3)_R$ principal bundle over $M_4$ with connection $\cA$.

The curvature of this connection, defined as in \eqref{eq:orbit-frame-differential}, is precisely the triple \eqref{eq:app-calE-2}, namely
\begin{equation}\label{eq:app-curvature}
\cG^K\equiv\dd\cA^K-\tfrac{1}{2}\epsilon^{KLM}\,\cA^L\wedge\cA^M=\hat h_K .
\end{equation}
The components $K=1,2$ follow from~\eqref{eq:app-connection} and the expression of $A^3$, while for $K=3$ we use $\dd\theta=\Omega$, with $\Omega$ given in~\eqref{eq:introduction-potentials}. The Toda equation enters only in the existence of $\theta$, since for $F_0=0$ we have
\begin{equation}
\dd\Omega=\big[u_{xx}+u_{yy}+(\ee^u)_{zz}\big]\,\dd z\wedge\dd x\wedge\dd y .
\end{equation}

Recall that the bilinears above are those of the spinors $\hat\eta^I$ in~\eqref{eq:spinor-factorisation}; the forms built with the actual spinors are obtained acting with the $\SO(3)_R$ matrix $O(g)$. If we define
\begin{equation}
\hat E_K\equiv-\tfrac{1}{2}O(g)_{KL}\,\cE_L,\quad \hat{\jmath}_K\equiv\tfrac{1}{4}O(g)_{KL}\,\hat h_L,
\end{equation}
then~\eqref{eq:orbit-frame-differential} and~\eqref{eq:app-curvature} give
\begin{equation}\label{eq:app-tri-Sasaki}
\dd\hat E_K=2\,\hat{\jmath}_K+\epsilon^{KLM}\hat E_L\wedge\hat E_M,\quad \dd\hat{\jmath}_K=-2\,\epsilon^{KLM}\hat{\jmath}_L\wedge\hat E_M,
\end{equation}
where the second equation is the differential of the first. These are the structure equations of a tri-Sasaki manifold~\cite{Boyer:2008era} with metric
\begin{equation}
\dd s^2(M_7)=\sum_{K=1}^3 4\hat E_K^2+\dd s^2(M_4),
\end{equation}
as in~\cite[Section 5.1]{Conti:2026cyd}.

Let us now describe the base $M_4$. The $\hat h_K$ are a basis of the anti-self-dual (ASD) two-forms on $M_4$.\footnote{We choose the volume form to be oriented as $(\dd x^{11}+\Theta)\wedge\dd x\wedge\dd y\wedge \dd z$.} By~\eqref{eq:app-curvature} and the Bianchi identity of $\cG^K$, they are covariantly constant with respect to $\cA^K$, which is then the Levi-Civita connection on the bundle of ASD two-forms. Its curvature is given by the $\hat h_K$ themselves. In four dimensions this is equivalent to $M_4$ being a self-dual Einstein space (that is the anti-self-dual part $W^-$ of its Weyl tensor vanishes); in other words, $M_4$ is a quaternionic-K\"ahler manifold, and  
with our normalisation $\mathrm{Ric}=3\dd s^2(M_4)$. 

The Toda coordinate $z$ also has a geometric interpretation. From~\eqref{eq:app-base-frame} and~\eqref{eq:Toda} we find
\begin{equation}\label{eq:app-dTheta}
\dd\Theta=z\,\dd A^3-\tfrac{1}{2}\,(\ee^u)_z\,\dd x\wedge\dd y,\quad (\dd\Theta)_{xy}=\partial_z\big(P\ee^u\big),
\end{equation}
so the two-form $\omega=\dd z\wedge(\dd x^{11}+\Theta)+P\ee^u\dd x\wedge\dd y$ is closed. Then, $\partial_{x^{11}}\lrcorner\,\omega=-\dd z$ says that $z$ is the moment map for $\partial_{x^{11}}$. Note that the form $\omega$ is the Kähler form of the conformally rescaled metric $z^2\dd s^2(M_4)$~\cite[Proposition 4.3]{Calderbank:2001uz}.

\subsection{The axisymmetric case} \label{sec:app-Calderbank-Pedersen}

When $u$ is axisymmetric, we use the variables of Section~\ref{sec:axisymmetric-class} at $F_0=0$, namely $w=R\,\ee^{\ii\wangleb}$ and $z=Z(r,\y)$, with $\axcombo=Z_{\y}^2+4Z_r^2$ as in~\eqref{eq:axcombo-definition}. By~\eqref{eq:axisymmetric-function-integrability-definition-after-change-of-coordinates},~\eqref{eq:axisymmetric-fields} and~\eqref{eq:axisymmetric-potentials}, we have
\begin{equation}
\dd z^2+\ee^u\,\dd w\,\dd\bar w=\tfrac{1}{4}\axcombo\,(\dd r^2+4\dd \y^2)+r^2\dd\wangleb^2,\quad P=\frac{4ZZ_r\cos^2{2\chi}}{r\axcombo},\quad \Theta=2\bigg(\y-\frac{ZZ_{\y}}{\axcombo}\bigg)\dd\wangleb,
\end{equation}
and the metric~\eqref{eq:app-M4-metric} reads
\begin{equation}\label{eq:app-M4-axisymmetric}
\begin{aligned}
\dd s^2(M_4) &=\frac{Z_r\cos^2{2\chi}}{rZ}\big(\dd r^2+4\dd \y^2\big)+\frac{4rZ_r\cos^2{2\chi}}{Z\axcombo}\,\dd\wangleb^2 \\
&\hphantom{=}+\frac{r\axcombo}{4Z^3Z_r\cos^2{2\chi}}\bigg[\dd x^{11}+2\bigg(\y-\frac{ZZ_{\y}}{\axcombo}\bigg)\dd\wangleb\bigg]^2 .
\end{aligned}
\end{equation}
Calderbank and Pedersen~\cite[Theorem 1.1]{Calderbank:2001uz} write every self-dual Einstein metric of non-zero scalar curvature with two commuting Killing vectors in terms of one function $\mathcal F(\tilde{\rho},\tilde{\eta})$, defined for $\tilde{\rho}>0$, that satisfies $\mathcal F_{\tilde{\rho}\tilde{\rho}}+\mathcal F_{\tilde{\eta}\tilde{\eta}}=3\mathcal F/(4\tilde{\rho}^2)$. The change of variables
\begin{equation}
\tilde{\rho}=r,\quad \tilde{\eta}=2\y,\quad \mathcal F=\frac{Z}{\sqrt r}
\end{equation}
maps this equation to the Joyce equation~\eqref{eq:axisymmetric-Joyce}, and their metric to~\eqref{eq:app-M4-axisymmetric}, with $\wangleb$ and $x^{11}$ as the two angles. Their condition for positive scalar curvature becomes
\begin{equation}
\mathcal{F}^2-4\tilde{\rho}^2\big(\mathcal{F}_{\tilde{\rho}}^2+\mathcal{F}_{\tilde{\eta}}^2\big)=4ZZ_r\cos^2{2\chi}{}>0,
\end{equation}
which is equivalent to~\eqref{eq:axisymmetric-conditions}.

In these variables, the massless necklace solution~\eqref{eq:axisymmetric-massless-necklace-solution} is the $n$-pole solution of~\cite[Section 9]{Calderbank:2001uz}, with poles at $\tilde{\eta}=2t_i$ and equal weights. By their Theorem 9.1, $M_4$ is locally the quotient of the quaternionic projective space $\mathbb{HP}^{n-1}$ by $(n-2)$ commuting Killing vectors. Equivalently, the hyper-Kähler cone over $M_7$ is locally the quotient of $\mathbb{H}^n$ by the same vectors, and its metric can be written explicitly~\cite[Theorem 9.1]{Bielawski:2000} in terms of two vectors $\vec{x},\vec{y}\in\R^3$, where $-2\vec{x}$ and $\vec{y}$ are the moment maps of $\partial_{\wangleb}$ and $\partial_{x^{11}}$ in the same normalisation. Therefore our coordinates $(r,\eta)$ are the two invariants of $(\vec{x}, \vec{y})$ under rotations and rescalings~\cite[Section 8]{Calderbank:2001uz}
\begin{equation}
	r=\frac{2|\vec{x}\times\vec{y}|}{|\vec{y}|^2}, \quad \eta=-\frac{\vec{x}\cdot \vec{y}}{|\vec{y}|^2} \implies Z=\frac{2}{n}\sum_{i=1}^n\frac{|\vec{x}+t_i\vec{y}|}{|\vec{y}|}.
\end{equation}

When the ratios of the lengths of the finite rods are rational, these Killing vectors generate a torus, $M_4$ is a compact orbifold, and $M_7$ is a toric tri-Sasaki space of the kind studied in~\cite{BoyerGalickiMannRes:1998}, in general with orbifold singularities. These spaces are the ones dual to the necklace quivers with $\sum_a k_a=0$~\cite{Jafferis:2008qz}.

\subsection{Smeared O6-planes in the massless separable solutions} \label{app:uplift-O6-planes}

In Section~\ref{sec:separable-solutions-families} we found massless separable solutions that end on an O6-plane smeared over $\Sigma$, at a zero $z_*$ of $D$. We now use the uplift to discuss whether these O6-planes can be localised. If this is possible, each O6-plane lifts to a smooth Atiyah--Hitchin geometry~\cite{Sen:1997kz}, so $M_7$ and $M_4$ are compact, with at most orbifold singularities.

The separable solutions running from a bolt to an O6-plane have $\alpha>0$. 
The bolt at $z=z_b$ is a surface $\Sigma\subset M_4$ of fixed points of $\partial_{x^{11}}$, where~\eqref{eq:app-M4-metric} is smooth for $x^{11}\sim x^{11}+2\pi z_b$, and has a $\Z_k$ orbifold singularity for $x^{11}\sim x^{11}+2\pi z_b/k$. For $\ee^u=F(z)g(x,y)$ we have $P\ee^u=\tfrac{1}{2}Dg$, and~\eqref{eq:app-dTheta} gives $(\dd\Theta)_{xy}=-\tfrac{1}{2}\alpha g$. Then, the self-intersection number of $\Sigma$ is the integral over $\Sigma$ of the Euler class of its normal bundle; in the orientation where $W^-=0$, it reads 
\begin{equation}\label{eq:app-self-intersection}
\Sigma\cdot\Sigma=\int_{\Sigma} e(N\Sigma)=\frac{k}{2\pi z_b}\int_\Sigma\dd\Theta=-\frac{k\,\alpha}{4\pi z_b}\int_\Sigma g\,\dd x\wedge\dd y,
\end{equation}
which has the opposite sign of $\alpha$. On the other hand, on anti-self-dual two-forms the Laplacian of an Einstein space with $W^-=0$ is $\nabla^*\nabla+\tfrac{1}{3}s$, where $s$ is the scalar curvature. Since here $s>0$, a compact $M_4$ has no ASD harmonic two-forms, and every surface in it has $\Sigma\cdot\Sigma\geqslant0$. The number~\eqref{eq:app-self-intersection} is topological and does not change if we localise the O6-planes away from the bolt. Therefore, the solutions with $\alpha>0$ cannot be completed in this way, and we do not study them. The $\CP^3$ family ($\alpha=0$) and the D6 family ($\alpha<0$) satisfy this condition.

To conclude, we comment on the solutions without a bolt. These have $\kappa=1$, $\alpha<0$ and $\beta>\alpha^2/4$, and run from the smeared O6-plane at $z_*=-2\beta/\alpha$ to the D6-branes at $z\to\infty$. The combination $\beta/\alpha^2$ is not fixed by the quantisation of the fluxes, but the free energy depends on it. Since $\N=3$ SCFTs in three dimensions have no marginal deformations that preserve $\N=3$~\cite{Cordova:2016xhm}, these solutions cannot be dual to a continuous family of SCFTs. If a localised version exists, it should fix or quantise the value of $\beta/\alpha^2$; for this reason, we do not study these solutions further.

\bibliographystyle{ytphys}

\bibliography{Toda_MKC}

\end{document}